\documentclass[longauth]{aa}

\usepackage{graphicx}
\usepackage{natbib}
\defcitealias{Er2018}{E18}
\usepackage{scalerel}
\usepackage{txfonts}
\usepackage[table]{xcolor}
\usepackage{multicol, multirow}

\usepackage[pdfencoding=auto,psdextra]{hyperref}
\hypersetup{ 
    colorlinks=true,
    linkcolor=blue,
    filecolor=magenta,      
    urlcolor=blue,
    citecolor=blue
}
\makeatletter
\renewcommand*\aa@pageof{, page \thepage{} of \pageref*{LastPage}}
\makeatother
\usepackage[utf8]{inputenc}
\usepackage[switch, modulo]{lineno}
\usepackage{euclid}
\renewcommand{\linenumbers}[0]{}

\newcommand{\lensmc}{\textsc{LensMC}\xspace}
\newcommand{\metacal}{\textsc{MetaCalibration}\xspace}
\newcommand{\mcal}{\textsc{MetaCal}\xspace}

\begin{document}

\title{\Euclid}
\subtitle{Calibration of weak lensing shear biases induced by galaxy colour gradients} 

\newcommand{\orcid}[1]{} 
\author{Euclid Collaboration: B.~Csizi\orcid{0000-0003-3227-6581}\thanks{\email{benjamin.csizi@uibk.ac.at}}\inst{\ref{aff1}}
\and T.~Schrabback\orcid{0000-0002-6987-7834}\inst{\ref{aff1}}
\and S.~Grandis\orcid{0000-0002-4577-8217}\inst{\ref{aff1}}
\and H.~Jansen\orcid{0009-0002-1332-7742}\inst{\ref{aff1}}
\and N.~Martinet\orcid{0000-0003-2786-7790}\inst{\ref{aff2}}
\and H.~Hoekstra\orcid{0000-0002-0641-3231}\inst{\ref{aff3}}
\and L.~Linke\orcid{0000-0002-2622-8113}\inst{\ref{aff1}}
\and D.~Vohland\orcid{0009-0007-7554-4212}\inst{\ref{aff1}}
\and J.~E.~Davies\orcid{0000-0002-5079-9098}\inst{\ref{aff4}}
\and P.~Hudelot\inst{\ref{aff5}}
\and E.~Jullo\orcid{0000-0002-9253-053X}\inst{\ref{aff2}}
\and S.-S.~Li\orcid{0000-0001-9952-7408}\inst{\ref{aff6},\ref{aff7}}
\and G.~Congedo\orcid{0000-0003-2508-0046}\inst{\ref{aff8}}
\and R.~Claydon\orcid{0000-0003-2117-7895}\inst{\ref{aff8}}
\and G.~Mankar\orcid{0009-0001-3523-0813}\inst{\ref{aff1}}
\and L.~Baumont\orcid{0000-0002-1518-0150}\inst{\ref{aff9},\ref{aff10},\ref{aff11}}
\and G.~Ca\~nas-Herrera\orcid{0000-0003-2796-2149}\inst{\ref{aff3}}
\and L.~Miller\orcid{0000-0002-3376-6200}\inst{\ref{aff12}}
\and A.~H.~Wright\orcid{0000-0001-7363-7932}\inst{\ref{aff13}}
\and C.~Bonini\orcid{0009-0008-3752-6280}\inst{\ref{aff2}}
\and V.~F.~Cardone\inst{\ref{aff14},\ref{aff15}}
\and M.~Tewes\orcid{0000-0002-1155-8689}\inst{\ref{aff16}}
\and N.~Aghanim\orcid{0000-0002-6688-8992}\inst{\ref{aff17}}
\and B.~Altieri\orcid{0000-0003-3936-0284}\inst{\ref{aff18}}
\and S.~Andreon\orcid{0000-0002-2041-8784}\inst{\ref{aff19}}
\and C.~Baccigalupi\orcid{0000-0002-8211-1630}\inst{\ref{aff11},\ref{aff10},\ref{aff20},\ref{aff21}}
\and M.~Baldi\orcid{0000-0003-4145-1943}\inst{\ref{aff22},\ref{aff23},\ref{aff24}}
\and A.~Balestra\orcid{0000-0002-6967-261X}\inst{\ref{aff25}}
\and S.~Bardelli\orcid{0000-0002-8900-0298}\inst{\ref{aff23}}
\and P.~Battaglia\orcid{0000-0002-7337-5909}\inst{\ref{aff23}}
\and A.~Biviano\orcid{0000-0002-0857-0732}\inst{\ref{aff10},\ref{aff11}}
\and E.~Branchini\orcid{0000-0002-0808-6908}\inst{\ref{aff26},\ref{aff27},\ref{aff19}}
\and M.~Brescia\orcid{0000-0001-9506-5680}\inst{\ref{aff28},\ref{aff29}}
\and S.~Camera\orcid{0000-0003-3399-3574}\inst{\ref{aff30},\ref{aff31},\ref{aff32}}
\and V.~Capobianco\orcid{0000-0002-3309-7692}\inst{\ref{aff32}}
\and C.~Carbone\orcid{0000-0003-0125-3563}\inst{\ref{aff33}}
\and M.~Castellano\orcid{0000-0001-9875-8263}\inst{\ref{aff14}}
\and G.~Castignani\orcid{0000-0001-6831-0687}\inst{\ref{aff23}}
\and S.~Cavuoti\orcid{0000-0002-3787-4196}\inst{\ref{aff29},\ref{aff34}}
\and A.~Cimatti\inst{\ref{aff35}}
\and C.~Colodro-Conde\inst{\ref{aff36}}
\and C.~J.~Conselice\orcid{0000-0003-1949-7638}\inst{\ref{aff37}}
\and L.~Conversi\orcid{0000-0002-6710-8476}\inst{\ref{aff38},\ref{aff18}}
\and Y.~Copin\orcid{0000-0002-5317-7518}\inst{\ref{aff39}}
\and A.~Costille\inst{\ref{aff2}}
\and H.~M.~Courtois\orcid{0000-0003-0509-1776}\inst{\ref{aff40}}
\and M.~Cropper\orcid{0000-0003-4571-9468}\inst{\ref{aff41}}
\and A.~Da~Silva\orcid{0000-0002-6385-1609}\inst{\ref{aff42},\ref{aff43}}
\and H.~Degaudenzi\orcid{0000-0002-5887-6799}\inst{\ref{aff44}}
\and G.~De~Lucia\orcid{0000-0002-6220-9104}\inst{\ref{aff10}}
\and H.~Dole\orcid{0000-0002-9767-3839}\inst{\ref{aff17},\ref{aff45}}
\and F.~Dubath\orcid{0000-0002-6533-2810}\inst{\ref{aff44}}
\and X.~Dupac\inst{\ref{aff18}}
\and S.~Dusini\orcid{0000-0002-1128-0664}\inst{\ref{aff46}}
\and S.~Escoffier\orcid{0000-0002-2847-7498}\inst{\ref{aff47}}
\and M.~Farina\orcid{0000-0002-3089-7846}\inst{\ref{aff48}}
\and S.~Farrens\orcid{0000-0002-9594-9387}\inst{\ref{aff49}}
\and F.~Faustini\orcid{0000-0001-6274-5145}\inst{\ref{aff14}}
\and S.~Ferriol\inst{\ref{aff39}}
\and S.~Fotopoulou\orcid{0000-0002-9686-254X}\inst{\ref{aff50}}
\and M.~Frailis\orcid{0000-0002-7400-2135}\inst{\ref{aff10}}
\and E.~Franceschi\orcid{0000-0002-0585-6591}\inst{\ref{aff23}}
\and M.~Fumana\orcid{0000-0001-6787-5950}\inst{\ref{aff33}}
\and L.~Gabarra\orcid{0000-0002-8486-8856}\inst{\ref{aff12}}
\and S.~Galeotta\orcid{0000-0002-3748-5115}\inst{\ref{aff10}}
\and K.~George\orcid{0000-0002-1734-8455}\inst{\ref{aff51}}
\and W.~Gillard\orcid{0000-0003-4744-9748}\inst{\ref{aff47}}
\and C.~Giocoli\orcid{0000-0002-9590-7961}\inst{\ref{aff23},\ref{aff24}}
\and J.~Gracia-Carpio\orcid{0000-0003-4689-3134}\inst{\ref{aff52}}
\and A.~Grazian\orcid{0000-0002-5688-0663}\inst{\ref{aff25}}
\and F.~Grupp\inst{\ref{aff52},\ref{aff53}}
\and L.~Guzzo\orcid{0000-0001-8264-5192}\inst{\ref{aff54},\ref{aff19},\ref{aff55}}
\and W.~G.~Hartley\orcid{0000-0002-4563-5101}\inst{\ref{aff44}}
\and S.~V.~H.~Haugan\orcid{0000-0001-9648-7260}\inst{\ref{aff56}}
\and S.~Hemmati\orcid{0000-0003-2226-5395}\inst{\ref{aff57}}
\and W.~Holmes\orcid{0009-0007-8554-4646}\inst{\ref{aff58}}
\and I.~M.~Hook\orcid{0000-0002-2960-978X}\inst{\ref{aff59}}
\and F.~Hormuth\inst{\ref{aff60}}
\and A.~Hornstrup\orcid{0000-0002-3363-0936}\inst{\ref{aff61},\ref{aff62}}
\and K.~Jahnke\orcid{0000-0003-3804-2137}\inst{\ref{aff4}}
\and M.~Jhabvala\inst{\ref{aff63}}
\and B.~Joachimi\orcid{0000-0001-7494-1303}\inst{\ref{aff64}}
\and S.~Kermiche\orcid{0000-0002-0302-5735}\inst{\ref{aff47}}
\and A.~Kiessling\orcid{0000-0002-2590-1273}\inst{\ref{aff58}}
\and M.~Kilbinger\orcid{0000-0001-9513-7138}\inst{\ref{aff49}}
\and B.~Kubik\orcid{0009-0006-5823-4880}\inst{\ref{aff39}}
\and K.~Kuijken\orcid{0000-0002-3827-0175}\inst{\ref{aff3}}
\and M.~K\"ummel\orcid{0000-0003-2791-2117}\inst{\ref{aff53}}
\and M.~Kunz\orcid{0000-0002-3052-7394}\inst{\ref{aff65}}
\and H.~Kurki-Suonio\orcid{0000-0002-4618-3063}\inst{\ref{aff66},\ref{aff67}}
\and A.~M.~C.~Le~Brun\orcid{0000-0002-0936-4594}\inst{\ref{aff68}}
\and P.~Liebing\orcid{0009-0005-8043-7150}\inst{\ref{aff41}}
\and S.~Ligori\orcid{0000-0003-4172-4606}\inst{\ref{aff32}}
\and P.~B.~Lilje\orcid{0000-0003-4324-7794}\inst{\ref{aff56}}
\and V.~Lindholm\orcid{0000-0003-2317-5471}\inst{\ref{aff66},\ref{aff67}}
\and I.~Lloro\orcid{0000-0001-5966-1434}\inst{\ref{aff69}}
\and M.~Magliocchetti\orcid{0000-0001-9158-4838}\inst{\ref{aff48}}
\and G.~Mainetti\orcid{0000-0003-2384-2377}\inst{\ref{aff70}}
\and O.~Mansutti\orcid{0000-0001-5758-4658}\inst{\ref{aff10}}
\and O.~Marggraf\orcid{0000-0001-7242-3852}\inst{\ref{aff16}}
\and M.~Martinelli\orcid{0000-0002-6943-7732}\inst{\ref{aff14},\ref{aff15}}
\and F.~Marulli\orcid{0000-0002-8850-0303}\inst{\ref{aff71},\ref{aff23},\ref{aff24}}
\and R.~J.~Massey\orcid{0000-0002-6085-3780}\inst{\ref{aff72}}
\and N.~Mauri\orcid{0000-0001-8196-1548}\inst{\ref{aff35},\ref{aff24}}
\and E.~Medinaceli\orcid{0000-0002-4040-7783}\inst{\ref{aff23}}
\and S.~Mei\orcid{0000-0002-2849-559X}\inst{\ref{aff73},\ref{aff74}}
\and M.~Meneghetti\orcid{0000-0003-1225-7084}\inst{\ref{aff23},\ref{aff24}}
\and E.~Merlin\orcid{0000-0001-6870-8900}\inst{\ref{aff25}}
\and P.~Monaco\orcid{0000-0003-2083-7564}\inst{\ref{aff9},\ref{aff10},\ref{aff20},\ref{aff11}}
\and A.~Mora\orcid{0000-0002-1922-8529}\inst{\ref{aff75}}
\and M.~Moresco\orcid{0000-0002-7616-7136}\inst{\ref{aff71},\ref{aff23}}
\and C.~Moretti\orcid{0000-0003-3314-8936}\inst{\ref{aff10},\ref{aff11},\ref{aff20}}
\and L.~Moscardini\orcid{0000-0002-3473-6716}\inst{\ref{aff71},\ref{aff23},\ref{aff24}}
\and R.~Nakajima\orcid{0009-0009-1213-7040}\inst{\ref{aff16}}
\and C.~Neissner\orcid{0000-0001-8524-4968}\inst{\ref{aff76},\ref{aff77}}
\and S.-M.~Niemi\orcid{0009-0005-0247-0086}\inst{\ref{aff78}}
\and C.~Padilla\orcid{0000-0001-7951-0166}\inst{\ref{aff76}}
\and S.~Paltani\orcid{0000-0002-8108-9179}\inst{\ref{aff44}}
\and F.~Pasian\orcid{0000-0002-4869-3227}\inst{\ref{aff10}}
\and W.~J.~Percival\orcid{0000-0002-0644-5727}\inst{\ref{aff79},\ref{aff80},\ref{aff81}}
\and V.~Pettorino\orcid{0000-0002-4203-9320}\inst{\ref{aff78}}
\and A.~Pezzotta\orcid{0000-0003-0726-2268}\inst{\ref{aff19}}
\and S.~Pires\orcid{0000-0002-0249-2104}\inst{\ref{aff49}}
\and G.~Polenta\orcid{0000-0003-4067-9196}\inst{\ref{aff82}}
\and M.~Poncet\inst{\ref{aff83}}
\and L.~A.~Popa\inst{\ref{aff84}}
\and F.~Raison\orcid{0000-0002-7819-6918}\inst{\ref{aff52}}
\and A.~Renzi\orcid{0000-0001-9856-1970}\inst{\ref{aff85},\ref{aff46},\ref{aff23}}
\and J.~Rhodes\orcid{0000-0002-4485-8549}\inst{\ref{aff58}}
\and G.~Riccio\inst{\ref{aff29}}
\and I.~Risso\orcid{0000-0003-2525-7761}\inst{\ref{aff26},\ref{aff27},\ref{aff19}}
\and F.~Rizzo\orcid{0000-0002-9407-585X}\inst{\ref{aff10}}
\and E.~Romelli\orcid{0000-0003-3069-9222}\inst{\ref{aff10}}
\and B.~Rusholme\orcid{0000-0001-7648-4142}\inst{\ref{aff57}}
\and R.~Saglia\orcid{0000-0003-0378-7032}\inst{\ref{aff53},\ref{aff52}}
\and Z.~Sakr\orcid{0000-0002-4823-3757}\inst{\ref{aff86},\ref{aff87},\ref{aff88}}
\and D.~Sapone\orcid{0000-0001-7089-4503}\inst{\ref{aff89}}
\and B.~Sartoris\orcid{0000-0003-1337-5269}\inst{\ref{aff90}}
\and M.~Schirmer\orcid{0000-0003-2568-9994}\inst{\ref{aff4}}
\and P.~Schneider\orcid{0000-0001-8561-2679}\inst{\ref{aff16}}
\and A.~Secroun\orcid{0000-0003-0505-3710}\inst{\ref{aff47}}
\and M.~Seiffert\orcid{0000-0002-7536-9393}\inst{\ref{aff58}}
\and E.~Sihvola\orcid{0000-0003-1804-7715}\inst{\ref{aff66},\ref{aff67}}
\and C.~Sirignano\orcid{0000-0002-0995-7146}\inst{\ref{aff85},\ref{aff46}}
\and G.~Sirri\orcid{0000-0003-2626-2853}\inst{\ref{aff24}}
\and J.~Skottfelt\orcid{0000-0003-1310-8283}\inst{\ref{aff91}}
\and L.~Stanco\orcid{0000-0002-9706-5104}\inst{\ref{aff46}}
\and P.~Tallada-Cresp\'{i}\orcid{0000-0002-1336-8328}\inst{\ref{aff92},\ref{aff77}}
\and A.~N.~Taylor\inst{\ref{aff8}}
\and I.~Tereno\orcid{0000-0002-4537-6218}\inst{\ref{aff42},\ref{aff43}}
\and N.~Tessore\orcid{0000-0002-9696-7931}\inst{\ref{aff41}}
\and S.~Toft\orcid{0000-0003-3631-7176}\inst{\ref{aff62},\ref{aff93}}
\and R.~Toledo-Moreo\orcid{0000-0002-2997-4859}\inst{\ref{aff94}}
\and F.~Torradeflot\orcid{0000-0003-1160-1517}\inst{\ref{aff77},\ref{aff92}}
\and I.~Tutusaus\orcid{0000-0002-3199-0399}\inst{\ref{aff95},\ref{aff96},\ref{aff87}}
\and J.~Valiviita\orcid{0000-0001-6225-3693}\inst{\ref{aff66},\ref{aff67}}
\and T.~Vassallo\orcid{0000-0001-6512-6358}\inst{\ref{aff10},\ref{aff51}}
\and G.~Verdoes~Kleijn\orcid{0000-0001-5803-2580}\inst{\ref{aff97}}
\and Y.~Wang\orcid{0000-0002-4749-2984}\inst{\ref{aff57}}
\and J.~Weller\orcid{0000-0002-8282-2010}\inst{\ref{aff53},\ref{aff52}}
\and A.~Zacchei\orcid{0000-0003-0396-1192}\inst{\ref{aff10},\ref{aff11}}
\and G.~Zamorani\orcid{0000-0002-2318-301X}\inst{\ref{aff23}}
\and F.~M.~Zerbi\orcid{0000-0002-9996-973X}\inst{\ref{aff19}}
\and E.~Zucca\orcid{0000-0002-5845-8132}\inst{\ref{aff23}}
\and I.~T.~Andika\orcid{0000-0001-6102-9526}\inst{\ref{aff53}}
\and M.~Ballardini\orcid{0000-0003-4481-3559}\inst{\ref{aff98},\ref{aff99},\ref{aff23}}
\and P.~Bergamini\orcid{0000-0003-1383-9414}\inst{\ref{aff23}}
\and S.~Borgani\orcid{0000-0001-6151-6439}\inst{\ref{aff9},\ref{aff11},\ref{aff10},\ref{aff20},\ref{aff100}}
\and E.~Bozzo\orcid{0000-0002-8201-1525}\inst{\ref{aff44}}
\and C.~Burigana\orcid{0000-0002-3005-5796}\inst{\ref{aff101},\ref{aff102}}
\and R.~Cabanac\orcid{0000-0001-6679-2600}\inst{\ref{aff87}}
\and M.~Calabrese\orcid{0000-0002-2637-2422}\inst{\ref{aff103},\ref{aff33}}
\and A.~Cappi\inst{\ref{aff90},\ref{aff23}}
\and F.~Caro\orcid{0009-0003-1053-0507}\inst{\ref{aff14}}
\and T.~Castro\orcid{0000-0002-6292-3228}\inst{\ref{aff104},\ref{aff10},\ref{aff11}}
\and D.~Di~Ferdinando\inst{\ref{aff24}}
\and J.~A.~Escartin~Vigo\inst{\ref{aff52}}
\and G.~Fabbian\orcid{0000-0002-3255-4695}\inst{\ref{aff17}}
\and J.~Garc\'ia-Bellido\orcid{0000-0002-9370-8360}\inst{\ref{aff86}}
\and T.~Gasparetto\orcid{0000-0002-7913-4866}\inst{\ref{aff14}}
\and C.~M.~Gutierrez\orcid{0000-0001-7854-783X}\inst{\ref{aff36},\ref{aff105}}
\and A.~Hall\orcid{0000-0002-3139-8651}\inst{\ref{aff8}}
\and Y.~Kang\orcid{0009-0000-8588-7250}\inst{\ref{aff1}}
\and A.~Loureiro\orcid{0000-0002-4371-0876}\inst{\ref{aff106},\ref{aff107}}
\and J.~Macias-Perez\orcid{0000-0002-5385-2763}\inst{\ref{aff108}}
\and R.~Maoli\orcid{0000-0002-6065-3025}\inst{\ref{aff109},\ref{aff14}}
\and R.~B.~Metcalf\orcid{0000-0003-3167-2574}\inst{\ref{aff71},\ref{aff23}}
\and M.~P\"ontinen\orcid{0000-0001-5442-2530}\inst{\ref{aff66}}
\and V.~Scottez\orcid{0009-0008-3864-940X}\inst{\ref{aff110},\ref{aff111}}
\and M.~Sereno\orcid{0000-0003-0302-0325}\inst{\ref{aff23},\ref{aff24}}
\and K.~Tanidis\orcid{0000-0001-9843-5130}\inst{\ref{aff112}}
\and M.~Tenti\orcid{0000-0002-4254-5901}\inst{\ref{aff24}}
\and A.~Troja\orcid{0000-0003-0239-4595}\inst{\ref{aff10}}
\and M.~Tucci\inst{\ref{aff44}}
\and M.~Viel\orcid{0000-0002-2642-5707}\inst{\ref{aff11},\ref{aff10},\ref{aff21},\ref{aff20},\ref{aff100}}
\and M.~Wiesmann\orcid{0009-0000-8199-5860}\inst{\ref{aff56}}
\and Abdurro'uf\orcid{0000-0002-5258-8761}\inst{\ref{aff113}}
\and J.~A.~Acevedo~Barroso\orcid{0000-0002-9654-1711}\inst{\ref{aff58}}
\and Y.~Akrami\orcid{0000-0002-2407-7956}\inst{\ref{aff86},\ref{aff114}}
\and G.~Angora\orcid{0000-0002-0316-6562}\inst{\ref{aff29},\ref{aff98}}
\and S.~Anselmi\orcid{0000-0002-3579-9583}\inst{\ref{aff46},\ref{aff85},\ref{aff115}}
\and M.~Archidiacono\orcid{0000-0003-4952-9012}\inst{\ref{aff54},\ref{aff55}}
\and G.~Aric\`o\orcid{0000-0002-2802-2928}\inst{\ref{aff24}}
\and F.~Atrio-Barandela\orcid{0000-0002-2130-2513}\inst{\ref{aff116}}
\and M.~Aubert\orcid{0009-0002-7667-8814}\inst{\ref{aff39}}
\and E.~Aubourg\orcid{0000-0002-5592-023X}\inst{\ref{aff73},\ref{aff117}}
\and M.~Baes\orcid{0000-0002-3930-2757}\inst{\ref{aff118}}
\and N.~Bartolo\inst{\ref{aff85},\ref{aff46},\ref{aff25}}
\and L.~Bazzanini\orcid{0000-0003-0727-0137}\inst{\ref{aff98},\ref{aff23}}
\and J.~R.~Bermejo-Climent\inst{\ref{aff119},\ref{aff120}}
\and D.~Bertacca\orcid{0000-0002-2490-7139}\inst{\ref{aff85},\ref{aff25},\ref{aff46}}
\and M.~Bethermin\orcid{0000-0002-3915-2015}\inst{\ref{aff121}}
\and F.~Beutler\orcid{0000-0003-0467-5438}\inst{\ref{aff8}}
\and M.~Bonici\orcid{0000-0002-8430-126X}\inst{\ref{aff79},\ref{aff33}}
\and F.~Bouch\`e\orcid{0000-0002-4663-1786}\inst{\ref{aff122},\ref{aff34}}
\and M.~L.~Brown\orcid{0000-0002-0370-8077}\inst{\ref{aff37}}
\and S.~Bruton\orcid{0000-0002-6503-5218}\inst{\ref{aff123}}
\and A.~Calabro\orcid{0000-0003-2536-1614}\inst{\ref{aff14}}
\and B.~Camacho~Quevedo\orcid{0000-0002-8789-4232}\inst{\ref{aff11},\ref{aff21},\ref{aff10}}
\and C.~S.~Carvalho\inst{\ref{aff124}}
\and F.~Cogato\orcid{0000-0003-4632-6113}\inst{\ref{aff23}}
\and T.~E.~Collett\orcid{0000-0001-5564-3140}\inst{\ref{aff125}}
\and A.~R.~Cooray\orcid{0000-0002-3892-0190}\inst{\ref{aff126}}
\and P.~Corcho-Caballero\orcid{0000-0001-6327-7080}\inst{\ref{aff97}}
\and M.~Correnti\orcid{0000-0001-6464-3257}\inst{\ref{aff14},\ref{aff82}}
\and O.~Cucciati\orcid{0000-0002-9336-7551}\inst{\ref{aff23}}
\and S.~Davini\orcid{0000-0003-3269-1718}\inst{\ref{aff27}}
\and T.~de~Boer\orcid{0000-0001-5486-2747}\inst{\ref{aff127}}
\and G.~Desprez\orcid{0000-0001-8325-1742}\inst{\ref{aff97}}
\and A.~D\'iaz-S\'anchez\orcid{0000-0003-0748-4768}\inst{\ref{aff128}}
\and S.~Di~Domizio\orcid{0000-0003-2863-5895}\inst{\ref{aff26},\ref{aff27}}
\and J.~M.~Diego\orcid{0000-0001-9065-3926}\inst{\ref{aff129}}
\and V.~Duret\orcid{0009-0009-0383-4960}\inst{\ref{aff130}}
\and M.~Y.~Elkhashab\orcid{0000-0001-9306-2603}\inst{\ref{aff10},\ref{aff20},\ref{aff9},\ref{aff11}}
\and Y.~Fang\orcid{0000-0002-0334-6950}\inst{\ref{aff53}}
\and A.~Farina\orcid{0009-0000-3420-929X}\inst{\ref{aff19},\ref{aff27}}
\and A.~Finoguenov\orcid{0000-0002-4606-5403}\inst{\ref{aff66}}
\and A.~Franco\orcid{0000-0002-4761-366X}\inst{\ref{aff131},\ref{aff132},\ref{aff133}}
\and A.~Fumagalli\orcid{0009-0004-0300-2535}\inst{\ref{aff10}}
\and Y.~Fu\orcid{0000-0002-0759-0504}\inst{\ref{aff3},\ref{aff97}}
\and K.~Ganga\orcid{0000-0001-8159-8208}\inst{\ref{aff73}}
\and R.~Gavazzi\orcid{0000-0002-5540-6935}\inst{\ref{aff2},\ref{aff5}}
\and E.~Gaztanaga\orcid{0000-0001-9632-0815}\inst{\ref{aff95},\ref{aff96},\ref{aff125}}
\and Z.~Ghaffari\orcid{0000-0002-6467-8078}\inst{\ref{aff10},\ref{aff11}}
\and F.~Giacomini\orcid{0000-0002-3129-2814}\inst{\ref{aff24}}
\and F.~Gianotti\orcid{0000-0003-4666-119X}\inst{\ref{aff23}}
\and G.~Gozaliasl\orcid{0000-0002-0236-919X}\inst{\ref{aff134},\ref{aff66}}
\and A.~Gruppuso\orcid{0000-0001-9272-5292}\inst{\ref{aff23},\ref{aff24}}
\and M.~Guidi\orcid{0000-0001-9408-1101}\inst{\ref{aff22},\ref{aff23}}
\and C.~Hern\'andez-Monteagudo\orcid{0000-0001-5471-9166}\inst{\ref{aff105},\ref{aff36}}
\and H.~Hildebrandt\orcid{0000-0002-9814-3338}\inst{\ref{aff13}}
\and J.~Hjorth\orcid{0000-0002-4571-2306}\inst{\ref{aff135}}
\and M.~Jauzac\orcid{0000-0003-1974-8732}\inst{\ref{aff136},\ref{aff72},\ref{aff137},\ref{aff138},\ref{aff87}}
\and S.~Joudaki\orcid{0000-0001-8820-673X}\inst{\ref{aff92}}
\and J.~J.~E.~Kajava\orcid{0000-0002-3010-8333}\inst{\ref{aff139},\ref{aff140},\ref{aff141}}
\and J.~Kim\orcid{0000-0003-2776-2761}\inst{\ref{aff12}}
\and C.~C.~Kirkpatrick\inst{\ref{aff142}}
\and A.~Kov\'acs\orcid{0000-0002-5825-579X}\inst{\ref{aff120},\ref{aff119}}
\and I.~Kova{\v{c}}i{\'{c}}\orcid{0000-0001-6751-3263}\inst{\ref{aff118}}
\and K.~Koyama\orcid{0000-0001-6727-6915}\inst{\ref{aff125}}
\and S.~Kruk\orcid{0000-0001-8010-8879}\inst{\ref{aff18}}
\and M.~C.~Lam\orcid{0000-0002-9347-2298}\inst{\ref{aff8}}
\and M.~Lattanzi\orcid{0000-0003-1059-2532}\inst{\ref{aff99}}
\and S.~Lee\orcid{0000-0002-8289-740X}\inst{\ref{aff143},\ref{aff58}}
\and L.~Legrand\orcid{0000-0003-0610-5252}\inst{\ref{aff144},\ref{aff17}}
\and M.~D.~Lepinzan\orcid{0000-0003-1287-9801}\inst{\ref{aff10}}
\and G.~Leroy\orcid{0009-0004-2523-4425}\inst{\ref{aff136},\ref{aff72}}
\and G.~F.~Lesci\orcid{0000-0002-4607-2830}\inst{\ref{aff101}}
\and J.~Lesgourgues\orcid{0000-0001-7627-353X}\inst{\ref{aff145}}
\and T.~I.~Liaudat\orcid{0000-0002-9104-314X}\inst{\ref{aff117}}
\and S.~J.~Liu\orcid{0000-0001-7680-2139}\inst{\ref{aff48}}
\and F.~Mannucci\orcid{0000-0002-4803-2381}\inst{\ref{aff146}}
\and F.~R.~Marleau\orcid{0000-0002-1442-2947}\inst{\ref{aff1}}
\and C.~J.~A.~P.~Martins\orcid{0000-0002-4886-9261}\inst{\ref{aff147},\ref{aff148}}
\and M.~Migliaccio\inst{\ref{aff149},\ref{aff150}}
\and M.~Miluzio\inst{\ref{aff18},\ref{aff151}}
\and G.~Morgante\inst{\ref{aff23}}
\and S.~Nadathur\orcid{0000-0001-9070-3102}\inst{\ref{aff125}}
\and A.~Navarro-Alsina\orcid{0000-0002-3173-2592}\inst{\ref{aff16}}
\and S.~Nesseris\orcid{0000-0002-0567-0324}\inst{\ref{aff86}}
\and F.~Oppizzi\orcid{0000-0003-3904-8370}\inst{\ref{aff27},\ref{aff46},\ref{aff85}}
\and F.~Pace\orcid{0000-0001-8039-0480}\inst{\ref{aff30},\ref{aff31},\ref{aff32},\ref{aff43}}
\and M.~J.~Page\orcid{0000-0002-6689-6271}\inst{\ref{aff41}}
\and D.~Paoletti\orcid{0000-0003-4761-6147}\inst{\ref{aff23},\ref{aff102}}
\and F.~Passalacqua\orcid{0000-0002-8606-4093}\inst{\ref{aff46}}
\and K.~Paterson\orcid{0000-0001-8340-3486}\inst{\ref{aff4}}
\and C.~Pattison\orcid{0000-0003-3272-2617}\inst{\ref{aff125}}
\and L.~Pizzuti\orcid{0000-0001-5654-7580}\inst{\ref{aff152}}
\and D.~Potter\orcid{0000-0002-0757-5195}\inst{\ref{aff153}}
\and G.~W.~Pratt\inst{\ref{aff49}}
\and S.~Quai\orcid{0000-0002-0449-8163}\inst{\ref{aff71},\ref{aff23}}
\and M.~Radovich\orcid{0000-0002-3585-866X}\inst{\ref{aff25}}
\and W.~Roster\orcid{0000-0002-9149-6528}\inst{\ref{aff52}}
\and S.~Sacquegna\orcid{0000-0002-8433-6630}\inst{\ref{aff131}}
\and M.~Sahl\'en\orcid{0000-0003-0973-4804}\inst{\ref{aff154}}
\and D.~B.~Sanders\orcid{0000-0002-1233-9998}\inst{\ref{aff127}}
\and A.~Schneider\orcid{0000-0001-7055-8104}\inst{\ref{aff153}}
\and D.~Sciotti\orcid{0009-0008-4519-2620}\inst{\ref{aff14},\ref{aff15}}
\and E.~Sellentin\orcid{0009-0002-2655-3458}\inst{\ref{aff155},\ref{aff3}}
\and L.~C.~Smith\orcid{0000-0002-3259-2771}\inst{\ref{aff156}}
\and R.~E.~Smith\orcid{0000-0001-9989-2149}\inst{\ref{aff157}}
\and I.~Szapudi\orcid{0000-0003-2274-0301}\inst{\ref{aff127}}
\and F.~Tarsitano\orcid{0000-0002-5919-0238}\inst{\ref{aff158},\ref{aff159}}
\and G.~Testera\orcid{0000-0003-2970-766X}\inst{\ref{aff27}}
\and R.~Teyssier\orcid{0000-0001-7689-0933}\inst{\ref{aff160}}
\and S.~Tosi\orcid{0000-0002-7275-9193}\inst{\ref{aff26},\ref{aff19},\ref{aff27}}
\and C.~Uhlemann\orcid{0000-0001-7831-1579}\inst{\ref{aff161},\ref{aff162}}
\and C.~Valieri\inst{\ref{aff24}}
\and A.~Venhola\orcid{0000-0001-6071-4564}\inst{\ref{aff163}}
\and D.~Vergani\orcid{0000-0003-0898-2216}\inst{\ref{aff23}}
\and S.~Vinciguerra\orcid{0009-0005-4018-3184}\inst{\ref{aff2}}
\and M.~von~Wietersheim-Kramsta\orcid{0000-0003-4986-5091}\inst{\ref{aff72},\ref{aff136}}
\and N.~A.~Walton\orcid{0000-0003-3983-8778}\inst{\ref{aff156}}
\and H.~W.~Yeung\orcid{0000-0002-4993-9014}\inst{\ref{aff8}}}
										   
\institute{Universit\"at Innsbruck, Institut f\"ur Astro- und Teilchenphysik, Technikerstr. 25/8, 6020 Innsbruck, Austria\label{aff1}
\and
Aix-Marseille Universit\'e, CNRS, CNES, LAM, Marseille, France\label{aff2}
\and
Leiden Observatory, Leiden University, Einsteinweg 55, 2333 CC Leiden, The Netherlands\label{aff3}
\and
Max-Planck-Institut f\"ur Astronomie, K\"onigstuhl 17, 69117 Heidelberg, Germany\label{aff4}
\and
Institut d'Astrophysique de Paris, UMR 7095, CNRS, and Sorbonne Universit\'e, 98 bis boulevard Arago, 75014 Paris, France\label{aff5}
\and
Kavli Institute for Particle Astrophysics \& Cosmology (KIPAC), Stanford University, Stanford, CA 94305, USA\label{aff6}
\and
SLAC National Accelerator Laboratory, 2575 Sand Hill Road, Menlo Park, CA 94025, USA\label{aff7}
\and
Institute for Astronomy, University of Edinburgh, Royal Observatory, Blackford Hill, Edinburgh EH9 3HJ, UK\label{aff8}
\and
Dipartimento di Fisica - Sezione di Astronomia, Universit\`a di Trieste, Via Tiepolo 11, 34131 Trieste, Italy\label{aff9}
\and
INAF-Osservatorio Astronomico di Trieste, Via G. B. Tiepolo 11, 34143 Trieste, Italy\label{aff10}
\and
IFPU, Institute for Fundamental Physics of the Universe, via Beirut 2, 34151 Trieste, Italy\label{aff11}
\and
Department of Physics, University of Oxford, Keble Road, Oxford OX1 3RH, UK\label{aff12}
\and
Ruhr University Bochum, Faculty of Physics and Astronomy, Astronomical Institute (AIRUB), German Centre for Cosmological Lensing (GCCL), 44780 Bochum, Germany\label{aff13}
\and
INAF-Osservatorio Astronomico di Roma, Via Frascati 33, 00078 Monteporzio Catone, Italy\label{aff14}
\and
INFN-Sezione di Roma, Piazzale Aldo Moro, 2 - c/o Dipartimento di Fisica, Edificio G. Marconi, 00185 Roma, Italy\label{aff15}
\and
Universit\"at Bonn, Argelander-Institut f\"ur Astronomie, Auf dem H\"ugel 71, 53121 Bonn, Germany\label{aff16}
\and
Universit\'e Paris-Saclay, CNRS, Institut d'astrophysique spatiale, 91405, Orsay, France\label{aff17}
\and
ESAC/ESA, Camino Bajo del Castillo, s/n., Urb. Villafranca del Castillo, 28692 Villanueva de la Ca\~nada, Madrid, Spain\label{aff18}
\and
INAF-Osservatorio Astronomico di Brera, Via Brera 28, 20122 Milano, Italy\label{aff19}
\and
INFN, Sezione di Trieste, Via Valerio 2, 34127 Trieste TS, Italy\label{aff20}
\and
SISSA, International School for Advanced Studies, Via Bonomea 265, 34136 Trieste TS, Italy\label{aff21}
\and
Dipartimento di Fisica e Astronomia, Universit\`a di Bologna, Via Gobetti 93/2, 40129 Bologna, Italy\label{aff22}
\and
INAF-Osservatorio di Astrofisica e Scienza dello Spazio di Bologna, Via Piero Gobetti 93/3, 40129 Bologna, Italy\label{aff23}
\and
INFN-Sezione di Bologna, Viale Berti Pichat 6/2, 40127 Bologna, Italy\label{aff24}
\and
INAF-Osservatorio Astronomico di Padova, Via dell'Osservatorio 5, 35122 Padova, Italy\label{aff25}
\and
Dipartimento di Fisica, Universit\`a di Genova, Via Dodecaneso 33, 16146, Genova, Italy\label{aff26}
\and
INFN-Sezione di Genova, Via Dodecaneso 33, 16146, Genova, Italy\label{aff27}
\and
Department of Physics "E. Pancini", University Federico II, Via Cinthia 6, 80126, Napoli, Italy\label{aff28}
\and
INAF-Osservatorio Astronomico di Capodimonte, Via Moiariello 16, 80131 Napoli, Italy\label{aff29}
\and
Dipartimento di Fisica, Universit\`a degli Studi di Torino, Via P. Giuria 1, 10125 Torino, Italy\label{aff30}
\and
INFN-Sezione di Torino, Via P. Giuria 1, 10125 Torino, Italy\label{aff31}
\and
INAF-Osservatorio Astrofisico di Torino, Via Osservatorio 20, 10025 Pino Torinese (TO), Italy\label{aff32}
\and
INAF-IASF Milano, Via Alfonso Corti 12, 20133 Milano, Italy\label{aff33}
\and
INFN -- Sezione di Napoli, Via Cinthia 6, 80126, Napoli, Italy\label{aff34}
\and
Dipartimento di Fisica e Astronomia "Augusto Righi" - Alma Mater Studiorum Universit\`a di Bologna, Viale Berti Pichat 6/2, 40127 Bologna, Italy\label{aff35}
\and
Instituto de Astrof\'{\i}sica de Canarias, E-38205 La Laguna, Tenerife, Spain\label{aff36}
\and
Jodrell Bank Centre for Astrophysics, Department of Physics and Astronomy, University of Manchester, Oxford Road, Manchester M13 9PL, UK\label{aff37}
\and
European Space Agency/ESRIN, Largo Galileo Galilei 1, 00044 Frascati, Roma, Italy\label{aff38}
\and
Universit\'e Lyon 1, CNRS/IN2P3, IP2I Lyon, Villeurbanne, France\label{aff39}
\and
Universit\'e Lyon 1, CNRS/IN2P3, IUF, IP2I Lyon, Villeurbanne, France \label{aff40}
\and
Mullard Space Science Laboratory, University College London, Holmbury St Mary, Dorking, Surrey RH5 6NT, UK\label{aff41}
\and
Departamento de F\'isica, Faculdade de Ci\^encias, Universidade de Lisboa, Edif\'icio C8, Campo Grande, PT1749-016 Lisboa, Portugal\label{aff42}
\and
Instituto de Astrof\'isica e Ci\^encias do Espa\c{c}o, Faculdade de Ci\^encias, Universidade de Lisboa, Campo Grande, 1749-016 Lisboa, Portugal\label{aff43}
\and
Department of Astronomy, University of Geneva, ch. d'Ecogia 16, 1290 Versoix, Switzerland\label{aff44}
\and
Institut universitaire de France (IUF), 1 rue Descartes, 75231 PARIS CEDEX 05, France\label{aff45}
\and
INFN-Padova, Via Marzolo 8, 35131 Padova, Italy\label{aff46}
\and
Aix-Marseille Universit\'e, CNRS/IN2P3, CPPM, Marseille, France\label{aff47}
\and
INAF-Istituto di Astrofisica e Planetologia Spaziali, via del Fosso del Cavaliere, 100, 00100 Roma, Italy\label{aff48}
\and
Universit\'e Paris-Saclay, Universit\'e Paris Cit\'e, CEA, CNRS, AIM, 91191, Gif-sur-Yvette, France\label{aff49}
\and
School of Physics, HH Wills Physics Laboratory, University of Bristol, Tyndall Avenue, Bristol, BS8 1TL, UK\label{aff50}
\and
University Observatory, LMU Faculty of Physics, Scheinerstr.~1, 81679 Munich, Germany\label{aff51}
\and
Max Planck Institute for Extraterrestrial Physics, Giessenbachstr. 1, 85748 Garching, Germany\label{aff52}
\and
Universit\"ats-Sternwarte M\"unchen, Fakult\"at f\"ur Physik, Ludwig-Maximilians-Universit\"at M\"unchen, Scheinerstr.~1, 81679 M\"unchen, Germany\label{aff53}
\and
Dipartimento di Fisica "Aldo Pontremoli", Universit\`a degli Studi di Milano, Via Celoria 16, 20133 Milano, Italy\label{aff54}
\and
INFN-Sezione di Milano, Via Celoria 16, 20133 Milano, Italy\label{aff55}
\and
Institute of Theoretical Astrophysics, University of Oslo, P.O. Box 1029 Blindern, 0315 Oslo, Norway\label{aff56}
\and
Caltech/IPAC, 1200 E. California Blvd., Pasadena, CA 91125, USA\label{aff57}
\and
Jet Propulsion Laboratory, California Institute of Technology, 4800 Oak Grove Drive, Pasadena, CA, 91109, USA\label{aff58}
\and
School of Physics and Astronomy, Lancaster University, Lancaster, LA1 4YB, UK\label{aff59}
\and
Felix Hormuth Engineering, Goethestr. 17, 69181 Leimen, Germany\label{aff60}
\and
Technical University of Denmark, Elektrovej 327, 2800 Kgs. Lyngby, Denmark\label{aff61}
\and
Cosmic Dawn Center (DAWN)\label{aff62}
\and
NASA Goddard Space Flight Center, Greenbelt, MD 20771, USA\label{aff63}
\and
Department of Physics and Astronomy, University College London, Gower Street, London WC1E 6BT, UK\label{aff64}
\and
Universit\'e de Gen\`eve, D\'epartement de Physique Th\'eorique and Centre for Astroparticle Physics, 24 quai Ernest-Ansermet, CH-1211 Gen\`eve 4, Switzerland\label{aff65}
\and
Department of Physics, P.O. Box 64, University of Helsinki, 00014 Helsinki, Finland\label{aff66}
\and
Helsinki Institute of Physics, Gustaf H{\"a}llstr{\"o}min katu 2, University of Helsinki, 00014 Helsinki, Finland\label{aff67}
\and
Laboratoire d'etude de l'Univers et des phenomenes eXtremes, Observatoire de Paris, Universit\'e PSL, Sorbonne Universit\'e, CNRS, 92190 Meudon, France\label{aff68}
\and
SKAO, Jodrell Bank, Lower Withington, Macclesfield SK11 9FT, UK\label{aff69}
\and
Centre de Calcul de l'IN2P3/CNRS, 21 avenue Pierre de Coubertin 69627 Villeurbanne Cedex, France\label{aff70}
\and
Dipartimento di Fisica e Astronomia "Augusto Righi" - Alma Mater Studiorum Universit\`a di Bologna, via Piero Gobetti 93/2, 40129 Bologna, Italy\label{aff71}
\and
Department of Physics, Institute for Computational Cosmology, Durham University, South Road, Durham, DH1 3LE, UK\label{aff72}
\and
Universit\'e Paris Cit\'e, CNRS, Astroparticule et Cosmologie, 75013 Paris, France\label{aff73}
\and
CNRS-UCB International Research Laboratory, Centre Pierre Bin\'etruy, IRL2007, CPB-IN2P3, Berkeley, USA\label{aff74}
\and
Telespazio UK S.L. for European Space Agency (ESA), Camino bajo del Castillo, s/n, Urbanizacion Villafranca del Castillo, Villanueva de la Ca\~nada, 28692 Madrid, Spain\label{aff75}
\and
Institut de F\'{i}sica d'Altes Energies (IFAE), The Barcelona Institute of Science and Technology, Campus UAB, 08193 Bellaterra (Barcelona), Spain\label{aff76}
\and
Port d'Informaci\'{o} Cient\'{i}fica, Campus UAB, C. Albareda s/n, 08193 Bellaterra (Barcelona), Spain\label{aff77}
\and
European Space Agency/ESTEC, Keplerlaan 1, 2201 AZ Noordwijk, The Netherlands\label{aff78}
\and
Waterloo Centre for Astrophysics, University of Waterloo, Waterloo, Ontario N2L 3G1, Canada\label{aff79}
\and
Department of Physics and Astronomy, University of Waterloo, Waterloo, Ontario N2L 3G1, Canada\label{aff80}
\and
Perimeter Institute for Theoretical Physics, Waterloo, Ontario N2L 2Y5, Canada\label{aff81}
\and
Space Science Data Center, Italian Space Agency, via del Politecnico snc, 00133 Roma, Italy\label{aff82}
\and
Centre National d'Etudes Spatiales -- Centre spatial de Toulouse, 18 avenue Edouard Belin, 31401 Toulouse Cedex 9, France\label{aff83}
\and
Institute of Space Science, Str. Atomistilor, nr. 409 M\u{a}gurele, Ilfov, 077125, Romania\label{aff84}
\and
Dipartimento di Fisica e Astronomia "G. Galilei", Universit\`a di Padova, Via Marzolo 8, 35131 Padova, Italy\label{aff85}
\and
Instituto de F\'isica Te\'orica UAM-CSIC, Campus de Cantoblanco, 28049 Madrid, Spain\label{aff86}
\and
Institut de Recherche en Astrophysique et Plan\'etologie (IRAP), Universit\'e de Toulouse, CNRS, UPS, CNES, 14 Av. Edouard Belin, 31400 Toulouse, France\label{aff87}
\and
Universit\'e St Joseph; Faculty of Sciences, Beirut, Lebanon\label{aff88}
\and
Departamento de F\'isica, FCFM, Universidad de Chile, Blanco Encalada 2008, Santiago, Chile\label{aff89}
\and
Universit\'e C\^{o}te d'Azur, Observatoire de la C\^{o}te d'Azur, CNRS, Laboratoire Lagrange, Bd de l'Observatoire, CS 34229, 06304 Nice cedex 4, France\label{aff90}
\and
Centre for Electronic Imaging, Open University, Walton Hall, Milton Keynes, MK7~6AA, UK\label{aff91}
\and
Centro de Investigaciones Energ\'eticas, Medioambientales y Tecnol\'ogicas (CIEMAT), Avenida Complutense 40, 28040 Madrid, Spain\label{aff92}
\and
Niels Bohr Institute, University of Copenhagen, Jagtvej 128, 2200 Copenhagen, Denmark\label{aff93}
\and
Universidad Polit\'ecnica de Cartagena member of European University of Technology EUt+, Departamento de Electronica y Tecnolog\'ia de Computadoras, Plaza del Hospital 1, Cartagena, 30202, Spain\label{aff94}
\and
Institute of Space Sciences (ICE, CSIC), Campus UAB, Carrer de Can Magrans, s/n, 08193 Barcelona, Spain\label{aff95}
\and
Institut d'Estudis Espacials de Catalunya (IEEC),  Edifici RDIT, Campus UPC, 08860 Castelldefels, Barcelona, Spain\label{aff96}
\and
Kapteyn Astronomical Institute, University of Groningen, PO Box 800, 9700 AV Groningen, The Netherlands\label{aff97}
\and
Dipartimento di Fisica e Scienze della Terra, Universit\`a degli Studi di Ferrara, Via Giuseppe Saragat 1, 44122 Ferrara, Italy\label{aff98}
\and
Istituto Nazionale di Fisica Nucleare, Sezione di Ferrara, Via Giuseppe Saragat 1, 44122 Ferrara, Italy\label{aff99}
\and
ICSC - Centro Nazionale di Ricerca in High Performance Computing, Big Data e Quantum Computing, Via Magnanelli 2, Bologna, Italy\label{aff100}
\and
INAF, Istituto di Radioastronomia, Via Piero Gobetti 101, 40129 Bologna, Italy\label{aff101}
\and
INFN-Bologna, Via Irnerio 46, 40126 Bologna, Italy\label{aff102}
\and
Astronomical Observatory of the Autonomous Region of the Aosta Valley (OAVdA), Loc. Lignan 39, I-11020, Nus (Aosta Valley), Italy\label{aff103}
\and
Department of Mathematical Physics, Institute of Physics, University of S\~ao Paulo, R. do Mat\~ao 1371, 05508-090, S\~ao Paulo, SP, Brazil\label{aff104}
\and
Universidad de La Laguna, Dpto. Astrof\'\i sica, E-38206 La Laguna, Tenerife, Spain\label{aff105}
\and
Oskar Klein Centre for Cosmoparticle Physics, Department of Physics, Stockholm University, Stockholm, SE-106 91, Sweden\label{aff106}
\and
Astrophysics Group, Blackett Laboratory, Imperial College London, London SW7 2AZ, UK\label{aff107}
\and
Univ. Grenoble Alpes, CNRS, Grenoble INP, LPSC-IN2P3, 53, Avenue des Martyrs, 38000 Grenoble, France\label{aff108}
\and
Dipartimento di Fisica, Sapienza Universit\`a di Roma, Piazzale Aldo Moro 2, 00185 Roma, Italy\label{aff109}
\and
Institut d'Astrophysique de Paris, 98bis Boulevard Arago, 75014, Paris, France\label{aff110}
\and
ICL, Junia, Universit\'e Catholique de Lille, LITL, 59000 Lille, France\label{aff111}
\and
Center for Astrophysics and Cosmology, University of Nova Gorica, Nova Gorica, Slovenia\label{aff112}
\and
Department of Astronomy, Indiana University, 727 East Third Street, Bloomington, IN 47405, USA\label{aff113}
\and
CERCA/ISO, Department of Physics, Case Western Reserve University, 10900 Euclid Avenue, Cleveland, OH 44106, USA\label{aff114}
\and
Laboratoire Univers et Th\'eorie, Observatoire de Paris, Universit\'e PSL, Universit\'e Paris Cit\'e, CNRS, 92190 Meudon, France\label{aff115}
\and
Departamento de F{\'\i}sica Fundamental. Universidad de Salamanca. Plaza de la Merced s/n. 37008 Salamanca, Spain\label{aff116}
\and
IRFU, CEA, Universit\'e Paris-Saclay 91191 Gif-sur-Yvette Cedex, France\label{aff117}
\and
Universiteit Gent, Department of Physics and Astronomy, Proeftuinstraat 86 N3, 9000 Ghent, Belgium
\label{aff118}
\and
Konkoly Observatory, HUN-REN CSFK, MTA Centre of Excellence, Budapest, Konkoly Thege Mikl\'os {\'u}t 15-17. H-1121, Hungary\label{aff119}
\and
MTA-CSFK Lend\"ulet Large-Scale Structure Research Group, Konkoly-Thege Mikl\'os \'ut 15-17, H-1121 Budapest, Hungary\label{aff120}
\and
Universit\'e de Strasbourg, CNRS, Observatoire astronomique de Strasbourg, UMR 7550, 67000 Strasbourg, France\label{aff121}
\and
Scuola Superiore Meridionale, Via Mezzocannone 4, 80138, Napoli, Italy\label{aff122}
\and
California Institute of Technology, 1200 E California Blvd, Pasadena, CA 91125, USA\label{aff123}
\and
Instituto de Astrof\'isica e Ci\^encias do Espa\c{c}o, Faculdade de Ci\^encias, Universidade de Lisboa, Tapada da Ajuda, 1349-018 Lisboa, Portugal\label{aff124}
\and
Institute of Cosmology and Gravitation, University of Portsmouth, Portsmouth PO1 3FX, UK\label{aff125}
\and
Department of Physics \& Astronomy, University of California Irvine, Irvine CA 92697, USA\label{aff126}
\and
Institute for Astronomy, University of Hawaii, 2680 Woodlawn Drive, Honolulu, HI 96822, USA\label{aff127}
\and
Universidad Polit\'ecnica de Cartagena member of European University of Technology EUt+, Departamento F\'isica Aplicada, Campus Muralla del Mar, Cartagena, 30202, Spain\label{aff128}
\and
Instituto de F\'isica de Cantabria, Edificio Juan Jord\'a, Avenida de los Castros, 39005 Santander, Spain\label{aff129}
\and
Univ. Grenoble Alpes, CNRS, IPAG, 38000 Grenoble, France\label{aff130}
\and
Department of Mathematics and Physics E. De Giorgi, University of Salento, Via per Arnesano, CP-I93, 73100, Lecce, Italy\label{aff131}
\and
INFN, Sezione di Lecce, Via per Arnesano, CP-193, 73100, Lecce, Italy\label{aff132}
\and
INAF-Sezione di Lecce, c/o Dipartimento Matematica e Fisica, Via per Arnesano, 73100, Lecce, Italy\label{aff133}
\and
Department of Computer Science, Aalto University, PO Box 15400, Espoo, FI-00 076, Finland\label{aff134}
\and
DARK, Niels Bohr Institute, University of Copenhagen, Jagtvej 155, 2200 Copenhagen, Denmark\label{aff135}
\and
Department of Physics, Centre for Extragalactic Astronomy, Durham University, South Road, Durham, DH1 3LE, UK\label{aff136}
\and
Astrophysics Research Centre, University of KwaZulu-Natal, Westville Campus, Durban 4041, South Africa\label{aff137}
\and
School of Mathematics, Statistics \& Computer Science, University of KwaZulu-Natal, Westville Campus, Durban 4041, South Africa\label{aff138}
\and
Department of Physics and Astronomy, Vesilinnantie 5, University of Turku, 20014 Turku, Finland\label{aff139}
\and
Finnish Centre for Astronomy with ESO (FINCA), Quantum, Vesilinnantie 5, University of Turku, 20014 Turku, Finland\label{aff140}
\and
Serco for European Space Agency (ESA), Camino bajo del Castillo, s/n, Urbanizacion Villafranca del Castillo, Villanueva de la Ca\~nada, 28692 Madrid, Spain\label{aff141}
\and
Department of Physics and Helsinki Institute of Physics, Gustaf H\"allstr\"omin katu 2, University of Helsinki, 00014 Helsinki, Finland\label{aff142}
\and
Ohio University, Physics \& Astronomy Department,1 Ohio University, Athens, OH 45701, USA\label{aff143}
\and
Brazilian Center for Research in Physics (CBPF), Dr. Xavier Sigaud st. 150, zip 22290-180, Rio de Janeiro, RJ, Brazil\label{aff144}
\and
Institute for Theoretical Particle Physics and Cosmology (TTK), RWTH Aachen University, 52056 Aachen, Germany\label{aff145}
\and
INAF-Osservatorio Astrofisico di Arcetri, Largo E. Fermi 5, 50125, Firenze, Italy\label{aff146}
\and
Centro de Astrof\'{\i}sica da Universidade do Porto, Rua das Estrelas, 4150-762 Porto, Portugal\label{aff147}
\and
Instituto de Astrof\'isica e Ci\^encias do Espa\c{c}o, Universidade do Porto, CAUP, Rua das Estrelas, PT4150-762 Porto, Portugal\label{aff148}
\and
Dipartimento di Fisica, Universit\`a di Roma Tor Vergata, Via della Ricerca Scientifica 1, Roma, Italy\label{aff149}
\and
INFN, Sezione di Roma 2, Via della Ricerca Scientifica 1, Roma, Italy\label{aff150}
\and
HE Space for European Space Agency (ESA), Camino bajo del Castillo, s/n, Urbanizacion Villafranca del Castillo, Villanueva de la Ca\~nada, 28692 Madrid, Spain\label{aff151}
\and
Dipartimento di Fisica ``G. Occhialini", Universit\`a degli Studi di Milano Bicocca, Piazza della Scienza 3, 20126 Milano, Italy\label{aff152}
\and
Department of Astrophysics, University of Zurich, Winterthurerstrasse 190, 8057 Zurich, Switzerland\label{aff153}
\and
Theoretical astrophysics, Department of Physics and Astronomy, Uppsala University, Box 524, 751 20 Uppsala, Sweden\label{aff154}
\and
Mathematical Institute, University of Leiden, Einsteinweg 55, 2333 CA Leiden, The Netherlands\label{aff155}
\and
Institute of Astronomy, University of Cambridge, Madingley Road, Cambridge CB3 0HA, UK\label{aff156}
\and
Department of Physics \& Astronomy, University of Sussex, Brighton BN1 9QH, UK\label{aff157}
\and
Kobayashi-Maskawa Institute for the Origin of Particles and the Universe, Nagoya University, Chikusa-ku, Nagoya, 464-8602, Japan\label{aff158}
\and
Institute for Particle Physics and Astrophysics, Dept. of Physics, ETH Zurich, Wolfgang-Pauli-Strasse 27, 8093 Zurich, Switzerland\label{aff159}
\and
Department of Astrophysical Sciences, Peyton Hall, Princeton University, Princeton, NJ 08544, USA\label{aff160}
\and
Fakult\"at f\"ur Physik, Universit\"at Bielefeld, Postfach 100131, 33501 Bielefeld, Germany\label{aff161}
\and
School of Mathematics, Statistics and Physics, Newcastle University, Herschel Building, Newcastle-upon-Tyne, NE1 7RU, UK\label{aff162}
\and
Space physics and astronomy research unit, University of Oulu, Pentti Kaiteran katu 1, FI-90014 Oulu, Finland\label{aff163}}

\abstract{
Inferring robust, unbiased cosmological constraints from weak-lensing cosmic shear surveys requires accurate shape measurements that depend heavily on modelling the instrument point-spread function (PSF). With broad-band imaging surveys,  the PSF’s chromaticity makes it necessary to include a dependence of the effective PSF models on galaxies' spectral energy distributions (SEDs). Spatial variations in SEDs across galaxy images, especially for broad-band filters, introduce a further bias known as colour gradient (CG). In this work, we determine the contribution of CG to shape measurements for the first data release of \Euclid (DR1). To achieve this, we simulate artificially sheared \Euclid-like galaxy images with and without the CG contribution, accounting for the full complexity of the \Euclid PSF. We include the CG by sampling from a deep generative model trained on \textit{Hubble} Space Telescope (HST) multi-band data covering the \Euclid \IE bandpass. We compare galaxy shape measurements in the two sets to infer CG using both methods used for Euclid DR1, \lensmc and \metacal. Overall, we find a CG contribution to the multiplicative bias at the level of $\Delta m\sim 2\times 10^{-3}$, which shows a strong correlation with galaxy colour and weakly depends on the tomographic redshift bin, as well as additive bias differences of up to $\Delta c\sim 1\times 10^{-4}$. We also compare our findings to matching simulations with parametric galaxy shapes, finding negligible differences in the CG contribution compared to the more realistic deep learning-generated morphology case. Finally, we check for the impact of the size of the weight function applied in the \metacal shape measurement, finding an increase when reducing this size. 
}

\titlerunning{Shear bias from colour gradients for \Euclid}
\authorrunning{Euclid Collaboration: B. Csizi et al.}
   
\maketitle
    

\section{\label{sc:Intro} Introduction}

Measuring the cosmic shear signal, which describes the distortions of source galaxy shapes via gravitational lensing by large-scale structure along the line of sight, is a powerful tool for understanding the dark sector and the associated cosmological parameters with next-generation weak lensing surveys such as \Euclid \citep{Laureijs11, EuclidSkyOverview}, the \textit{Nancy Grace Roman} Telescope \citep{Spergel2015}, and the Legacy Survey of Space and Time (LSST) at the Vera C. Rubin Observatory \citep{Ivezic2019}. Given the combination of the unprecedented statistical volume of the \Euclid survey and the tight calibration requirements for the weak lensing target accuracy, the systematic uncertainties need to be carefully analysed. A large contribution to that end arises from the point-spread function (PSF; \citealt{Paulin-Henriksson2008,Massey2013}), which encompasses distortions and blurring due to the telescope and detector optics, as well as from the atmosphere for ground-based observations \citep[see for a review e.g.][]{Liaudat2023}. As part of the accurate modelling, the various effects of the PSF's wavelength dependence on the shape measurement also have to be considered \citep{Cypriano2010, Eriksen2018}. This includes a second-order effect termed colour gradient (CG) bias \citep{Voigt2012, Semboloni2013}. Modern shape measurement methods specifically account for the PSF by either moments-based corrections \citep[e.g. KSB, ][]{Kaiser1995, Hoekstra1998}, via a response correction obtained by injecting additional shear as with \metacal \citep{Sheldon2017, Huff2017}, or by convolution of parametric profiles with a model PSF for shape fitting algorithms such as \lensmc \citep{EP-Congedo}. In all of these cases, a PSF is needed on a per-galaxy basis, usually assumed constant across the galaxy's light distribution and modelled to account for the galaxy's SED based on its integrated photometry.

A bias from spatial variation in PSF chromaticity can enter the shear measurement in several ways. On one hand, assuming a constant effective PSF based on a photometric estimate of the effective galaxy SED is inaccurate, as the colour of extended objects varies with radius. This would in principle require different PSF models for different parts of the galaxy, which heavily increased the complexity of the PSF fitting and shape measurement. Second, the use of a weight function during shape measurement can either enhance or reduce the CG bias, depending on the galaxy’s spatial colour distribution and the chosen weight function. Applying, for example, a radial weight function to suppress noise contributions results in an over-weighting of bright galaxy centres, leading to overall redder colours and hence effective SED differences between PSF modelling and shape measurement. Both moments-based and profile fitting methods are equivalent in this sense, as the fitted profile acts just like a weight function. The CG bias $m^\mathrm{CG}$ scales with $m^\mathrm{CG}\propto(\Delta\lambda)^2$, where $\Delta\lambda$ designates the width of the filter bandpass \citep{Semboloni2013}. Its magnitude additionally depends on the chromaticity of the PSF, as, for example, characterised by the wavelength dependecy of its size $R_\mathrm{PSF}$. In the absence of PSF chromaticity, which in this example would mean if $\partial R_\mathrm{PSF}/\partial\lambda=0$, spatial variations in the galaxy SED would not give rise to such a bias. While this might be irrelevant for surveys where galaxy shapes are measured in narrower bandpasses or where the PSFs are not diffraction-limited, as previously shown for LSST by \cite{Kamath2020}, it will be relevant for the \Euclid mission. Therein, weak lensing science is performed in the broad \IE band of the VIS instrument \citep{EuclidSkyVIS} between 550\,nm and 950\,nm and the PSF is diffraction-limited. 

Previous studies of \Euclid-like setups by \citet{Voigt2012}, \citet{Semboloni2013}, and \citeauthor{Er2018} (\citeyear{Er2018}; \citetalias{Er2018} hereafter) have demonstrated the importance of CG for shear calibration, with potential multiplicative shear biases of a few times $10^{-3}$. Recent studies on HST observations by \cite{Welikala2025} showed a clear correlation between the magnitude of the colour gradients and the rest-frame $V-i$ colour of the galaxy and therefore also with the environment, potentially resulting in environment-dependent shear biases. Additionally, \cite{Semboloni2013} found that the magnitude of the CG bias also depends on the galaxy SED and the relative size of the PSF in comparison to the galaxy. This in turn means that $m^\mathrm{CG}$ is correlated with the underlying galaxy population of the sample, as the stellar content and the dust and gas distributions of galaxies dominate their SEDs. Moreover, colour gradients are by extension also correlated with morphology \citep{LaBarbera2010, Kennedy2016} and thus with redshift \citep{Abraham1996, Conselice2005, Bundy2005}, although not as strongly as with the rest-frame colour (\citetalias{Er2018}; \citealp{Welikala2025}).

The aforementioned pioneering studies were a proof-of-concept that the bias can be calibrated for Stage-IV space-based surveys, but assumed only parametric decompositions of simulated galaxies into redder bulges and bluer disks or bulge+disk fits on HST observations. But even with morphological complexity exceeding simple parametric models, this would not match real data exactly, as both red and blue contributions of the overall galaxy are not limited to just the bulge or the disk. Instead, a full model of the galaxy in at least two narrower bands is needed to accurately model colour gradients to the precision required for \Euclid (\citealp{Semboloni2013}; \citetalias{Er2018}). Building on these studies, we here present a method determine CG biases using realistic galaxy morphologies rather than parametric bulge--disc models. To this end, we extend the deep learning model presented in \cite{EP-Csizi} to multiple colour channels and train it on HST/CANDELS data \citep{Koekemoer2011, Grogin2011, Stefanon2017} in the F606W, F814W, F125W, and F160W bands, to obtain joint colour and morphological information. These are used to simulate multiple measurement branches for comparison of the effect from colour gradients for parametric and realistic morphologies. We measure the shears and determine the biases in all branches using different shape measurement codes, as a function of \Euclid-like tomographic redshift bin, as well as galaxy colour.   

In Sect. \ref{sc:CGDesc}, we introduce the mathematical framework and the physical origin of the CG bias. In Sect. \ref{sc:Methods}, we describe the generative model with the corresponding training data, as well as the shape measurement codes used for the estimation of the bias later on. The simulations of the different measurement branches are detailed in Sect. \ref{sc:Simulations}, including the input catalogue, the SED library, the PSF model, the simulation size, and tomographic binning scheme. In Sect. \ref{sc:Results}, the results for the shear bias differences estimate are presented as a function of tomographic redshift and galaxy colour, after which the impact of complex morphology on the CG bias is investigated. Finally, in Sect. \ref{sc:Conc}, we summarise our findings and provide an outlook on future work and the calibration of the Euclid Data Release 1 \citep[DR1,][]{DR1cite}.

\section{\label{sc:CGDesc} Origin of colour gradient bias}
The origin of the colour gradient bias can be mathematically derived, which we will shortly summarise here \citep{Semboloni2013}. Considering an observed galaxy image $I_\mathrm{obs}(\vec{\theta})$ with pixel positions $\vec{\theta}$, we can write this as a convolution of the intrinsic wavelength-dependent flux $f(\vec{\theta}, \lambda)$ and the PSF $\Pi(\vec{\theta}, \lambda)$, multiplied by the filter transmission $T(\lambda)$ and integrated over the filter width $\Delta\lambda$,
\begin{equation}
    I_\mathrm{obs}(\vec{\theta}) = 
    \int_{\Delta\lambda} T(\lambda)\, 
    \left[\left(f \star \Pi\right)
    (\vec{\theta}, \lambda)\right]\; \mathrm{d}\lambda\,.
\end{equation}
Here, $\star$ denotes a convolution operation. For PSF modelling, an effective SED is determined for each object, given its photometric fluxes in different bands, integrated over the full object area at pixel positions $\vec{\theta}$,
\begin{equation}
    S_\mathrm{eff}(\lambda) = \int f(\vec{\theta}, \lambda)
    \;\mathrm{d}^2\theta\,.
\end{equation}
One can thus define an effective PSF of the observed object according to 
\begin{equation}
    \Pi_\mathrm{eff}(\vec{\theta}) = \int_{\Delta\lambda}
    S_\mathrm{eff}(\lambda)\;\Pi(\vec{\theta}, \lambda)\;T(\lambda)
    \; \mathrm{d}\lambda\,,
\end{equation}
where $\Pi(\vec{\theta}, \lambda)$ is a PSF model at each sampled wavelength of the SED. This effective PSF does not capture any spatial variation across the galaxy profile and will therefore not be fully accounted for during the shear estimate.

\begin{figure*}
    \centering
    \includegraphics[width=2.0\columnwidth]{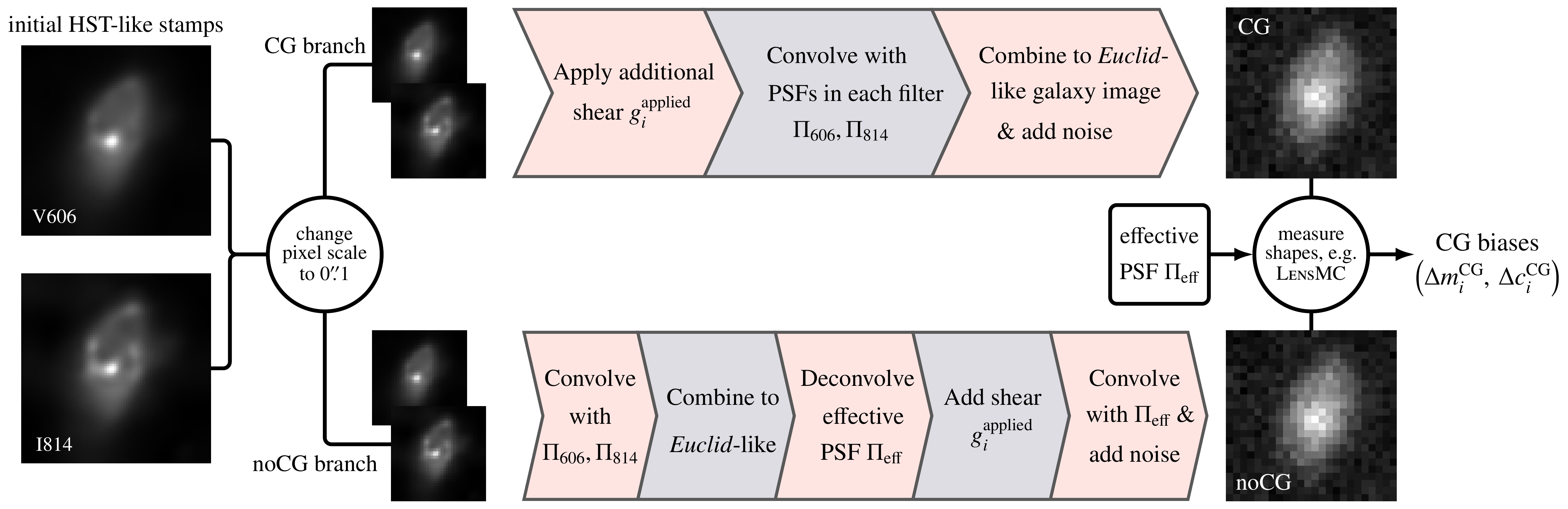}
    \caption{Overview of the process of converting V606 and I814 stamps output from the generative model into \Euclid \IE band objects, both with CG (upper branch) and without CG (lower branch). The combination of the two separate filter images follows the weighted sum of the fluxes using the weights determined by \cite{EP-Bergamini}, as decribed in Sect.~\ref{sc:Methods}.}
    \label{fig:overview-euclidization}
\end{figure*}

Additionally, the weighting of the galaxy profile during shear measurement influences this effect. While no weighting is applied during the estimation of the effective PSFs and SEDs, any shape measurement code relies on a weight function to reduce noise effects. In the idealised noise-free case, where the PSF-corrected surface-brightness profile can be integrated over an infinite domain, the galaxy ellipticity can be expressed in terms of its unweighted quadrupole brightness moments $Q_{ij}^\mathrm{0}$, for example with 
\begin{equation}
    \epsilon = \epsilon_1 + \mathrm{i}\epsilon_2 = 
    \frac{Q_{11}^\mathrm{0} - Q_{22}^\mathrm{0} 
          + 2\mathrm{i}Q_{12}^\mathrm{0}}
         {Q_{11}^\mathrm{0} + Q_{22}^\mathrm{0} 
         +2\,\left[
             Q_{11}^\mathrm{0}Q_{22}^\mathrm{0} 
             - \left(Q_{12}^\mathrm{0}\right)^2
          \right]^{1/2}}\,, 
\end{equation}
where the moments $Q_{ij}^0$ themselves depend on the PSF-corrected image $I_\mathrm{0}(\vec{\theta})$ following 
\begin{equation}
    Q_{ij}^\mathrm{0} = \frac{\int I_\mathrm{0}(\vec{\theta})\,
     \theta_i\theta_j\,\text{d}^2\theta}
    {\int I_\mathrm{0}(\vec{\theta})\,
    \text{d}^2 \theta}\,.
\end{equation}
Here, $\vec{\theta}=(\theta_i, \theta_j)^T$ are the respective Cartesian image coordinates, which are the image pixels. In reality, however, when $I_\mathrm{0}(\vec{\theta})$ is not known, the observed quadrupole moments depend on the PSF and a (typically Gaussian) weight function $\mathcal{W}(\vec{\theta})$ via
\begin{equation}
    Q_{ij}^\mathrm{obs} = \frac{\int_{\Delta\lambda}\text{d}\lambda
    \int T(\lambda)\,
    \left[\left(I_0 \star \Pi\right)
    (\vec{\theta}, \lambda)\right] 
     \,\theta_i\theta_j\,\mathcal{W}(\vec{\theta})\; \text{d}^2\theta
     }
    {\int_{\Delta\lambda}\text{d}\lambda
    \int T(\lambda)\,
    \left[\left(I_0 \star \Pi\right)
    (\vec{\theta}, \lambda)\right] 
    \mathcal{W}(\vec{\theta})\,
    \text{d}^2 \theta}\,, 
\end{equation}
and an ellipticity can be derived by accounting for effects from the PSF, following, for example, the KSB formalism \citep{Kaiser1995, Luppino1997, Hoekstra1998}. For shape fitting methods such as \textsc{im3shape} \citep{Zuntz2013}, \textit{lens}fit \citep{Miller2007}, or \lensmc \citep{EP-Congedo} on the other hand, a model PSF-convolved profile $I_\mathrm{m}$, 
\begin{equation}
    I_\mathrm{m}(\vec{\theta}; \epsilon,\psi,\phi) = 
        I_0^\mathrm{m}(\vec{\theta}; \epsilon, \psi, \phi)
        \star \Pi_\mathrm{eff}(\vec{\theta})\, ,
\end{equation}
with an associated ellipticity $\epsilon$ is assumed, where $\psi, \phi$ are the intrinsic and linear nuisance parameters of the model and $I_0^\mathrm{m}(\epsilon, \psi, \phi)$ is the model intrinsic profile based on a parametric model such as a Sérsic profile \citep{Sersic1963}. This again uses the effective PSF and acts as the weight function by itself, thereby also biasing the shear estimate due to CG. In that case, the effect might be reduced if separate PSFs are used for bulge and disk models of the galaxy, which complicates the PSF modelling heavily. The CG bias depends on the width of the filter band-pass $\Delta\lambda$ and the shape of $\mathcal{W}(\vec{\theta})$, or the shape of the best-fit model, where a smaller weight function or a broader band-pass leads to a larger bias \citep{Semboloni2013}.

For the \metacal \citep{Sheldon2017} algorithm however, which will be described in more detail later on, its procedure of measuring the response to an additional shear makes it prone to suffer from colour gradient biases too. This is due to the fact that artificial shear is applied after the overall chromatic PSF has already mixed the light distributions from regions with different SEDs, so the measured response no longer matches the true shear response of the underlying galaxy. 

This shows that the CG bias is a necessary consideration no matter which type of shear measurement code is used. The exact magnitude of the bias for \Euclid and its designated shear measurement algorithms still needs to be accurately determined as a function of redshift tomography, galaxy colour, and potentially more galaxy properties (\citealp{Voigt2012, Semboloni2013}; \citetalias{Er2018}). This requires a method to create matching simulations of galaxies with and without colour gradients. The procedure, based on the methods described by \cite{Semboloni2013}, \citetalias{Er2018}, and \cite{Kamath2020}, is schematically visualized in Fig.~\ref{fig:overview-euclidization}, and is described in more detail in Sect.~\ref{sc:Simulations}. In short, a generative model is used to create postage stamps of galaxies in two HST bands, which are then combined into \Euclid VIS band images with and without colour gradients, using different steps of convolutions with band-specific and effective PSFs. The resulting images are then used to measure the shear bias differences between these two branches.

\section{\label{sc:Methods} Methods}

To determine CG biases from image simulations, realistic multi-band galaxy images first have to be generated and then their shapes have to be measured. In this section, we describe the deep learning model used to generate the galaxy morphologies and the two shape measurement codes applied in the analysis.

\subsection{Deep learning model}

We first briefly describe the deep learning model that is used to generate realistic galaxy shapes in multiple bands for the detailed CG bias analysis. The model is an extension of the neural network presented in \cite{EP-Csizi}, where its performance was validated and applied to determine initial estimates of the biases from complex galaxy morphology itself.

The network architecture consists of a manual latent space compression via the wavelet scattering transform \citep[WST,][]{Mallat2012}. This transform is defined via a set of convolutions of the input image $I_\mathrm{obs}(\vec{\theta})$ by a family of wavelet filters $\{\psi_\lambda\}_{j,l}$, where $j\in\mathbb{Z}, J\geq j > 0$ is a range of scales at which the filters are applied and $l\in\mathbb{Z}, L \geq l > 0$ defines a set of rotations, with $J=8$ and $L=4$ in this case. The second-order scattering fields are then given by
\begin{equation}
\label{eq:scattering-fields}
s_2^{j_1, j_2, l_2} = \left\langle\left\langle\left|  \left|I_\mathrm{obs}(\vec{\theta}) \star
\{\psi_\lambda\}_{j_1,l_1}\right|\star  
\{\psi_\lambda\}_{j_2,l_2}
\right|\right\rangle\right\rangle_{l_1}\, , \;\;\; j_2>j_1\,,
\end{equation}
where $j_i, l_i$ are the different angles and scales of the two wavelet filter sets, $\langle\dots\rangle$ denotes an average over the field, and $\langle\dots\rangle_{l_1}$ is an average over the angles $l_1$.

The encoder part of the network consists of a compression of training and test image batches via the WST, followed by a principal component analysis (PCA) on the scattering fields to create a latent space vector of fixed dimension. Afterwards, a fully connected layer and a set of convolutional layers act as the decoder side of the generative model. We train the network with an $L^2$ loss function. So far, this model has been applied with a single colour channel. We expanded it in this work to include multiple HST bands and account for larger postage stamps than before. An overview of the model architecture can be found in Appendix \ref{apdx:genmodarch}, and a more detailed description in \cite{EP-Csizi}.

\subsubsection{Training data}

\begin{figure}
\centering
\includegraphics[width=1.0\columnwidth]{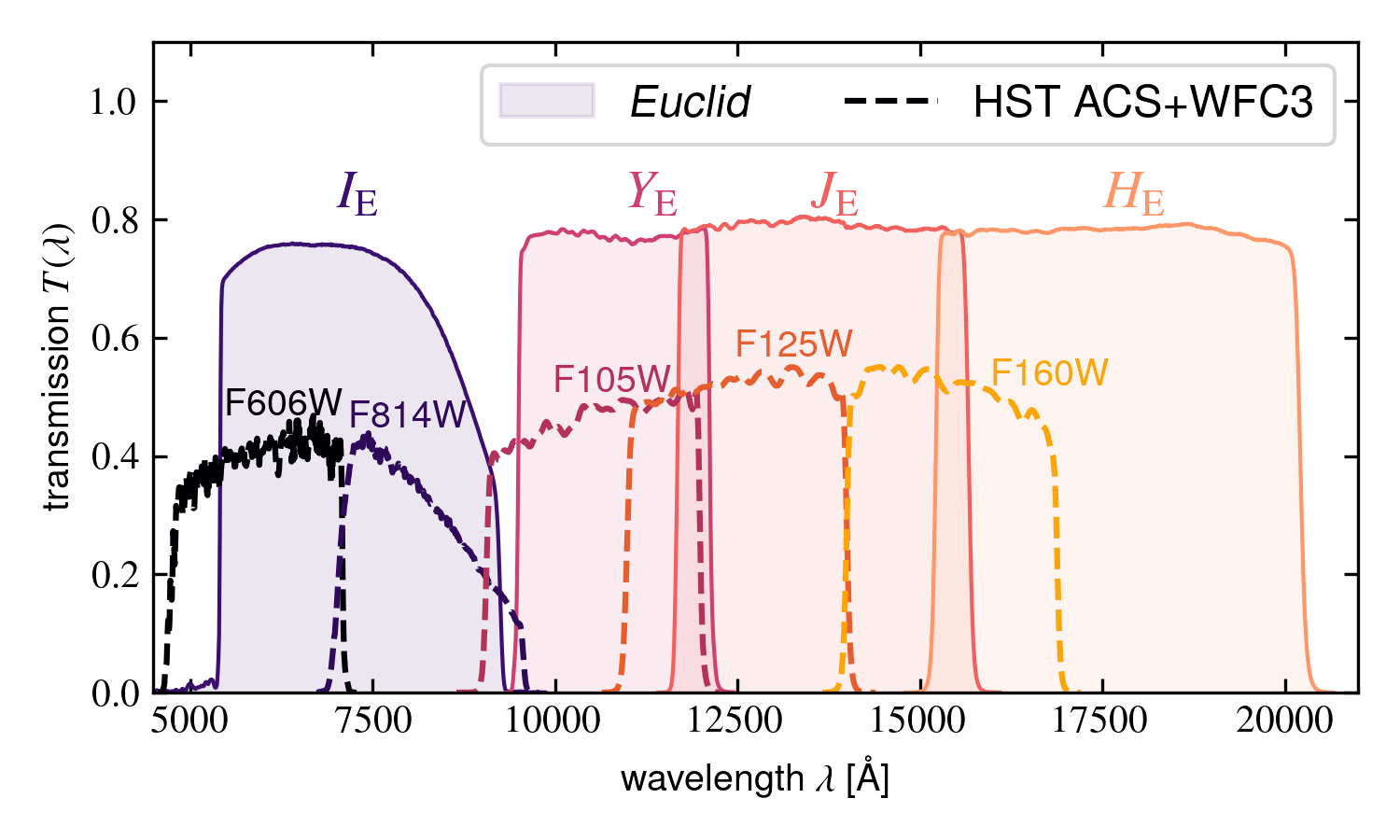}
\caption{Transmission plots for the \Euclid VIS \IE and NISP \YE, \JE, \HE filters (solid). Also shown are the HST filters F606W, F814W, F105W, F125W, and F160W (dashed) that overlap with the \Euclid filters.}
\label{fig:euclid-hst-transmission}
\end{figure}

To determine CG biases in \Euclid-like simulations, a single HST filter band is insufficient. The \IE filter of the \Euclid visible imager VIS \citep{Cropper16, EuclidSkyVIS} covers the F814W and F606W bands of the HST Advanced Camera for Surveys (ACS) bands, while the \Euclid near-infrared instrument’s \citep[NISP,][]{Schirmer-EP18, EuclidSkyNISP, EuclidSkyNISPCU} \YE, \JE, and \HE filters are partly covered by the HST Wide Field Camera 3 (WFC3) bands F105W, F125W, and F160W. We show in Fig. \ref{fig:euclid-hst-transmission} the transmission curves for the \Euclid and HST filters.

The generative model was previously trained on the \textsc{GalSim} \citep{Rowe2015} F814W (hereafter, I814) postage stamp sample from the COSMOS survey \citep{Scoville2007}, consisting of  $\sim60\,000$ deblended galaxies down to $\mathrm{I814}=23.5$. To accurately simulate galaxies with colour gradients, however, we need multiple bands and full coverage of the \Euclid \IE band, as well as fainter magnitude limits. Therefore, we create a new sample of training stamps, for which we rely on the data products from the CANDELS program \citep{Koekemoer2011, Grogin2011, Stefanon2017}. We use the CANDELS mosaics, photometry and photometric redshifts in the COSMOS field, the Extended Groth Strip \citep[EGS,][]{Davis2007}, the Great Observatories Origins Deep Survey (GOODS) North and South fields \citep{Giavalisco2004}, and the UKIDSS Ultra Deep Survey Field \citep[UDS,][]{Lawrence2007, Cirasuolo2007}.

Since the CANDELS catalogue contains no \Euclid \IE magnitudes, we express \IE-band flux as a linear combination of HST bands, as we later want to simulate \Euclid-like galaxies. In \cite{EP-Bergamini}, the authors derived weights for such a combination as a weighted sum, using the overlap in the transmission curves,
\begin{equation}
f_\mathrm{E} = \sum_j w_{j\rightarrow \mathrm{E}}\,f_j\, ,
\end{equation}
where $f_\mathrm{E}$ is the flux in a \Euclid band, $f_j$ are the fluxes in $j$ different HST bands, and $w_{j\rightarrow \mathrm{E}}$ are the associated weights. In the case of the VIS band, the corresponding F606W (hereafter, V606) and I814W bands can be used to model an \IE magnitude using the weights
\begin{equation}
w_{\mathrm{V606}\rightarrow \IE} = 0.542\,; \;\;\;\;
w_{\mathrm{I814}\rightarrow \IE} = 0.458\, . \
\end{equation}

This could also be done empirically, as deep COSMOS observations in the \IE band were taken during the phase diversity calibration campaign after the commissioning of the \Euclid satellite \citep{EROData}, as well as EGS observations publicly available in the Euclid Quick Data Release 1 \citep[Q1,][]{Q1-TP001}, and Euclid Wide Survey processings of the COSMOS field as part of DR1 \citep{DR1-TP001, DR1-TP009}. However, this is not necessary for now, as we only need this combination procedure for two steps: first, sample selection in the training data and subsequent conditional sampling; and second, combining the generated images in separate HST bands into a \Euclid like image. Therefore, slight potential mismatches in magnitudes between real \Euclid data and this simplified linear combination from HST filters should not influence the results significantly, as the simulated galaxies are then sampled and drawn at the correct VIS input catalogue flux, preserving the target magnitude distribution.

After calculating corresponding \IE fluxes, we select galaxies from the catalogues with $\IE\leq 25.0$, which is above the target limit for weak lensing analysis in \Euclid at $\IE=24.5$, and a signal-to-noise ratio of $\mathrm{S/N}>10$. We also discard galaxies at the mosaic edges. We then draw the selected galaxies on cutouts of fixed size $128\times128$ pixels and a pixel scale of $\ang{;;0.03}$. The infrared bands are not necessary for the CG bias estimate in the \IE band, but can still be added to the generative model to jointly simulate optical and infrared morphologies. Differences in visual and infrared morphology can have an influence on the photometry, which leads to variations in the redshift measurement and PSF model, both impacting the shear calibration. We use the existing data to quickly test this here by training the model also with HST data in the F125W and F160W bands and comparing the photometry measured in simulated NISP images using either \Euclid-like morphologies or galaxy shapes generated from the simulated infrared model outputs. We do find some scatter in the magnitude distributions but no significant deviations, which is explained in more detail in Appendix \ref{apdx:infraredtrain}. Still, this method can enable the inclusion of band-dependent variations in the shapes of galaxies to be included in image simulations, which might be necessary in the future. 

The training postage stamps show, however, not necessarily only isolated galaxies. While we neglected galaxies flagged by \textsc{SExtractor} \citep{Bertin1996} as blended during our sample selection, there can be other objects visible around the galaxies within the area that is contained in the postage stamps. To allow the network to train on isolated galaxies, these objects need to be detected, masked, and replaced with a noise field that matches the rest of the postage stamp. To do so, we first create a segmentation map for each stamp, detecting objects down to $2\sigma$ above the background. Next, we find contours within these maps and discard the contour connected to the central pixels. Additionally, we create a \texttt{galsim.CorrelatedNoise} model using the background of the stamp by masking it according to the segmentation map. Then, we apply a matching noise field to additional sources in the image, if present. In Appendix \ref{apdx:stampcleaning}, we show an example of this procedure. We note that this does not include an additional de-blending step, meaning that objects that lie close to the central object and were not flagged by \texttt{SExtractor} can still remain in the image. To further remove any objects that were not successfully accounted for, we perform a visual inspection of the sample and remove problematic objects, galaxies exceeding the size of the postage stamp, or images with artifacts. Overall, this leaves us with 18\,560 galaxies using all combined fields, corresponding to an area of $\sim 0.17\,$deg$^2$, assuming an average galaxy number density of around 30\,arcmin$^{-2}$ with $\mathrm{I814}\leq24.5$.

After stamp cleaning, we homogenise the images in terms of their PSFs, since we train the model on galaxies convolved with a simple training PSF. This facilitates re-convolution of sampled objects with a \Euclid-like PSF. To do so, we use the \texttt{PSFEx} package \citep{Bertin2011} on the CANDELS mosaics to build PSF models for each galaxy based on its focal-plane position. We then deconvolve each stamp with its corresponding PSF and convolve it with a training PSF, which we choose as a Gaussian with a full-width at half maximum (FWHM) of $\ang{;;0.12}$ for the V606 and I814 filters. This is smaller than a typical \Euclid PSF, which has an average $\mathrm{FWHM}\sim \ang{;;0.18}$ in the \IE band.

We then randomly select 10\,\% of these galaxies as a test sample and keep the rest as the training data set. Furthermore, each sample is fitted with a Sérsic profile \citep{Sersic1963} using \texttt{pysersic} \citep{Pasha2023} to obtain estimates for the Sérsic index $n$, the half-light radius $r_\mathrm{e}$, the ellipticity $\epsilon$, and the rotation angle of the major axis $\theta$. Then, all selected galaxy stamps are rotated to be oriented along the same direction via resampling of the pixel grid, to ensure fixed rotation angles for all training galaxies and deep learning model outputs. The individual filter stamps are combined into colour channels by stacking the pixel arrays and creating joint V606-I814 stamps. We then train the network jointly on both channels.

\subsubsection{Sampling}

To sample galaxies from the trained model, several options exist that have been discussed in detail in \cite{EP-Csizi}. Therein, conditional sampling by Sérsic index $n$ was discussed. For tomographic shear calibration, however, sampling is needed as a function of multiple parameters, namely redshift or photo-$z$ bin, magnitude, or structural parameters. To facilitate this, previous generative models have, for example, used normalising flows to learn the correlation between the latent space components and the physical parameters \citep{Lanusse2021, Bretonniere-EP13}. Another option is to bin the data by tomographic bin and learn separate networks, although for this the sample size is too small.

We here pursue a different approach. To directly learn the joint distribution of the latent space vector and the input magnitudes, true redshifts $z_\mathrm{true}$, galaxy colours, and structural parameters $(n, r_\mathrm{e}, \epsilon)$, we expand the latent space with the distributions of said parameters. In this way, the network directly learns the correlations between the PCA components and the physical properties. This procedure facilitates direct joint sampling of these properties or generating estimates of these properties for each random draw. In this model, the latent space is thus easily accessible and fixed prior to training, which is the main advantage of the chosen architecture. With these inserted parameter distributions, sampling only requires drawing conditionally from a non-Gaussian multivariate distribution with 64 dimensions. To enable this, we first fit a kernel density estimate (KDE) to the full multivariate latent distribution. With this fitted KDE, we have an estimate of the joint PDF of the latent space vectors and the physical parameters. Then, we can sample this KDE conditionally, by, for example, redshift and magnitude components, to create latent space vectors that can be propagated through the convolutional layers of the trained generative model. Additionally, the model also outputs values for the other properties in the latent space: conditional samples by redshift and magnitude will also provide galaxy colours, Sérsic indices, half-light radii, and ellipticities.

\subsection{Shape measurement}

The CG bias depends not only on the underlying galaxy population and the redshift distribution, but also on the employed shape measurement code \citep[e.g.][]{Semboloni2013}. Here we present the applied definition of shear biases, as well as the designated shape measurement codes used for Euclid DR1.

\subsubsection{Bias definition}

The observable of weak lensing cosmology is the reduced shear $g$, which relates to the true shear $\gamma= \gamma_1 + \mathrm{i}\,\gamma_2$ and the convergence $\kappa$ according to
\begin{equation}
g = g_1 + \mathrm{i}\,g_2= \frac{\gamma}{1-\kappa}\,,
\end{equation}
and can be defined as a complex quantity, with a real part describing distortion along the Cartesian coordinates and an imaginary part describing distortion at a 45$^\circ$ angle. For reviews and derivations we refer to \cite{Bartelmann2001}, \cite{Massey2010}, \cite{Kilbinger2015}, and \cite{Mandelbaum2018b}. If an ensemble of galaxies has no preferred alignment direction, averaging their observed ellipticities directly estimates the reduced shear, so $g=\langle\hat{\epsilon}\rangle$.

The measurement of the shear is, however, generally biased. Major bias sources include PSF modelling errors, shape noise, pixel noise, detection and selection effects, or CG bias \citep{Bernstein2002, Hirata2003, Conti2017, Hoekstra2021}. These biases can be determined from image simulations, where the true shears of the generated objects are known. By applying a range of input shear values $g^\mathrm{true}$ to the sample galaxies, one can determine the difference between a specific shear estimator $\hat{g}$ and the true input shears. This is generally done with a linear model
\begin{equation}
\hat{g}_i - g_i^\mathrm{true} = m_i\, g_i^\mathrm{true} + c_i + n_i \,,
\end{equation}
where $\hat{g}_i$ is the per-component shear measurement, $g_i^\mathrm{true}$ is the true input shear, $m_i, c_i$ are multiplicative and additive biases for the respective shear component, and $n_i$ is additional noise. The $m$- and $c$-biases as a function of tomographic redshift bin and galaxy properties are necessary for accurate cosmological parameter inference that meets the \Euclid requirements for the dark energy figure of merit \citep{Laureijs11, EuclidSkyOverview}, by accurately accounting for systematics in the shape measurement.

\subsubsection{\lensmc}

One method for measuring shears from galaxy images used in this work is the code \lensmc \citep{EP-Congedo}. This Bayesian algorithm uses fast Markov chain Monte Carlo (MCMC) to sample parametric models and determine the best-fit model and its ellipticity. As parametric profiles, the code relies on double-Sérsic models with a fixed bulge Sérsic index $n_\mathrm{b}=1$. A full list of free, fixed, and derived parameters is given in \cite{EP-Congedo}. The observed ellipticity $\hat{\epsilon}$ is determined by
\begin{equation}
\hat{\epsilon} = \int \epsilon\, p(\epsilon\, |\, I_\mathrm{obs}) \,
\mathrm{d}\epsilon\,,
\end{equation}
which is the mean of the ellipticity marginal posterior distribution
\begin{equation}
p(\epsilon | I_\mathrm{obs}) = \frac{1}{p(I_\mathrm{obs})}
\int p(I_\mathrm{obs}\,|\,\epsilon,\psi,\phi)\; p(\epsilon,\psi,\phi)
\;\text{d}\psi\,\text{d}\phi\,.
\end{equation}
Here, $p(I_\mathrm{obs})$ is the marginal likelihood of the observed data and $\psi, \phi$ are again the intrinsic and linear nuisance parameters of the model \citep{EP-Congedo}. From the MCMC chain, the point-estimate ellipticity component $\hat{\epsilon}_i$ and its variance $\mathcal{C}_\epsilon$ are calculated by
\begin{align}
&\hat{\epsilon}_i = \frac{1}{N_\mathrm{S}}
\sum_{k=1}^{N_\mathrm{S}} \epsilon_{i,k}\,; \\
&\mathcal{C}_\epsilon = \frac{1}{2}
(\mathcal{C}_{11} + \mathcal{C}_{22})\,; \;\;
\mathcal{C}_{ij} = \frac{1}{N_\mathrm{S}-1}
\sum_{k=1}^{N_\mathrm{S}}
(\epsilon_{i,k} - \hat{\epsilon}_i)
(\epsilon_{j,k} - \hat{\epsilon}_j)\,,
\end{align}
where $\mathcal{C}_{ij}$ is the marginalized covariance matrix of the observed ellipticity, $\epsilon_{i,k}, \epsilon_{j,k}$ are the ellipticity chains for the two components, and $N_\mathrm{S}$ is the number of MCMC sample draws. Then, each object is assigned a shear weight, depending on its variance and the shape noise $\sigma_\epsilon$,
\begin{equation}
w = \frac{1}{\mathcal{C}_\epsilon + \sigma_\epsilon^2}\,.
\end{equation}
As this code will be one of the shear measurement codes applied for Euclid DR1, accurate $m$-biases are particularily important, and therefore calibrating the CG bias is required.

\subsubsection{\metacal}

Another algorithm that will be applied for measurement of shears from the \Euclid survey is \metacal \citep[hereafter, \mcal,][]{Sheldon2017, Huff2017, Sheldon2020}. This method does not describe a different measurement technique for point-estimate galaxy ellipticities itself, but rather allows for an empirical estimate of shear response, and is found to be accurate in the absence of blending. To apply this method, the galaxies are artificially sheared at the image level, and the response to this shear is measured. During this process, an image of the galaxy $I_\mathrm{obs}(\vec{\theta})$ is deconvolved by its PSF $\Pi_\mathrm{eff}(\vec{\theta})$, sheared by a shear operator $s_{\vec{g}}$, and then convolved by a larger PSF $\Gamma (\vec{\theta})$,
\begin{equation}
\tilde{I}_\text{\mcal}(\vec{k}) =
\tilde{\Gamma}(\vec{k})\,s_{\vec{g}}
\left(\frac{\tilde{I}_\mathrm{obs}(\vec{k})}
{\tilde{\Pi}_\mathrm{eff}(\vec{k})}\right)\,,
\end{equation}
where the variables $\tilde{I}_\mathrm{obs}, \tilde{\Pi}_\mathrm{eff}$, and $\tilde{\Gamma}$ represent the Fourier transforms of their respective real-space counterparts. For each of the images produced by this process, the galaxy ellipticity and the response $\textbf{R}$ to the shear operator $s_{\vec{g}}$ are measured. For an observed ellipticity $\vec{\hat{\epsilon}}=(\hat{\epsilon}_1,\hat{\epsilon}_2)^\mathrm{T}$, one can write the Taylor expansion relating response and ellipticity as
\begin{equation}
\vec{\hat{\epsilon}} = \left. \vec{\hat{\epsilon}}\right\rvert_{\vec{\gamma}=0}
+ \left. \frac{\partial\vec{\hat{\epsilon}}}{\partial\vec{\gamma}}\right\rvert_{\vec{\gamma}=0}
\,\vec{\gamma}
+ \dots =
\vec{\hat{\epsilon}}\rvert_{\vec{\gamma}=0} +
\textbf{R}\vec{\gamma} + \dots \,.
\end{equation}
Here and in the following, the vector notation for $\vec{\epsilon}=(\epsilon_1,\epsilon_2)^\mathrm{T}$ and $\vec{\gamma}=(\gamma_1,\gamma_2)^\mathrm{T}$ is used as a convenient representation of their two components, as ellipticity and shear are spin-2 quantities.

In the weak lensing case, the convergence $\kappa$ is usually negligible, so $\vec{\gamma} \approx \vec{g}$. \cite{Sheldon2017} also showed that higher-order terms can be neglected in the weak lensing approximation. Averaging again over a large number of galaxies, the intrinsic ellipticities (i.e. the constant term of the Taylor expansion) vanish. Thus, the averaged ellipticities are directly related to the shear via the response matrix according to
\begin{equation}
\langle \hat{\vec{\gamma}} \rangle
= \langle \textbf{R}\rangle ^{-1} \langle \textbf{R}\vec{\gamma} \rangle
\approx \langle \textbf{R}\rangle ^{-1}
\,\langle\vec{\hat{\epsilon}}\rangle \,.
\label{eq:metacal-average}
\end{equation}
The components of the response matrix are related to the ellipticies of the artificially sheared representation of the galaxy by
\begin{equation}
{R}_{ij} = \frac{\epsilon_i^+ - \epsilon_i^-}{\Delta\gamma_j}\,.
\end{equation}
Here, $\epsilon_i^+$ and $\epsilon_i^-$ are ellipticity estimates from images with an additional applied shear $\pm\gamma_\mathrm{step}$, and $\Delta\gamma_j=2\gamma_\mathrm{step}$. The process is usually performed using a total of five versions of one galaxy (without shear and with positive and negative applied shears to each ellipticity component, respectively). It is important to propagate the version without additional shearing through the re-convolution as well, to ensure identical conditions for all images. Estimates of the response of a single object are usually very noisy, which is why the ensemble average from Eq.~\eqref{eq:metacal-average} is necessary \citep{Hoekstra2021, Kannawadi2021}. We employ the \Euclid Science Ground Segment (SGS) implementation of \mcal, where the individual shear estimates are performed with raw quadrupole moments using a step size of $\gamma_\mathrm{step} = 0.01$. As the baseline, we use a Gaussian weight with a size of $\sigma_w=5$\,pixels, but also test the impact of reducing the size to $\sigma_w=3$\,pixels.

\section{\label{sc:Simulations} Image simulations}

Based on the methods described above, we create matched \Euclid-like image simulations with and without CG. We first describe the input galaxy catalogue and the assignment of SEDs, PSFs, and galaxy shapes. We then combine the individual objects into full VIS scenes and define the tomographic bins and simulation branches used to determine the CG bias.

\begin{figure*}
    \centering
    \includegraphics[width=2.0\columnwidth]{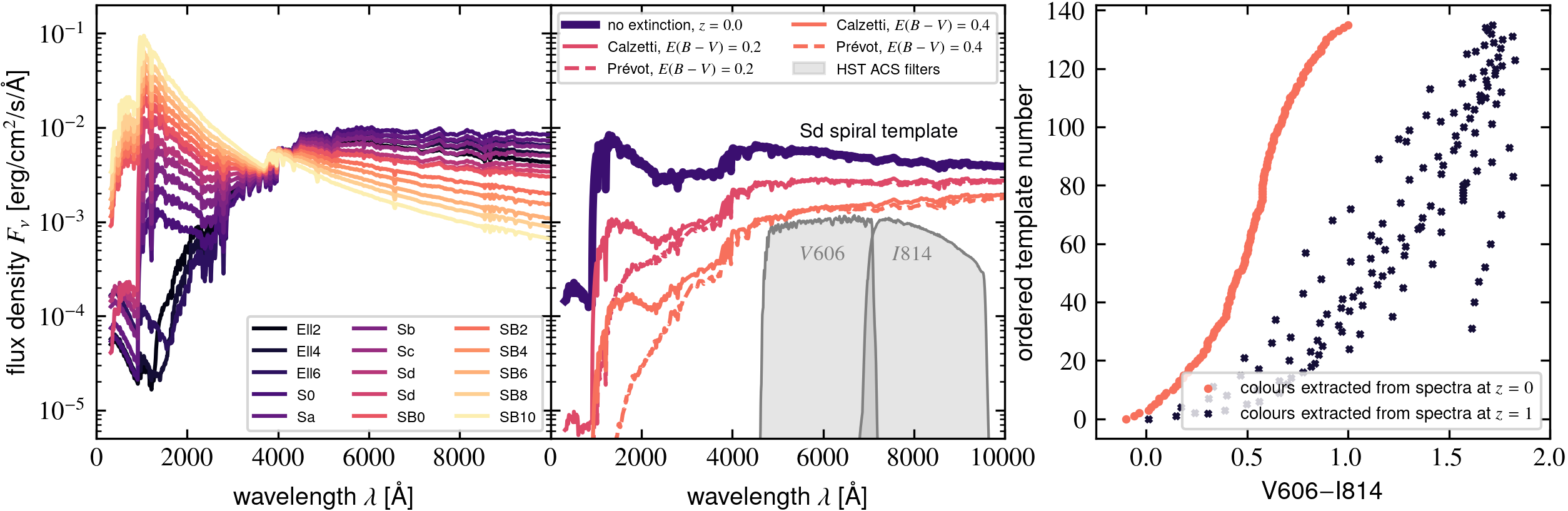}
    \caption{Overview of the used SED template library. The leftmost plot shows a sample of 15 SEDs from the unattenuated library, each characterising a specific galaxy type. In the middle, we show the effect of two extinction laws on a random template, for two values of the colour excess $E(B-V)$. The plot on the right depicts the ordered $r-i$ colours extracted from the rest-frame templates, at both $z=0$ and $z=1$.}
    \label{fig:sed-libraries}
\end{figure*}

\subsection{Flagship mock catalogue}

Aside from the morphologies and fluxes of the galaxies themselves, for shear calibration the positions of the galaxies in the simulated images are also important. Selection effects arise from the detection, the applied de-blending parameters, and the shape measurement algorithm. Thus, the additive and multiplicative biases depend on the detection and measurement process \citep{Hirata2003, Conti2017, Martinet-EP4, Kannawadi2019, Hoekstra2017, Hoekstra2021}. However, this is influenced by the object positions and their magnitude distributions. The blending fraction is increased when galaxy clustering is accounted for, compared to simulations with random positions. 

To obtain realistic galaxy positions over our simulated area, we use the Flagship 2.1 (FS2.1) mock galaxy catalogue \citep{EuclidSkyFlagship} on CosmoHub \citep{Carretero2017, Tallada2020}. Flagship is based on a dark matter-only $N$-body simulation over one octant of the sky specifically designed for \Euclid, including 19 billion haloes up to a redshift of $z=3.0$. These haloes are populated with galaxies using a combination of a halo occupation distribution (HOD) and abundance matching, with SEDs and physical parameters calibrated using observations. The simulation assumes a flat $\Lambda$CDM cosmology with $\Omega_\mathrm{m}=0.319$, $\Omega_\mathrm{b}=0.049$, $\Omega_\Lambda + \Omega_\gamma = 0.681$, $h=0.67$, $n_\mathrm{s}=0.96$, and $A_\mathrm{s}=2.1\times 10^{-9}$.  We refer to \cite{EuclidSkyFlagship} for a high-level overview of the simulation and the catalogue. 

In our image simulations, we use the positions, \Euclid VIS magnitudes, position angles, and redshifts of the galaxies in the target area. While only galaxies with $\IE \leq 24.5$ will be used for the Euclid DR1 shear analysis, we include galaxies up to $\IE=27.0$ in the simulations, as it was demonstrated that these faint, undetected objects can have an impact on the shear measurement \citep{Hoekstra2015, Hoekstra2017, Martinet-EP4}. Furthermore, we train the generative model only on galaxy images with $\IE\geq 20.0$, as we do not have enough training data at brighter magnitudes. However, brighter objects will mostly not be part of the shear sample and do not carry much lensing signal. To include them in the simulation anyway, we obtain their shapes from the structural parameters in the Flagship catalogue, including ellipticities, Sérsic indices, half-light radii, and rotation and inclination angles. 

\subsection{Spectral energy distributions}

To obtain an effective PSF, each drawn galaxy sample needs to be assigned a spectral energy distribution for which a PSF model can be generated. For this, we need the SED within the VIS bandpass, covering the V606 and I814 filters. Thus, a useful parameter for selecting an SED is the sample galaxy's observed colour. We add the $\mathrm{V606}-\mathrm{I814}$ colour from each galaxy in the training set as a conditional variable in the latent space, which lets us obtain this property for each sample drawn from the generative model. For the parametric models, we use the $r-i$ colours from the simulated DECam \citep{Flaugher2015, DES2016} magnitudes in the respective filter bands from the Flagship catalogue. Based on these colours, we assign each galaxy an SED from a template library. We can construct such a template library following the prescription in the Flagship catalogue. We do not use the assigned SEDs available in the catalogue, as we intend to set up a congruent method for both realistic and parametric simulations.  

Overall, we model 136 rest-frame SEDs. These are created by combining a set of basis templates with a range of extinction curves. As the basis, we use the COSMOS SED library from \cite{Ilbert2009}, consisting of 31 spectral templates from \cite{Poletta2007} and \cite{Bruzual2003}. We then attenuate each spectrum with either a \cite{Prevot1984} or \cite{Calzetti2000} extinction curve, following the SED template-generation procedure in \cite{EuclidSkyFlagship}. We parameterise the extinction curves by the colour excess $E(B-V)$, which we sample in 0.1 increments up to 0.5. In Fig. \ref{fig:sed-libraries}, we show a set of basis templates and a sample spectrum attenuated by different extinction laws and $E(B-V)$ values. 

We then extract the HST V606- and I814-band magnitudes from each spectrum and assign the library templates a number based on the $\mathrm{V606}-\mathrm{I814}$ colour. The ordered extracted colours are shown in the rightmost plots of Fig. \ref{fig:sed-libraries}. We repeat the magnitude extraction and colour calculation for the redshifted spectra up to $z=3.0$, in 0.1 increments. Finally, an effective SED can be assigned to each sampled galaxy by using the spectrum with the closest matching $\mathrm{V606}-\mathrm{I814}$ colour in the respective redshift bin for galaxies sampled from the generative model.

\subsection{Point spread function}

As noted above, the PSF depends on wavelength and thus on the galaxy spectrum. To generate PSFs for each object, we apply the \texttt{PSFToolkit} developed for \Euclid (Duncan et al., in prep.). Because PSF generation can bottleneck simulation runtime, we create a PSF library. We generate the PSF models at higher resolution, oversampled by a factor of 3 relative to the native \Euclid pixel scale of $\ang{;;0.1}$. In addition to chromaticity, the PSF also depends on each object's relative position in the VIS field of view (FOV). Therefore, we sample the FOV at ten positions along each Cartesian coordinate, for a total of 100 focal points. For each SED template, focal plane position, and redshift increment, we generate a PSF model that can be called during the simulation based on the object colour, redshift, and pixel coordinates.

We create this library three times: once using the full VIS bandpass, and twice more using the HST V606 and I814 filters, respectively. This gives \Euclid-like PSFs for each relevant filter, which we need to simulate object pairs with and without colour gradients. We describe this process in the next subsections. For each PSF model, we also save the size and ellipticity measurements performed during the generation. These properties are thereby defined as 
\begin{align}
    R_\mathrm{PSF}^2&= P_{11} + P_{22}\,; \\
    \epsilon_1^\mathrm{PSF} &= \frac{P_{11}-P_{22}}{R_\mathrm{PSF}^2}\,, \;\; 
    \epsilon_2^\mathrm{PSF} = \frac{2P_{12}}{R_\mathrm{PSF}^2}\,,
\end{align}
where $P_{11}, P_{22}$, and $P_{12}$ are the quadrupole moments of the PSF image \citep{Semboloni2013, EU-Tarsitano}.

\subsection{Galaxy shapes}

Having defined the positions, fluxes, SEDs, and PSFs of the simulated galaxies, we next assign their surface-brightness profiles. For this, we use two separate types of galaxy shapes, namely realistic and parametric. The parametric shapes are generated as double-Sérsic profiles, with structural parameters and ellipticities taken from the Flagship catalogue. We simulate these objects using \texttt{GalSim} \citep{Rowe2015}. The more realistic simulations include objects drawn from the generative model described in Sect. \ref{sc:Methods}. The model is accurate for galaxies fainter than $\IE=20.0$, but brighter objects are not simulated well because of the limited number of such galaxies in the training set. This is due to the size cut necessary for the postage stamp creation, which discards extended and bright objects. Therefore, we only use the realistic shapes in the $20\leq \IE\leq 27.0$ magnitude range, which is the relevant part of the distribution for the cosmic shear analysis. Brighter objects are rendered as double-Sérsic profiles from their Flagship-assigned parameters. 

To draw samples from the trained generator, we take Flagship magnitudes, redshifts, and ellipticities, and then sample the latent space conditioned on these parameters. Thus, we obtain a galaxy stamp for a given redshift and magnitude, which we then convert into a \Euclid-like image by adjusting the pixel scale and reconvolving with a \Euclid-like PSF. Because Flagship assigns morphological parameters based on CANDELS field distributions, we expect similar correlated distributions between the parametric and realistic simulations, including for sizes and Sérsic indices. The realistic shapes are also correlated with the galaxy colour and structural parameters, which are additional outputs of each model draw. Thus, we obtain realistic distributions in the multi-dimensional parameter space spanned by magnitude, redshift, colour, and shape properties (Sérsic index, size, ellipticity). Each sample is additionally rotated with respect to its major axis to match the rotation angle from the Flagship simulation. 

As the model was only trained with CANDELS galaxies with $\IE<25.0$, we cannot sample fainter objects conditionally. However, at such faint magnitudes, the detailed shapes are not well resolved, and the galaxies might not be re-detected or used for the shear measurement anyway. Thus, we randomly draw a galaxy from the $24.0\leq \IE \leq 25.0$ range (using the correct redshift and ellipticity during conditional sampling) from the model and then rescale it to a flux corresponding to its correct magnitude.

Thereby we obtain noise-free, HST-like images in the V606 and I814 bands from the model, which are convolved with a Gaussian training PSF with $\mathrm{FWHM}=\ang{;;0.12}$, that have to be transformed to a \Euclid-like output. To do so, we first deconvolve the images with the training PSF. The next steps in the `euclidization' depend on the type of galaxy that has to be simulated. To quantify the shear bias induced by colour gradients, matched galaxy realisations that differ only in whether the spatial variation of the effective PSF is included have to be generated. Previous studies by \cite{Semboloni2013} and \citetalias{Er2018} have developed and tested a method to produce \Euclid-like galaxies with and without colour gradients (hereafter, CG and noCG) using CANDELS V606 and I814 data and simulations. We adapted this procedure, visualised schematically in Fig. \ref{fig:overview-euclidization}, to use realistic morphologies from the deep generative model.

Simulating a \Euclid-like galaxy with CG from two-filter HST images is therefore straightforward. First, we can draw the images at the \Euclid pixel scale $\ang{;;0.1}$, and apply shear to the PSF-corrected images in both filters. Then, we convolve both with the integrated PSF in each filter band, generated from the \texttt{PSFToolkit} based on the galaxy's redshift, colour, and FOV position. Afterwards, they have to be combined towards a single simulated VIS postage stamp. For this, we use the weighted sum relation between the \Euclid \IE band and the HST V606 and I814 fluxes defined in \cite{EP-Bergamini}. We can combine the images pixel-wise using this model, calibrated on real data, to create the \Euclid-like galaxy stamp. Finally, Poisson shot noise from source and background, as well as Gaussian read noise, is added to the images. Then, we measure shear using only the effective PSF over the full VIS wavelength range, not the true PSF. 

The procedure for creating matching noCG objects is more complicated. As a first step, both PSF-free HST images are drawn at the correct pixel scale and convolved with the \Euclid-like PSFs in the HST filter bands. Then, they are combined following the aforementioned procedure, and deconvolved by the effective full \Euclid PSF. Afterwards, this combined, deconvolved image is artificially sheared and again re-convolved with the effective PSF, before an identical noise field as for the CG object is added. Overall, we thereby obtain two populations of matching galaxies, where one is not affected by colour gradients across the 2D surface brightness profile. Comparing their shear bias estimates thus provides a method to determine the bias induced solely by galaxy colour gradients. 

For comparison to the studies from \cite{Semboloni2013} and \citetalias{Er2018}, and to assess the effect of realistic morphologies on CG bias, also a branch of simulations with parametric profiles is necessary. For that, we can leverage the latent space sample for each generative model draw to simulate Sérsic profiles in both filters. Each model draw includes the output Sérsic index, half-light radius, and ellipticity in both HST filters, as these parameters were embedded in the latent space prior to training. We then generate the corresponding Sérsic models in both HST filters and propagate them through the same pipeline to obtain CG or noCG parametric objects. 

For an additional qualitative analysis of the power of the presented deep generative model and the resulting galaxy shapes, aside from the checks performed in \cite{EP-Csizi}, we can compare the reconstructed and euclidized images from the model with actual \Euclid observation. Given the coverage of CANDELS (and thus our training data) of COSMOS, the reconstructed outputs of the model can be matched by right ascension (RA) and declination (Dec) to the \Euclid COSMOS observations, which are part of DR1 and have been used for the calibration of the large-scale image simulation inputs already by \cite{EP-Jansen}. We show such comparisons for a few example galaxies in Appendix \ref{apdx:comp-dl-euclid}.  

\subsection{Stars}

To simulate additional blending effects from stars and stellar diffraction spikes, we add simulated stars onto the images. We assume a constant number density of 6\,arcmin$^{-2}$ up to VIS magnitude $\IE=26.0$ and draw stars at quasi-random positions throughout the frame. We mimic the stellar magnitude distribution from a polynomial Besançon model \citep{Czekaj2014} used for image simulations in \cite{EP-Congedo} and sample magnitudes accordingly. We then generate the stars as point sources scaled to their respective fluxes and convolved with a fixed PSF for a K-type main-sequence star generated with the \texttt{PSFToolkit}.  

\subsection{Full VIS scenes}

After generating the individual galaxy and star images, we combine them into larger scenes corresponding to one of the $6\times6$ CCDs in the VIS field of view. The flux of each object is derived from its magnitude $I_{\mathrm{E}, \mathrm{obj}}$ for a co-added image of four exposures with $t_{\mathrm{exp}, i}=565\,$s each, resulting in a total exposure time of $t_\mathrm{exp}=2260$\,s. We calculate the flux in analogue-to-digital units (ADU) following 
\begin{equation}
    f_\mathrm{obj} = t_\mathrm{exp}\,G^{-1}\,
     10^{-0.4\left(I_{\mathrm{E}, \mathrm{obj}} - Z_\mathrm{p}\right)}\,, 
\end{equation}
where $G$ is the gain of the CCD in e$^-$/ADU, $Z_\mathrm{p}$ is the photometric zero-point, and $I_{\mathrm{E}, \mathrm{obj}}$ is the sampled magnitude of the object. We do not perform any stacking, but rather simulate the co-added image directly. After all stamps for the given CCD are drawn onto the scene, noise is added to the image. The noise consists of Poisson shot noise from source and background, as well as Gaussian read-out noise. We simulate this using the \texttt{galsim.CCDNoise} function, with \Euclid-like read noise and sky brightness. In Appendix \ref{apdx:visprops}, we summarise the properties of the VIS instrument used during the simulation of the scenes, which have also previously been applied in other \Euclid image simulations \citep{Tewes2019, Martinet-EP4, Jansen24, EP-Congedo}. 

When simulating a specific sky area from the Flagship catalogue, we divide it into single VIS-like CCD cutouts and simulate each with the corresponding objects. During this procedure, each object receives a PSF that matches its colour, redshift, and position within the full VIS focal plane. \lensmc and \mcal measurements are then performed on the full noisy simulated \Euclid VIS image, given a detection catalogue of RA and Dec positions, where the code then generates stamps around the coordinates using the scene's world coordinate system (WCS). For \lensmc, neighbouring objects within the same stamp are measured jointly \citep{EP-Congedo}, whereas they are inpainted with noise for \mcal.

The full simulation process is done in a pseudo-random way, with everything, including the draw from the generative model, the noise field, and the star magnitudes and positions having the same random seed. This is necessary to ensure reproducibility, which is required when the same simulations have to be run with different applied shears or galaxy rotations, or using galaxies with and without CG.  

After all frames for the given area have been simulated, \texttt{SExtractor} \citep{Bertin1996} is run on the images to detect sources. In a second step, \texttt{SourceXtractor++} \citep{Bertin2020, Kuemmel2022} is used to fit Sérsic profiles to the detected galaxies using the detection catalogue as an association file. Then, the detected sources are matched to the input catalogue, setting a maximum separation of 0.3\,arcsec and matching to the closest object in magnitude space if multiple galaxies are detected within that aperture. Finally, a joint catalogue over the full sky area is created which includes the input properties, shear estimates, detection and blending flags, and other \texttt{SExtractor} parameters. This can then be used to analyse shear biases in the respective simulation. 

\begin{figure}
    \centering
    \includegraphics[width=1.0\columnwidth]{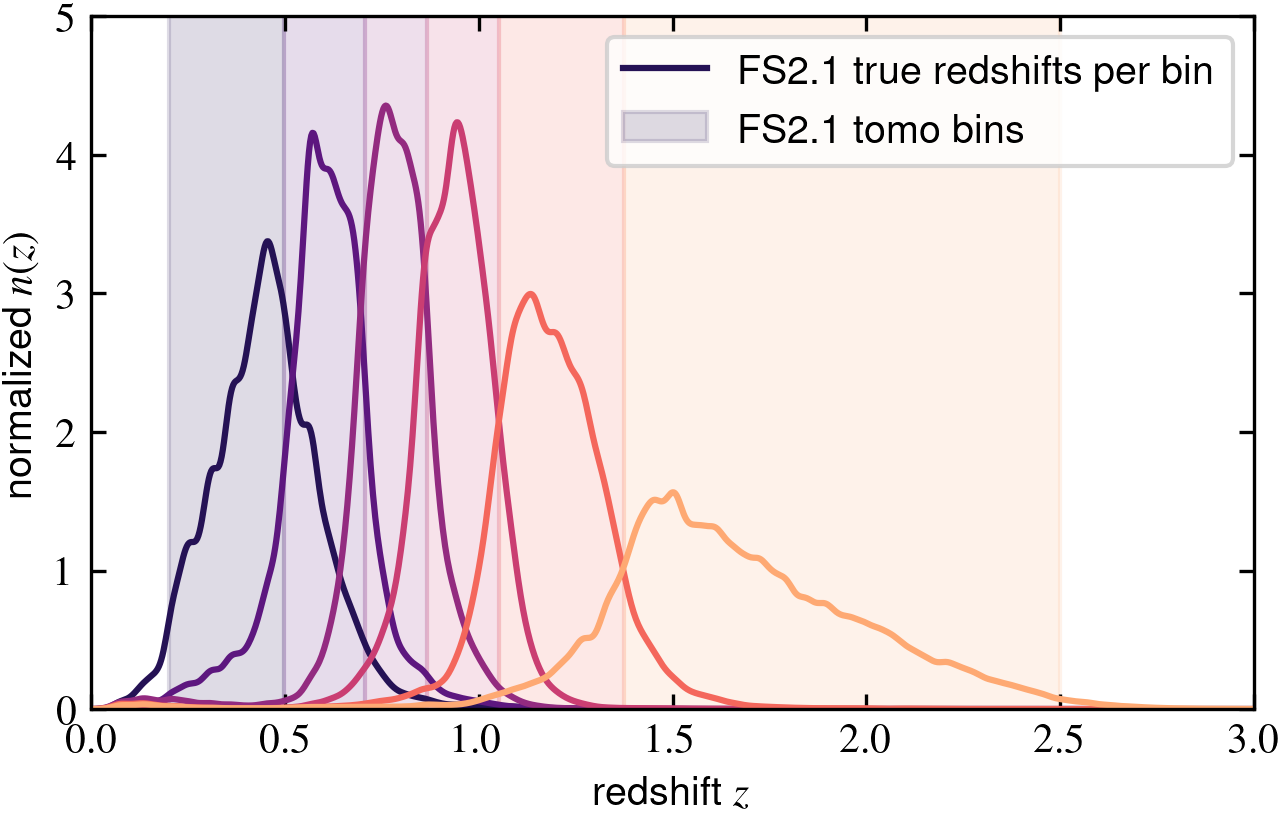}
    \caption{Equipopulated tomographic redshift bins used in the redshift-dependent shear bias estimate, covering $0.2\leq z_\mathrm{true}<2.5$ with $\IE \leq 24.5$. The shaded areas show the photometric redshift bin ranges; the curves display the true redshift distributions $n(z)$ of the respective bin from the FS2.1 catalogue.}
    \label{fig:tomo-bins}
\end{figure}

\subsection{Tomographic redshift bins}

The cosmological inference for \Euclid will require separate multiplicative bias values for each tomographic redshift bin. As the magnitude of colour gradients can be redshift-dependent, the analysis of shear bias difference in this work has to be done as a function of redshift. 

To do so, we create tomographic redshift bins in the Flagship catalogue. Therefore, we select the galaxies where shears are measured in our pipeline ($20<\IE\leq 24.5$) and limit the range of photometric source redshifts (photo-$z$s) to $0.2\leq z_\mathrm{phot}<2.5$. We then create six photo-$z$ bins over this range, with an equi-populated binning scheme. After the shape measurement on the simulated galaxies, we can then filter the sample by the determined bin edges and thus obtain separate shear biases within each bin. Figure \ref{fig:tomo-bins} depicts the calculated bins and the corresponding true redshift distributions in the Flagship catalogue. The photo-$z$s have been measured on the catalogue using the \texttt{NNPZ} nearest-neighbour code \citep{Tanaka2018, Desprez-EP10}, which will be applied to the \Euclid data. The photometry assumed in these measurements is at DR1-like depth, with the ground-based external data that will be available for DR1, that is DES \citep{DES2016} and UNIONS \citep{Gwyn2025}. The area for which there are such simulated DR1-like photometric redshifts based on the Flagship magnitudes is small, but large enough for the aims of this work. We therefore use this area for our simulations. 

\subsection{Simulation branches and volume}

Getting an accurate estimate of the shear bias difference from colour gradients requires a large enough simulation volume. These simulations then have to be performed multiple times, that is, for the `CG' and `noCG' branches. Additionally, to quantify the influence of complex morphology on the CG bias, an additional branch `param', using parametric single-Sérsic shapes from the latent space sample, has to be created. Then we can determine the shear bias differences from colour gradients $\Delta m_i^\mathrm{CG}$, $\Delta c_i^\mathrm{CG}$ for both branches. These are related to the measured ensemble average shears via
\begin{equation}
    \langle\hat{g}_i^\mathrm{CG}\rangle - \langle \hat{g}_i^\mathrm{noCG}\rangle = 
    \Delta m_i^\mathrm{CG} g_i^\mathrm{true} + \Delta c_i^\mathrm{CG} \, ,
    \label{eq:bias-def-cg}
\end{equation}
where $\langle\hat{g}_i^\mathrm{CG}\rangle$ and $\langle\hat{g}_i^\mathrm{noCG}\rangle$ designate the averages over the estimates of simulations with and without colour gradients using either realistic or parametric shapes from the deep learning model. 

Overall, we simulate $\sim25$\,deg$^2$ from the FS2.1 catalogue, but twice for each branch. Therein, the galaxies of the second realisation are rotated by 90\,$^\circ$ to employ shape noise cancellation \citep{Massey2007b, Mandelbaum2014, Pujol2019, Jansen24}. Combined, we thus obtain $\sim50$\,deg$^2$ of simulated area per branch. For galaxies with $\IE\leq 24.5$, this amounts to approximately $10^{7}$ galaxies, assuming a number density of around 30\,arcmin$^{-2}$ \citep{Laureijs11, Scaramella-EP1}. Overall, the simulations include more than $10^{8}$ galaxies, as faint objects with $\IE<27.0$ are included. This effective area is then simulated multiple times, each instance with a different fixed input shear for all galaxies. To quantify biases in both the $g_1$ and $g_2$ components, the fixed shear combinations $(g_1^\mathrm{true}, g_2^\mathrm{true})$ applied in the simulations runs are $(-0.05, 0.0), (0.05, 0.0), (0.0, -0.05), (0.0, 0.05)$.

Our image simulations require a large amount of computational resources, mainly for PSF convolution and \lensmc shear estimates. We parallelize the process by running each tile, including simulation and shape measurement, on a single CPU core, to thus simulate multiple tiles at once. Moreover, we generate matching tiles with shape noise cancellation jointly in one process, in order not to require a re-simulation of each galaxy multiple times.

\section{\label{sc:Results} Results}

We first determine the CG biases for the full galaxy sample. We then investigate their dependence on galaxy colour and tomographic redshift bin and compare the results obtained with realistic and parametric morphologies. Finally, we test for additional selection effects and determine the impact of the \mcal weight-function size.

\subsection{Colour gradient biases of the overall sample}

As the first step in the analysis of CG biases, we look at the overall shear bias differences when averaging over the full sample of simulated and measured galaxies. To isolate model- or PSF-related biases, such as morphology and CG bias, from detection and selection effects, the sample selection from the full data set has to be performed carefully. As shape noise cancellation was applied, no selection effects arise when requiring the detection of both galaxies from a rotated pair, as the intrinsic ellipticities will then average out over the sample. Therefore, we impose this condition on our sample selection when determining the colour gradient biases, but later also check the impact of selection effects on the CG bias. In addition to that, we restrict the sample to the magnitude range $20.0\leq \IE \leq24.5$ and select only galaxies in the respective tomographic bins. Furthermore, weak lensing surveys commonly apply S/N or size cuts to the galaxy sample, so we also impose $10 \leq \mathrm{S/N}$. For this, we use the respective S/N and size measurements from either \lensmc or \mcal (with a weight-function width of 5 pixels). We then determine $m_i$ and $c_i$ for each simulation run, and determine the overall colour gradient biases for both shape measurement codes using Eq. \eqref{eq:bias-def-cg}. 

\begin{figure}
    \centering
    \includegraphics[width=1.0\linewidth]{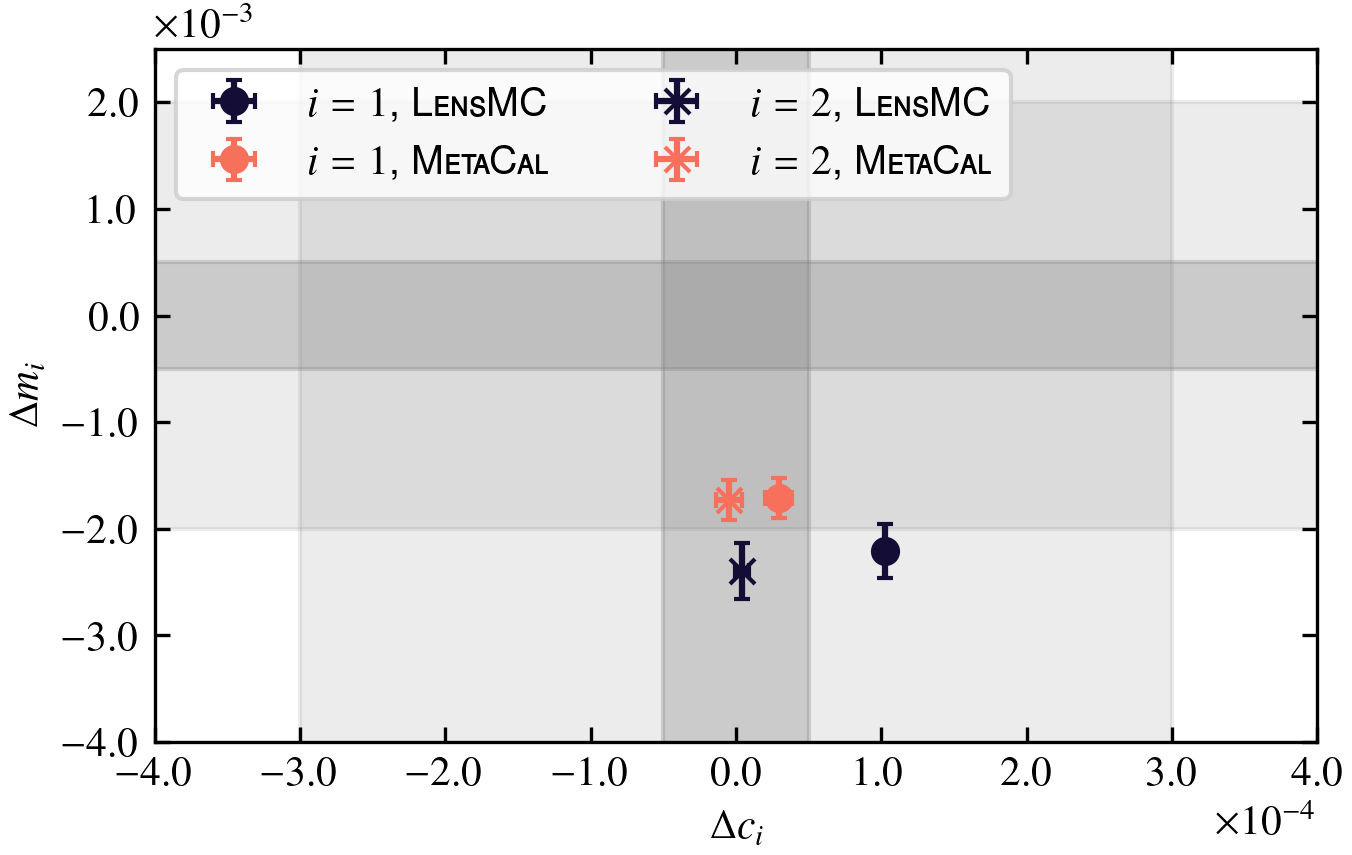}
    \caption{Multiplicative and additive bias differences from colour gradients overall the full simulated sample of the realistic morphology branch. The dark purple (orange) data points show the results for \lensmc (\mcal, weight function width of 5 pixels). The grey shaded areas depict the requirements on the respective biases as previously defined for the full \Euclid survey \citep{Cropper2013}, the darker bands thereby show the smaller part of this error budget allocated specifically to biases introduced by the shear-measurement method, with the remaining budget reserved for other systematic contributions. Circles and crosses represent first and second component of the shear bias, respectively.}
    \label{fig:bias-comp-overall}
\end{figure}

\begin{table}

    \centering
    \caption{CG biases over the full sample}
    \begin{tabular}{llcc}
    \hline\hline
    &&& \\[-0.75em]
    estimator & $g_i$ & $\Delta m_i^{CG}$ $\left[\times10^{-3}\right]$ 
    & $\Delta c_i^{CG}$ $\left[\times10^{-4}\right]$ \\
    &&& \\[-0.75em]
    \hline
    &&& \\[-0.75em]
    \multicolumn{4}{c}{\bfseries realistic morphologies} \\
    &&& \\[-0.75em]
    \multirow{2}{*}{\lensmc} & 1 & $-2.20\pm 0.25$ & $1.03\pm 0.05$ \\
     & 2 & $-2.39\pm 0.26$ & $0.04\pm 0.05$ \\
     \hline
     &&& \\[-0.75em]
     \multirow{2}{*}{\mcal ($\sigma_w=5$\,px)} & 1 & $-1.71\pm 0.19$ & $0.29\pm 0.09$ \\
     & 2 & $-1.73\pm 0.19$ & $-0.05\pm 0.09$ \\
     \hline
     &&& \\[-0.75em]
    \multicolumn{4}{c}{\bfseries parametric morphologies} \\
    &&& \\[-0.75em]
    \multirow{2}{*}{\lensmc} & 1 & $-2.49\pm 0.24$ & $1.08\pm 0.05$ \\
     & 2 & $-2.31\pm 0.23$ & $-0.05\pm 0.05$ \\
     \hline
     &&& \\[-0.75em]
     \multirow{2}{*}{\mcal ($\sigma_w=5$\,px)} & 1 & $-1.75\pm 0.19$ & $0.29\pm 0.10$ \\
     & 2 & $-1.77\pm 0.19$ & $-0.05\pm 0.09$ \\
     \hline
    \end{tabular}
    \tablefoot{Colour gradient bias differences for both shear components and both shape measurement methods over the full sample, with only the applied cuts mentioned in the text. The results shown are the estimates for both realistic and parametric morphologies.}
    \label{tab:bias-overall}
\end{table}

\begin{figure*}
    \centering
    \includegraphics[width=2.0\columnwidth]{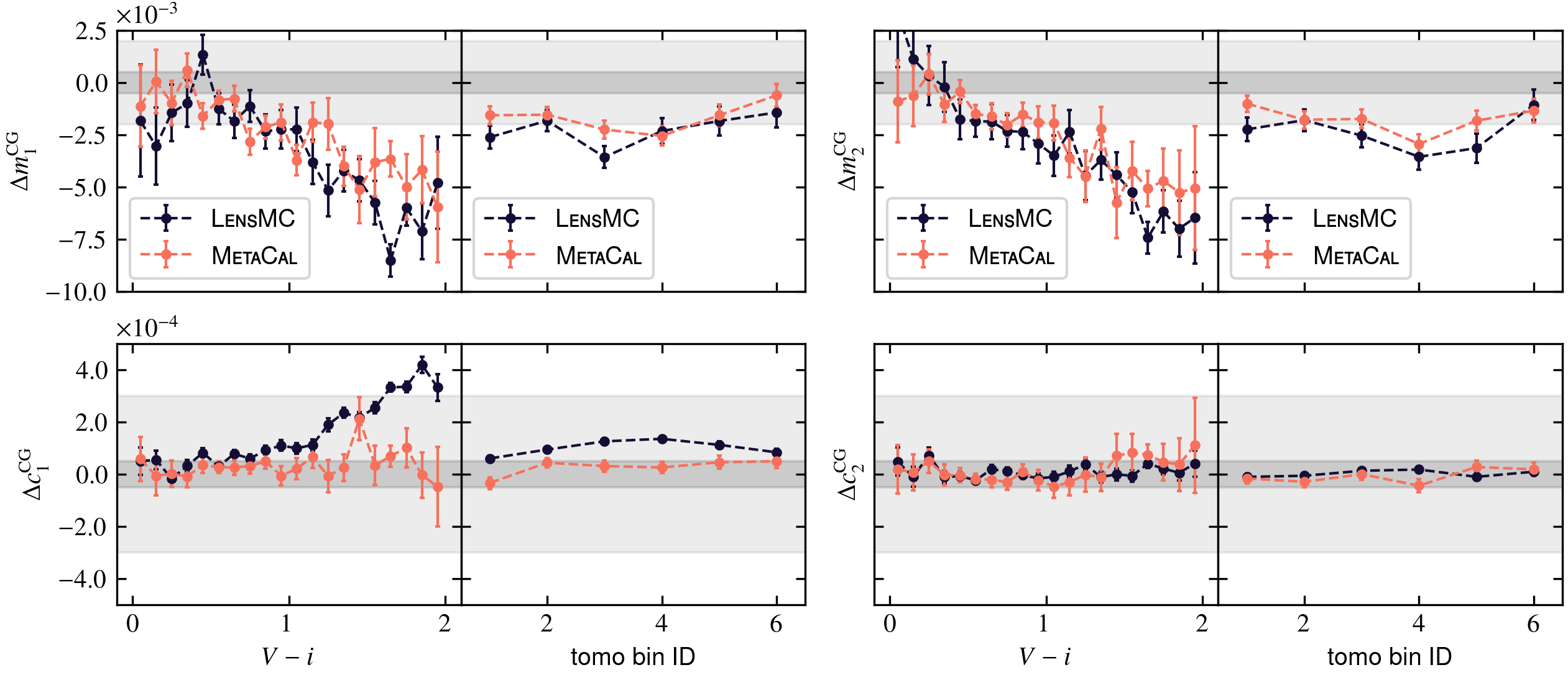}
    \caption{Dependence of the CG bias on galaxy colour and photometric redshift bin from the simulation branches with realistic morphologies from the deep learning model. The top panels show the multiplicative biases in both ellipticity components, $\Delta m_1^\mathrm{CG}$ and $\Delta m_2^\mathrm{CG}$, as a function of both $V-i$ colour and tomographic bin ID in each branch, while the lower subplots depict the corresponding $c$-bias values. The shaded areas again show the target requirements for the full Euclid Wide Survey.}
    \label{fig:z-color-dep-bias}
\end{figure*}

Figure \ref{fig:bias-comp-overall} depicts the overall biases from these runs, with the multiplicative bias difference $\Delta m_i^\mathrm{CG}$ on the $y$-axis and the additive bias difference $\Delta c_i^\mathrm{CG}$ on the $x$-axis. The shaded grey areas delineate the total error budget for multiplicative and additive biases in the full \Euclid survey, where the tighter, darker bands represent the budget just for biases from the shape measurement itself \citep{Cropper2013}. The precise values and errors of the biases shown in this figure are also displayed in Table \ref{tab:bias-overall}. Overall, we thus find biases of $\Delta m_i^\mathrm{CG} \sim 2\times10^{-3}$ for both \lensmc and \mcal, and additive biases up to $\Delta c_i^\mathrm{CG} \sim 1\times10^{-4}$. We note that we observe significant $c$-bias differences between the two ellipticity components for \lensmc, which has also previously been shown in \cite{EP-Congedo}. This is, however, not representative of an actual calibration value, as the $c$-bias has to be in principle treated as a function of focal plane position of each object, with a global value that cannot be used for calibration of the source sample. As we are only looking at bias differences here, we supply the value anyway, but focus on the multiplicative component, which is relevant at the population level. The biases are of the same order of magnitude as previous forecasts for \Euclid (\citealp{Semboloni2013}; \citetalias{Er2018}), although their detailed amplitudes depend on the adopted galaxy population, PSF model, and shape measurement method, as discussed below. We observe larger CG biases than predicted for LSST by \cite{Kamath2020}, which is expected given the wider bandpass of the \Euclid VIS band. Moreover, we find that \mcal, which is essentially bias-free with respect to other measurement biases such as from pixel noise, due to its self-calibration procedure via the shear response, also shows slightly lower CG biases in comparison to \lensmc. While Fig. \ref{fig:bias-comp-overall} shows that the biases lie outside of the dark grey shaded area, which indicates the \Euclid requirements on the residual shear bias from measurement alone, we note that these requirements have been derived for the full \Euclid survey, with DR1 requiring significantly less accurate shear calibration. Nevertheless, biases at this level will have to be accounted for to enable precision cosmology with \Euclid. This can be done either by including colour gradients directly into the simulation pipeline, or by supplying relative corrections to the shear biases derived per tomographic redshift bin from the simulation suite presented in this work. While the former will be favourable in the future, we argue that, given the lower requirements for DR1, the latter will be sufficient for now. Therefore, we now derive per-bin bias values and investigate the dependence of the CG bias on galaxy colour and redshift.

\subsection{Dependence of CG bias on redshift and colour}

Given its origin from spatial colour variations across the galaxy light profile, the CG bias is expected to correlate with the redshift and colour of the source galaxy. This was previously also observed by \citetalias{Er2018}. In Fig. \ref{fig:z-color-dep-bias}, we show the dependence of the CG bias on V606$-$I814 colour (hereafter, also $V-i$), and on the tomographic redshift bin. To obtain these values, we cut the catalogue either according to the assigned tomographic bin ID, or given a set of equispaced colour bins across the overall observed $V-i$ distribution of the data, and calculate the CG shear bias difference for the respective sample per bin, keeping the same data cuts as in the previous analysis.

We find a clear correlation between galaxy observed $V-i$ colour and the multiplicative CG bias, with a larger magnitude difference between the V606 and I814 bands also inducing a stronger (i.e., more negative) CG bias. This is in line with expectations, as a larger difference between V606 and I814 leads to a larger difference between the true chromatic SED and the effective model PSF, which propagates into the shear measurement. Moreover, previous results by \citetalias{Er2018} showed an identical trend, with more negative $\Delta m_i^\mathrm{CG}$ values at larger $V-i$ colours. We also observe the opposite trend in $\Delta c_i^\mathrm{CG}$.  While the sign of the colour dependence agrees with the results of \citetalias{Er2018}, we find a larger amplitude, particularly for \lensmc at large $V-i$. The two estimates are, however, not directly comparable. \citetalias{Er2018} measured shapes from Gaussian-weighted quadrupole moments, adopting a weight scale equal to the galaxy half-light radius, whereas \lensmc infers ellipticities from PSF-convolved model fits, for which the fitted profile and likelihood effectively determine the radial weighting. Since galaxy centres are typically redder than their outskirts, a stronger effective weighting of the central light increases the difference between the SED relevant for the shape measurement and the integrated SED used to construct the effective PSF. This can increase the amplitude of the CG bias and strengthen its dependence on colour, which is why our trend with galaxy colour is more pronounced compared to the results in \citetalias{Er2018}. Their anaylsis also used a simplified PSF model and a different galaxy sample and shape model, while our simulations include position- and SED-dependent \Euclid PSF models, full VIS scenes, and the corresponding detection and measurement selections. Therefore, differences in the CG bias amplitudes and the colour variations are expected. Nevertheless, we still find qualitative agreement, as our CG biases increase similarily towards more negative values at high $V-i$. 

\begin{figure}
    \centering
    \includegraphics[width=1.0\columnwidth]{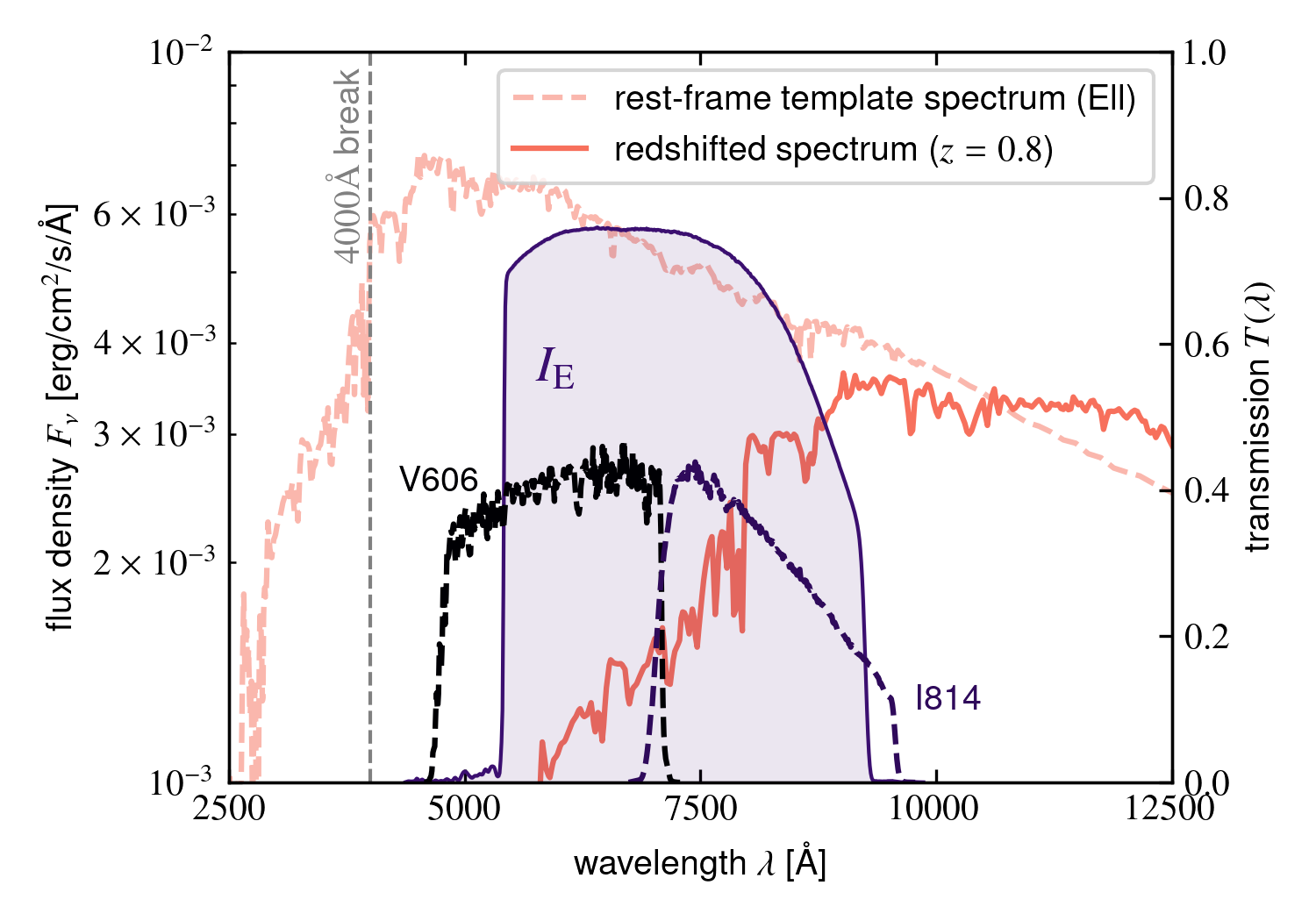}
    \caption{Position of the 4000\,\AA{} break with respect to the \Euclid \IE band and the HST V606 and I814 filters. The dashed orange line shows one template SED from our library (an elliptical template), and the solid line shows the corresponding spectrum redshifted to the mean redshift of the third tomographic bin, $\bar{z}_\mathrm{phot}\sim 0.8$. Displayed are also the transmission curves for the \IE, V606, and I814 bands. }
    \label{fig:sed-redshift-break-tomobin3}
\end{figure}

Looking at the dependence of CG biases on the redshift, or the tomographic bin ID, we do not find a clear trend. While one could, in principle, expect a correlation, as colour and redshift distributions are correlated and morphology is tightly correlated with redshift too, this is counteracted by the tendency of high-$z$ galaxies to be smaller and fainter. For many of these galaxies, their profiles are not well resolved, and the shape measurement weight function is large relative to their size, which leads to smaller CG biases. Additionally, the distribution of photometric redshifts further impacts this dependency, as galaxies are binned not by their underlying true redshift, which sets the true SED for the PSF, but by their photometric redshifts. Again, these results are in agreement with CG bias studies by \citetalias{Er2018} and \cite{Kamath2020}, where also no clear correlation between $\Delta m_i^\mathrm{CG}$ and photometric redshift could be observed. Still, we see a slight increase in the magnitude of the multiplicative CG bias around tomographic bin 3 to 4, which contains galaxies with $0.71\leq z_\mathrm{phot}<0.87$ and $0.87\leq z_\mathrm{phot}<1.05$, respectively. Precisely in this range, the 4000\,\AA{} break falls right within the \Euclid \IE band, at the edge between the two HST V606 and I814 filters, therefore increasing the observed colour difference between these bands. This is visualised in Fig. \ref{fig:sed-redshift-break-tomobin3}, which shows an example template spectrum used during PSF generation, redshifted to the mean redshift of the third tomographic bin, $\bar{z}_\mathrm{phot}\sim 0.8$. Consequently, this bin contains a large population of galaxies with high $V-i$ values (and also the fourth bin, where the break is still within the \IE wavelength range), which increases CG biases. Nevertheless, the effect on $\Delta m_i^\mathrm{CG}$ is less pronounced than the direct $V-i$ dependence, because each tomographic bin contains a mixture of galaxy SED types and true redshifts, with photo-$z$ uncertainties further broadening this mixture as galaxies from other redshifts scatter into the sample.

Overall, we observe similar trends for both applied shape measurement methods, \lensmc and \mcal, and for both ellipticity components, aside from deviations in the colour dependence of the $\Delta c_i^\mathrm{CG}$ biases. As we focus mainly on multiplicative biases here, however, since the additive correction must be performed as a function of, for example, focal plane position anyway, deviations between the two ellipticity components are not unexpected. For \Euclid, additive biases will be calibrated at the per-object level, while multiplicative biases are accounted for only within each tomographic redshift bin. To check the depence of the CG bias of the size and Sérsic index ratio between the different shapes in the two HST bands and for additional comparsion to \citetalias{Er2018}, we also perform the binned analysis for these properties, which is shown in Appendix~\ref{apdx:sersic-size-ratio-biases}. We do not find any clear correlation of either of these properties with the multiplicative and additive CG bias.

Due to the strong dependence on galaxy colour, with multiplicative biases up to the per cent level at $V-I\geq 1.5$, it might be necessary in the future also to establish a shear calibration setup that depends on the environment of each respective galaxy, as galaxy colour strongly correlates with environment \citep{Hogg2004, Gruetzbauch2011, Welikala2025}.

\subsection{Impact of complex morphology on CG bias}

Since we also ran simulations with matching parametric galaxy models using the best-fit Sérsic profile of each galaxy in both HST bands, we can assess the impact of complex morphology on CG bias. For this, we determine the CG biases with the parametric simulations in the same manner as previously for the realistic branch, and investigate the dependence on tomographic redshift bin and $V-i$ colour. We can then compare the obtained relative bias difference with respect to the $\Delta m_i^\mathrm{CG}$ of the realistic branch analysed in the previous sections to quantify the impact of the complex morphology itself. 

Without any colour or tomographic bin cuts, we find values similar to those for the realistic morphology branch, with $\Delta m_i^\mathrm{CG}$ at $\sim 2\times10^{-3}$ for both \lensmc and \mcal. The exact values are also summarised in Table \ref{tab:bias-overall}. Defining a relative impact of morphology on the multiplicative CG bias as
\begin{equation}
    \Delta m_i^\mathrm{CG, MO} = \Delta m_i^\mathrm{CG, real} - \Delta m_i^\mathrm{CG, param}
\end{equation}
thereby leads to values of $\Delta m_1^\mathrm{CG, MO}=(0.28\pm 0.35)\times 10^{-3}$ and $\Delta m_1^\mathrm{CG, MO}=(0.04\pm 0.26)\times 10^{-3}$ for \lensmc and \mcal, respectively. 

Even though this impact is consistent with zero within the error bars, deviations might still arise as a function of tomography, as morphology is directly correlated with redshift. Therefore, we also look at the impact of morphology on the per-tomo-bin bias estimates. A plot matching Fig. \ref{fig:z-color-dep-bias}, but for the parametric simulation branch, can be found in Appendix \ref{apdx:z-colour-parametric}. In Fig. \ref{fig:impact-complex-morph}, we show the dependence of $\Delta m_i^\mathrm{CG, MO}$ on the tomographic bin ID, for both shape measurement methods and shear components. To estimate this bias, we ensure matching samples between all measurement branches by only selecting objects detected and measured in all simulations, neglecting potential detection biases induced by complex morphology, which have previously been investigated in \cite{EP-Csizi}.
\begin{figure}
    \centering
    \includegraphics[width=1.0\columnwidth]{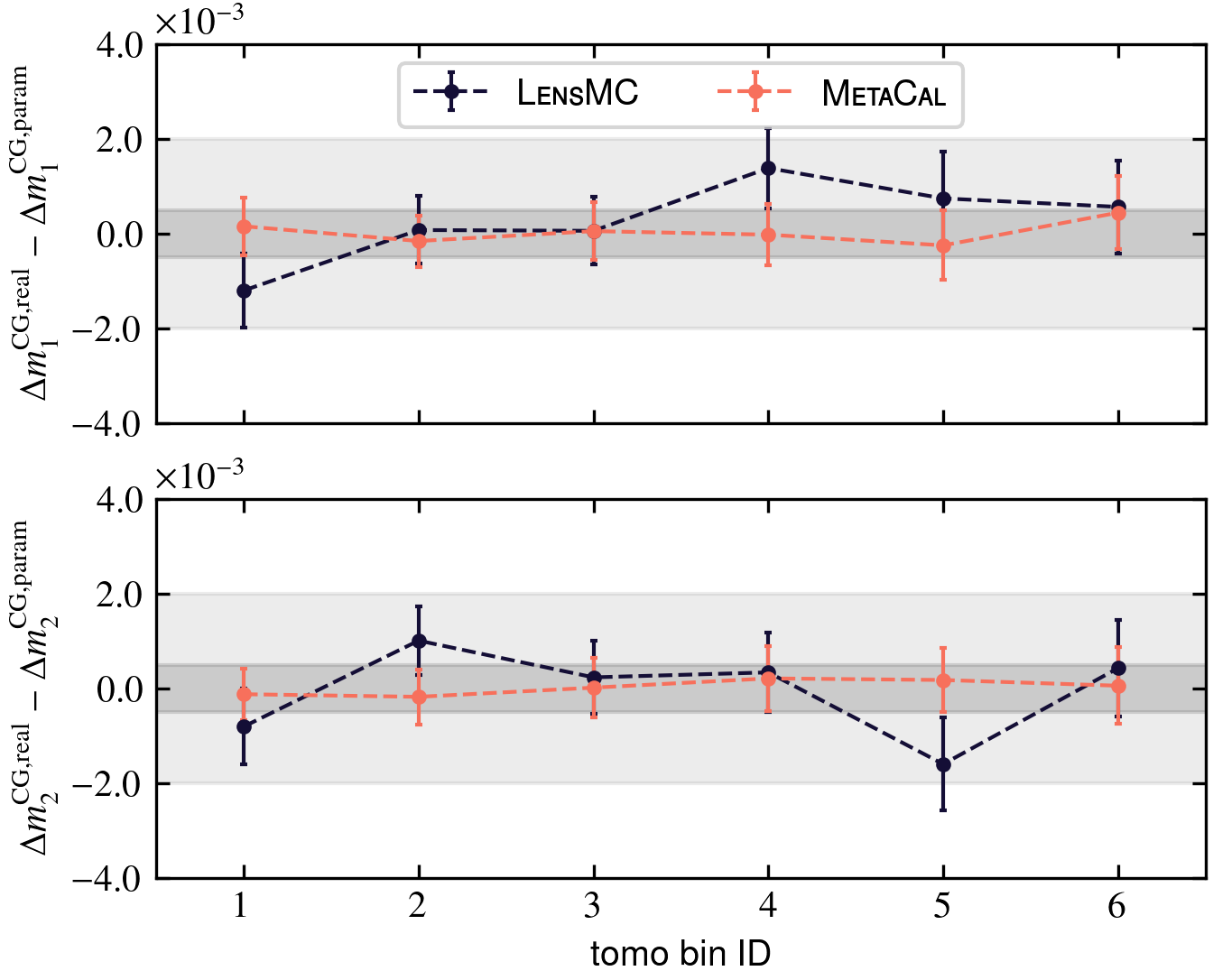}
    \caption{Impact of complex morphology on the CG bias for the tomographic redshift bins. The first (second) subplot shows the results on the $g_1$ ($g_2$) component. The grey areas again depict the aforementioned requirements on the shear calibration for \Euclid.}
    \label{fig:impact-complex-morph}
\end{figure}
While we find morphology-induced relative biases relative to the CG bias, which is a relative bias in itself, they are close to zero for most tomographic redshift bins and remain within the accuracy requirement bands for the \Euclid shear calibration. Still, the CG bias is influenced at the $10^{-3}$ level by the complexity of the galaxy morphology. This is not unexpected, as it correlates with the spatial colour and brightness distribution, which may differ when introducing substructure. Potential model biases induced directly by the underlying galaxy morphology do not affect this measurement, as we show only the relative CG bias per branch, where such contributions cancel out. The way we draw parametric shapes generates galaxy images in both HST bands that are intended to resemble realistic shapes, aside from complex features such as substructure. As such features are not expected to differ strongly across the full wavelength range of the \Euclid \IE band, an additional impact with respect to the matching Sérsic models on just the CG bias might not be significant, but still can lead to biases of order $10^{-3}$, as measured with both \lensmc and \mcal. This shows that the multiband deep learning model presented in this work is a necessary step to jointly include complex morphology and colour gradients into the \Euclid simulation pipeline, in order to calibrate both CG biases as well as model and detection biases. For the CG bias itself, parametric profiles are sufficient to estimate the relative bias. In input catalogues for parametric image simulations, however, the shape parameters are usually not modelled for multiple colour bands. With just a single parametric profile, calibrating the CG is not possible. Therefore, even if parametric profiles are applied in an image simulation setup, the underlying input catalogue has to be based on multi-band deep learning models.

\subsection{Selection biases from colour gradients}

We also investigate if any detection and selection bias differences can be observed between the CG and noCG simulation branches. Such biases are typically a significant contribution to the overall shear bias budget \citep{Hoekstra2021}, and have been shown to be impacted by complex morphology, independent of the shape measurement method \citep{EP-Csizi}. In the case of CG however, the shapes or galaxies between the CG and noCG branches are not expected to differ significantly, as the underlying morphology is the same and only very small colour variations across the galaxy profile are introduced via convolution with a chromatic PSF.

Nevertheless, we can check the detection bias difference between the CG and noCG branches by not requiring the detection of both galaxies from a rotated pair, and separating the additional bias from the imperfect shape noise cancellation due to detection and selection from the CG measurement bias itself. For both \lensmc and \mcal, we do not find any significant differences, as the detection bias differences are at $\Delta m_{1, \lensmc}^\mathrm{CG, det} = (0.20\pm0.65)\times 10^{-3}$ and $\Delta m_{1, \mcal}^\mathrm{CG, det} = (0.13\pm0.76)\times 10^{-3}$ consistent with zero within the error bars. 

\subsection{Impact of the \mcal weight function size}

As shown by \cite{Semboloni2013}, the size of the weight function applied during moments-based shape measurements, as implemented in \mcal, has an impact on the CG bias. We therefore repeat the \(\mcal\) analysis with a smaller weight scale of $\sigma_w=3.0$\,pixels.

With this setup, we obtain similar, but slightly larger multiplicative biases, with $\Delta m_1^\mathrm{CG} = (-1.92\pm 0.13)\times 10^{-3}$ and $\Delta m_2^\mathrm{CG} = (-1.99\pm 0.13)\times 10^{-3}$ for the realistic morphology branch. The additive biases, on the other hand, are not affected much and are consistent within the error bars, at $\Delta c_1^\mathrm{CG} = (0.35\pm 0.07)\times 10^{-4}$ and $\Delta c_2^\mathrm{CG} = (-0.06\pm 0.06)\times 10^{-4}$.

This is in line with expectations from \cite{Semboloni2013}, where the CG multiplicative bias was shown to increase with decreasing weight function size for moments-based shape measurement methods. The reason for this is that a smaller weight function will be more sensitive to the inner parts of the galaxy light profile, which are typically redder, and, in most cases, will match worse to the effective PSF, which is a weighted average of the PSF across the galaxy profile, than when using a larger weight function. For infinite weight function sizes, the bias should vanish; the moments-based estimator would then, however, be dominated by noise.

\section{\label{sc:Conc} Conclusions}

In this work, we have presented a method to calibrate weak lensing shear biases induced by galaxy colour gradients for the \Euclid survey, using simulated complex galaxy morphologies from a deep generative model in two filter bands covering the \Euclid \IE bandpass. Using this simulation suite, we obtained relative bias values as a function of galaxy colour and tomographic redshift bin, which is necessary for accurate calibration of the shear catalogue used for the \Euclid cosmological analysis. We found multiplicative bias values in the range of $\Delta m_i^\mathrm{CG}\sim 2\times10^{-3}$, with a strong dependence on the galaxy $V-i$ colour distribution and a weak correlation with the photometric redshift bin. Furthermore, we performed the measurement with both designated shape measurement codes, namely \lensmc and \mcal, with the former showing slightly larger multiplicative biases. The magnitude of the CG bias for \mcal depends on the adapted weight function, where we have shown that a reduction of the size of the weight function leads to an increase in the bias. The results show larger absolute biases than predictions for LSST \citep{Kamath2020}, as expected because CG biases correlate with the filter width $\Delta\lambda$. Additionally, the dependence on galaxy colour and redshift qualitatively agrees with previous forecasts for \Euclid (\citealp{Semboloni2013}; \citetalias{Er2018}). At the 0.002 level, CG biases will be relevant for the full Euclid Wide Survey results, exceeding the requirements on the accuracy of the shear calibration. Given DR1's reduced area and thus statistical power, CG bias will not strongly impact the cosmological analysis. Still, the presented method allows us to supply per-tomo-bin relative corrections that can be implemented in the full shear calibration campaign results. 

Additionally, we investigated the impact of complex galaxy morphology on the calibration of CG biases, building up on the results presented in \cite{EP-Csizi}. We find no significant differences between the CG biases measured on simulations with and without realistic shapes, both on the overall sample and the estimates for each tomographic redshift bin. Still, these multi-band deep learning galaxy shapes are needed to ensure that both detection and measurement biases, as well as CG biases, are correctly accounted for jointly in the image simulations for \Euclid. Additionally, common parametric model input catalogues for image simulations do not provide shapes in different bands, which is necessary to simulate colour gradients.

In the future, new HST data in the F606W band from the COSMOS field \citep{Kartaltepe2024} will greatly increase the training sample size of our generative model, improving the model's reliability and covering a larger galaxy parameter space. This may be necessary to capture the full variety of galaxy shapes present in the \Euclid survey, as we will sample complex morphologies from a simulation input catalogue tuned to reproduce the distributions of structural parameters measured by the \Euclid instruments \citep{EP-Jansen}. This is paramount for shear calibration, as deviations between the distributions of morphological parameters, such as ellipticity or size, in real data and image simulations can induce additional biases and lead to inaccurate shear calibration. Additionally, the multi-band model presented here will be implemented in the \Euclid simulated pipeline. This will facilitate the direct inclusion of galaxies with colour gradients and complex morphologies in the full calibration simulations, therefore removing the necessity of relative correction of the multiplicative CG biases for future data releases.

\begin{acknowledgements}
The Innsbruck authors acknowledge support provided by the Austrian Research 
Promotion Agency (FFG) and the Federal Ministry of the Republic of Austria for 
Innovation, Mobility and Infrastructure (BMIMI) via the Austrian Space 
Applications Programme with grant numbers 899537, 900565, 911971, and 928759. 
This research was funded in whole or in part by the Austrian Science Fund (FWF)
10.55776/F101300. 
HHo and MY acknowledge funding from the European Research Council (ERC) under the European Union’s Horizon 2020 research and innovation program (Grant agreement No. 101053992).
LL is supported by the Austrian Science Fund (FWF) [ESP 357-N].
GC acknowledges support provided by the United Kingdom Space Agency. 
AHW is supported by the Deutsches Zentrum für Luft- und Raumfahrt (DLR), under project 50QE2305, made possible by the Bundesministerium für Wirtschaft und Klimaschutz, and acknowledges funding from the German Science Foundation DFG, via the Collaborative Research Center SFB1491 “Cosmic Interacting Matters - From Source to Signal”.
This work has made use of CosmoHub, developed by PIC (maintained by IFAE and CIEMAT) in collaboration with 
ICE-CSIC. It received funding from the Spanish government 
(grant EQC2021-007479-P funded by MCIN/AEI/10.13039/501100011033), the EU NextGeneration/PRTR 
(PRTR-C17.I1), and the Generalitat de Catalunya.
\AckEC  
\AckDRone
\end{acknowledgements}

\bibliography{Bibliography/Euclid.bib, Bibliography/Paper.bib}

@ARTICLE{DR1-TP001,
       author = {{Euclid Collaboration: Aussel}, H. and others},
        title = "{Euclid Data Release 1 (DR1). Data release overview}",
      journal = {arXiv:2611.16510},
         year = 2026,
        month = nov,
          eid = {arXiv:2611.16510},
 primaryClass = {astro-ph.CO},
       adsurl = {https://ui.adsabs.harvard.edu/abs/2026arXiv261116510E}
}

@ARTICLE{DR1-TP009,
       author = {{Euclid Collaboration: K{\"u}mmel}, M. and {Romelli}, E. and {Gracia-Carpio}, J. and others},
       title = "{Euclid Data Release 1 (DR1): The MERge processing}",
      journal = {A\&A, submitted},
         year = 2026,
        month = nov,
          eid = {arXiv:2611.17832},
        pages = {arXiv:2611.17832},
archivePrefix = {arXiv},
       eprint = {2611.17832},
 primaryClass = {astro-ph.IM},
       adsurl = {https://ui.adsabs.harvard.edu/abs/2026arXiv261117832E}
}

@ARTICLE{Q1-TP001,
       author = {{Euclid Collaboration: Aussel}, H. and {Tereno}, I. and {Schirmer}, M. and others},
       title = "{Euclid Quick Data Release (Q1). I. Data release overview}",
      journal = {\aap},
         year = 2026,
        month = jun,
       volume = {711},
          eid = {A1},
        pages = {A1},
          doi = {10.1051/0004-6361/202554610},
       adsurl = {https://ui.adsabs.harvard.edu/abs/2026A&A...711A...1E}
}

@ARTICLE{EuclidSkyOverview,
author = {{Euclid Collaboration: Mellier}, Y. and {Abdurro'uf} and {Acevedo~Barroso}, J.A. and others},
	title = {Euclid - I. Overview of the Euclid mission},
	DOI= "10.1051/0004-6361/202450810",
	url= "https://doi.org/10.1051/0004-6361/202450810",
	journal = {A\&A},
	year = 2025,
	volume = 697,
	pages = "A1",
}

@ARTICLE{EuclidSkyVIS,
author = {{Euclid Collaboration: Cropper}, M. and {Al-Bahlawan}, A. and {Amiaux}, J. and others},
	title = {Euclid - II. The VIS instrument},
	DOI= "10.1051/0004-6361/202450996",
	url= "https://doi.org/10.1051/0004-6361/202450996",
	journal = {A\&A},
	year = 2025,
	volume = 697,
	pages = "A2",
}

@ARTICLE{EuclidSkyNISP,
author = {{Euclid Collaboration: Jahnke}, K. and {Gillard}, W. and {Schirmer}, M. and others},
	title = {Euclid - III. The NISP Instrument},
	DOI= "10.1051/0004-6361/202450786",
	url= "https://doi.org/10.1051/0004-6361/202450786",
	journal = {A\&A},
	year = 2025,
	volume = 697,
	pages = "A3",
}

@ARTICLE{EuclidSkyNISPCU,
author = {{Euclid Collaboration: Hormuth}, F. and {Jahnke}, K. and {Schirmer}, M. and others},
	title = {Euclid - IV. The NISP Calibration Unit},
	DOI= "10.1051/0004-6361/202450345",
	url= "https://doi.org/10.1051/0004-6361/202450345",
	journal = {A\&A},
	year = 2025,
	volume = 697,
	pages = "A4",
}

@ARTICLE{EuclidSkyFlagship,
author = {{Euclid Collaboration: Castander}, F. and {Fosalba}, P. and {Stadel}, J. and others},
	title = {Euclid - V. The Flagship galaxy mock catalogue: A comprehensive simulation for the Euclid},
	DOI= "10.1051/0004-6361/202450853",
	url= "https://doi.org/10.1051/0004-6361/202450853",
	journal = {A\&A},
	year = 2025,
	volume = 697,
	pages = "A5",
}

@ARTICLE{EROData,
author = {{Cuillandre}, J.-C. and {Bertin}, E. and {Bolzonella}, M. and others},
	title = {Euclid: Early Release Observations – Programme overview and pipeline for compact- and diffuse-emission photometry},
	DOI= "10.1051/0004-6361/202450803",
	url= "https://doi.org/10.1051/0004-6361/202450803",
	journal = {A\&A},
	year = 2025,
	volume = 697,
	pages = "A6",
}

@misc{DR1cite,
author = "{Euclid Data Release 1}",
howpublished = "\url{https://doi.org/10.57780/esa-d079c51}",
year = 2026
}

@ARTICLE{EU-Tarsitano,
       author = {{Euclid Collaboration: Tarsitano}, F. and {Schreiber}, C. and {Miyatake}, H. and others},
        title = "{Euclid: IX. Galaxy SED reconstruction in the PHZ processing function: Impact on the PSF and the role of medium-band filters}",
      journal = {\aap},
         year = 2026,
        month = sep,
       volume = {713},
          eid = {A178},
        pages = {A178},
          doi = {10.1051/0004-6361/202659032},
archivePrefix = {arXiv},
       eprint = {2601.10795},
 primaryClass = {astro-ph.CO},
       adsurl = {https://ui.adsabs.harvard.edu/abs/2026A&A...713A.178E}
}

@ARTICLE{EP-Jansen,
       author = {{Euclid Collaboration: Jansen}, H. and {Martinet}, N. and {Grandis}, S. and others},
       title = "{Euclid preparation. Refining input galaxy shape distributions for shear calibration simulations}",
      journal = {A\&A, accepted},
         year = 2026,
        month = apr,
          eid = {arXiv:2604.26684},
        pages = {arXiv:2604.26684},
          doi = {10.48550/arXiv.2604.26684},
archivePrefix = {arXiv},
       eprint = {2604.26684},
 primaryClass = {astro-ph.CO},
       adsurl = {https://ui.adsabs.harvard.edu/abs/2026arXiv260426684E}
}

@ARTICLE{EP-Bergamini,
       author = {{Euclid Collaboration: Bergamini}, P. and {Meneghetti}, M. and {Angora}, G. and others},
        title = "{Euclid preparation: LXXIV. Euclidised observations of Hubble Frontier Fields and CLASH galaxy clusters}",
      journal = {\aap},
         year = 2025,
        month = oct,
       volume = {702},
          eid = {A73},
        pages = {A73},
          doi = {10.1051/0004-6361/202553984},
archivePrefix = {arXiv},
       eprint = {2508.20860},
 primaryClass = {astro-ph.CO},
       adsurl = {https://ui.adsabs.harvard.edu/abs/2025A&A...702A..73E}
}

@ARTICLE{EP-Csizi,
       author = {{Euclid Collaboration: Csizi}, B. and {Schrabback}, T. and {Grandis}, S. and others},
        title = "{Euclid preparation: LXVII. Deep learning true galaxy morphologies for weak lensing shear bias calibration}",
      journal = {\aap},
         year = 2025,
        month = mar,
       volume = {695},
          eid = {A283},
        pages = {A283},
          doi = {10.1051/0004-6361/202452129},
archivePrefix = {arXiv},
       eprint = {2409.07528},
 primaryClass = {astro-ph.CO},
       adsurl = {https://ui.adsabs.harvard.edu/abs/2025A&A...695A.283E}
}

@ARTICLE{EP-Congedo,
       author = {{Euclid Collaboration: Congedo}, G. and {Miller}, L. and {Taylor}, A.~N. and others},
        title = "{Euclid preparation: LIII. LensMC, weak lensing cosmic shear measurement with forward modelling and Markov Chain Monte Carlo sampling}",
      journal = {\aap},
         year = 2024,
        month = nov,
       volume = {691},
          eid = {A319},
        pages = {A319},
          doi = {10.1051/0004-6361/202450617},
archivePrefix = {arXiv},
       eprint = {2405.00669},
 primaryClass = {astro-ph.CO},
       adsurl = {https://ui.adsabs.harvard.edu/abs/2024A&A...691A.319E}
}

@ARTICLE{EP-Serrano,
       author = {{Euclid Collaboration: Serrano}, S. and {Hudelot}, P. and {Seidel}, G. and others},
        title = "{Euclid preparation. XLVIII. The pre-launch Science Ground Segment simulation framework}",
      journal = {\aap},
         year = 2024,
        month = oct,
       volume = {690},
          eid = {A103},
        pages = {A103},
          doi = {10.1051/0004-6361/202349128},
archivePrefix = {arXiv},
       eprint = {2401.01452},
 primaryClass = {astro-ph.CO},
       adsurl = {https://ui.adsabs.harvard.edu/abs/2024A&A...690A.103E}
}

@ARTICLE{Schirmer-EP18,
       author = {{Euclid Collaboration: Schirmer}, M. and {Jahnke}, K. and {Seidel}, G. and others},
        title = "{Euclid preparation. XVIII. The NISP photometric system}",
      journal = {\aap},
         year = 2022,
        month = jun,
       volume = {662},
          eid = {A92},
        pages = {A92},
          doi = {10.1051/0004-6361/202142897},
archivePrefix = {arXiv},
       eprint = {2203.01650},
 primaryClass = {astro-ph.IM},
       adsurl = {https://ui.adsabs.harvard.edu/abs/2022A&A...662A..92E}
}

@ARTICLE{Bretonniere-EP13,
       author = {{Euclid Collaboration: Bretonni{\`e}re}, H. and {Huertas-Company}, M. and {Boucaud}, A. and others},
        title = "{Euclid preparation. XIII. Forecasts for galaxy morphology with the Euclid Survey using deep generative models}",
      journal = {\aap},
         year = 2022,
        month = jan,
       volume = {657},
          eid = {A90},
        pages = {A90},
          doi = {10.1051/0004-6361/202141393},
archivePrefix = {arXiv},
       eprint = {2105.12149},
 primaryClass = {astro-ph.GA},
       adsurl = {https://ui.adsabs.harvard.edu/abs/2022A&A...657A..90E}
}

@ARTICLE{Desprez-EP10,
       author = {{Euclid Collaboration: Desprez}, G. and {Paltani}, S. and {Coupon}, J. and others},
        title = "{Euclid preparation. X. The Euclid photometric-redshift challenge}",
      journal = {\aap},
         year = 2020,
        month = dec,
       volume = {644},
          eid = {A31},
        pages = {A31},
          doi = {10.1051/0004-6361/202039403},
archivePrefix = {arXiv},
       eprint = {2009.12112},
 primaryClass = {astro-ph.GA},
       adsurl = {https://ui.adsabs.harvard.edu/abs/2020A&A...644A..31E}
}

@ARTICLE{Martinet-EP4,
       author = {{Euclid Collaboration: Martinet}, N. and {Schrabback}, T. and {Hoekstra}, H. and others},
        title = "{Euclid preparation. IV. Impact of undetected galaxies on weak-lensing shear measurements}",
      journal = {\aap},
         year = 2019,
        month = jul,
       volume = {627},
          eid = {A59},
        pages = {A59},
          doi = {10.1051/0004-6361/201935187},
archivePrefix = {arXiv},
       eprint = {1902.00044},
 primaryClass = {astro-ph.CO},
       adsurl = {https://ui.adsabs.harvard.edu/abs/2019A&A...627A..59E}
}

@ARTICLE{Scaramella-EP1,
       author = {{Euclid Collaboration: Scaramella}, R. and {Amiaux}, J. and {Mellier}, Y. and others},
        title = "{Euclid preparation. I. The Euclid Wide Survey}",
      journal = {\aap},
         year = 2022,
        month = jun,
       volume = {662},
          eid = {A112},
        pages = {A112},
          doi = {10.1051/0004-6361/202141938},
archivePrefix = {arXiv},
       eprint = {2108.01201},
 primaryClass = {astro-ph.CO},
       adsurl = {https://ui.adsabs.harvard.edu/abs/2022A&A...662A.112E}
}

@ARTICLE{Jansen24,
       author = {{Jansen}, H. and {Tewes}, M. and {Schrabback}, T. and others},
        title = "{\Euclid: Improving the efficiency of weak lensing shear bias calibration. Pixel noise cancellation and the response method on trial}",
      journal = {\aap},
         year = 2024,
        month = mar,
       volume = {683},
          eid = {A240},
        pages = {A240},
          doi = {10.1051/0004-6361/202347833},
archivePrefix = {arXiv},
       eprint = {2401.08239},
 primaryClass = {astro-ph.CO},
       adsurl = {https://ui.adsabs.harvard.edu/abs/2024A&A...683A.240J}
}

@ARTICLE{Laureijs11,
       author = {{Laureijs}, R. and {Amiaux}, J. and {Arduini}, S. and {Augu{\`e}res}, J. -L. and {Brinchmann}, J. and {Cole}, R. and {Cropper}, M. and {Dabin}, C. and {Duvet}, L. and {Ealet}, A. and {Garilli}, B. and {Gondoin}, P. and {Guzzo}, L. and {Hoar}, J. and {Hoekstra}, H. and {Holmes}, R. and {Kitching}, T. and {Maciaszek}, T. and {Mellier}, Y. and {Pasian}, F. and {Percival}, W. and {Rhodes}, J. and {Saavedra Criado}, G. and {Sauvage}, M. and {Scaramella}, R. and {Valenziano}, L. and {Warren}, S. and {Bender}, R. and {Castander}, F. and {Cimatti}, A. and {Le F{\`e}vre}, O. and {Kurki-Suonio}, H. and {Levi}, M. and {Lilje}, P. and {Meylan}, G. and {Nichol}, R. and {Pedersen}, K. and {Popa}, V. and {Rebolo Lopez}, R. and {Rix}, H. -W. and {Rottgering}, H. and {Zeilinger}, W. and {Grupp}, F. and {Hudelot}, P. and {Massey}, R. and {Meneghetti}, M. and {Miller}, L. and {Paltani}, S. and {Paulin-Henriksson}, S. and {Pires}, S. and {Saxton}, C. and {Schrabback}, T. and {Seidel}, G. and {Walsh}, J. and {Aghanim}, N. and {Amendola}, L. and {Bartlett}, J. and {Baccigalupi}, C. and {Beaulieu}, J. -P. and {Benabed}, K. and {Cuby}, J. -G. and {Elbaz}, D. and {Fosalba}, P. and {Gavazzi}, G. and {Helmi}, A. and {Hook}, I. and {Irwin}, M. and {Kneib}, J. -P. and {Kunz}, M. and {Mannucci}, F. and {Moscardini}, L. and {Tao}, C. and {Teyssier}, R. and {Weller}, J. and {Zamorani}, G. and {Zapatero Osorio}, M.~R. and {Boulade}, O. and {Foumond}, J.~J. and {Di Giorgio}, A. and {Guttridge}, P. and {James}, A. and {Kemp}, M. and {Martignac}, J. and {Spencer}, A. and {Walton}, D. and {Bl{\"u}mchen}, T. and {Bonoli}, C. and {Bortoletto}, F. and {Cerna}, C. and {Corcione}, L. and {Fabron}, C. and {Jahnke}, K. and {Ligori}, S. and {Madrid}, F. and {Martin}, L. and {Morgante}, G. and {Pamplona}, T. and {Prieto}, E. and {Riva}, M. and {Toledo}, R. and {Trifoglio}, M. and {Zerbi}, F. and {Abdalla}, F. and {Douspis}, M. and {Grenet}, C. and {Borgani}, S. and {Bouwens}, R. and {Courbin}, F. and {Delouis}, J. -M. and {Dubath}, P. and {Fontana}, A. and {Frailis}, M. and {Grazian}, A. and {Koppenh{\"o}fer}, J. and {Mansutti}, O. and {Melchior}, M. and {Mignoli}, M. and {Mohr}, J. and {Neissner}, C. and {Noddle}, K. and {Poncet}, M. and {Scodeggio}, M. and {Serrano}, S. and {Shane}, N. and {Starck}, J. -L. and {Surace}, C. and {Taylor}, A. and {Verdoes-Kleijn}, G. and {Vuerli}, C. and {Williams}, O.~R. and {Zacchei}, A. and {Altieri}, B. and {Escudero Sanz}, I. and {Kohley}, R. and {Oosterbroek}, T. and {Astier}, P. and {Bacon}, D. and {Bardelli}, S. and {Baugh}, C. and {Bellagamba}, F. and {Benoist}, C. and {Bianchi}, D. and {Biviano}, A. and {Branchini}, E. and {Carbone}, C. and {Cardone}, V. and {Clements}, D. and {Colombi}, S. and {Conselice}, C. and {Cresci}, G. and {Deacon}, N. and {Dunlop}, J. and {Fedeli}, C. and {Fontanot}, F. and {Franzetti}, P. and {Giocoli}, C. and {Garcia-Bellido}, J. and {Gow}, J. and {Heavens}, A. and {Hewett}, P. and {Heymans}, C. and {Holland}, A. and {Huang}, Z. and {Ilbert}, O. and {Joachimi}, B. and {Jennins}, E. and {Kerins}, E. and {Kiessling}, A. and {Kirk}, D. and {Kotak}, R. and {Krause}, O. and {Lahav}, O. and {van Leeuwen}, F. and {Lesgourgues}, J. and {Lombardi}, M. and {Magliocchetti}, M. and {Maguire}, K. and {Majerotto}, E. and {Maoli}, R. and {Marulli}, F. and {Maurogordato}, S. and {McCracken}, H. and {McLure}, R. and {Melchiorri}, A. and {Merson}, A. and {Moresco}, M. and {Nonino}, M. and {Norberg}, P. and {Peacock}, J. and {Pello}, R. and {Penny}, M. and {Pettorino}, V. and {Di Porto}, C. and {Pozzetti}, L. and {Quercellini}, C. and {Radovich}, M. and {Rassat}, A. and {Roche}, N. and {Ronayette}, S. and {Rossetti}, E. and {Sartoris}, B. and {Schneider}, P. and {Semboloni}, E. and {Serjeant}, S. and {Simpson}, F. and {Skordis}, C. and {Smadja}, G. and {Smartt}, S. and {Spano}, P. and {Spiro}, S. and {Sullivan}, M. and {Tilquin}, A. and {Trotta}, R. and {Verde}, L. and {Wang}, Y. and {Williger}, G. and {Zhao}, G. and {Zoubian}, J. and {Zucca}, E.},
        title = "{Euclid Definition Study Report}",
      journal = {ESA/SRE(2011)12},
         year = 2011,
        month = oct,
          eid = {arXiv:1110.3193},
        pages = {arXiv:1110.3193},
          doi = {10.48550/arXiv.1110.3193},
archivePrefix = {arXiv},
       eprint = {1110.3193},
 primaryClass = {astro-ph.CO},
       adsurl = {https://ui.adsabs.harvard.edu/abs/2011arXiv1110.3193L}
}

@INPROCEEDINGS{Cropper16,
       author = {{Cropper}, Mark and {Pottinger}, S. and {Niemi}, S. and {Azzollini}, R. and {Denniston}, J. and {Szafraniec}, M. and {Awan}, S. and {Mellier}, Y. and {Berthe}, M. and {Martignac}, J. and {Cara}, C. and {Di Giorgio}, A. -M. and {Sciortino}, A. and {Bozzo}, E. and {Genolet}, L. and {Cole}, R. and {Philippon}, A. and {Hailey}, M. and {Hunt}, T. and {Swindells}, I. and {Holland}, A. and {Gow}, J. and {Murray}, N. and {Hall}, D. and {Skottfelt}, J. and {Amiaux}, J. and {Laureijs}, R. and {Racca}, G. and {Salvignol}, J. -C. and {Short}, A. and {Lorenzo Alvarez}, J. and {Kitching}, T. and {Hoekstra}, H. and {Massey}, R. and {Israel}, H.},
        title = "{VIS: the visible imager for Euclid}",
    booktitle = {Space Telescopes and Instrumentation 2016: Optical, Infrared, and Millimeter Wave},
         year = 2016,
       editor = {{MacEwen}, Howard A. and {Fazio}, Giovanni G. and {Lystrup}, Makenzie and {Batalha}, Natalie and {Siegler}, Nicholas and {Tong}, Edward C.},
       series = {SPIE Conf. Ser.},
       volume = {9904},
        month = jul,
          eid = {99040Q},
        pages = {99040Q},
          doi = {10.1117/12.2234739},
archivePrefix = {arXiv},
       eprint = {1608.08603},
 primaryClass = {astro-ph.IM},
       adsurl = {https://ui.adsabs.harvard.edu/abs/2016SPIE.9904E..0QC}
}

@ARTICLE{Spergel2015,
       author = {{Spergel}, D. and {Gehrels}, N. and {Baltay}, C. and {Bennett}, D. and {Breckinridge}, J. and {Donahue}, M. and {Dressler}, A. and {Gaudi}, B.~S. and {Greene}, T. and {Guyon}, O. and {Hirata}, C. and {Kalirai}, J. and {Kasdin }, N.~J. and {Macintosh}, B. and {Moos}, W. and {Perlmutter}, S. and {Postman}, M. and {Rauscher}, B. and {Rhodes}, J. and {Wang}, Y. and {Weinberg}, D. and {Benford}, D. and {Hudson}, M. and {Jeong}, W. -S. and {Mellier}, Y. and {Traub}, W. and {Yamada}, T. and {Capak}, P. and {Colbert}, J. and {Masters}, D. and {Penny}, M. and {Savransky}, D. and {Stern}, D. and {Zimmerman}, N. and {Barry}, R. and {Bartusek}, L. and {Carpenter}, K. and {Cheng}, E. and {Content}, D. and {Dekens}, F. and {Demers}, R. and {Grady}, K. and {Jackson}, C. and {Kuan}, G. and {Kruk}, J. and {Melton}, M. and {Nemati}, B. and {Parvin}, B. and {Poberezhskiy}, I. and {Peddie}, C. and {Ruffa}, J. and {Wallace}, J.~K. and {Whipple}, A. and {Wollack}, E. and {Zhao}, F.},
        title = "{Wide-Field InfrarRed Survey Telescope-Astrophysics Focused Telescope Assets WFIRST-AFTA 2015 Report}",
      journal = {arXiv:1503.03757},
         year = 2015,
        month = mar,
          eid = {},
        pages = {},
          doi = {},
archivePrefix = {},
       eprint = {},
 primaryClass = {astro-ph.IM},
       adsurl = {https://ui.adsabs.harvard.edu/abs/2015arXiv150303757S}
}

@ARTICLE{Hogg2004,
       author = {{Hogg}, David W. and {Blanton}, Michael R. and {Brinchmann}, Jarle and {Eisenstein}, Daniel J. and {Schlegel}, David J. and {Gunn}, James E. and {McKay}, Timothy A. and {Rix}, Hans-Walter and {Bahcall}, Neta A. and {Brinkmann}, J. and {Meiksin}, Avery},
        title = "{The Dependence on Environment of the Color-Magnitude Relation of Galaxies}",
      journal = {\apjl},
         year = 2004,
        month = jan,
       volume = {601},
       number = {1},
        pages = {L29-L32},
          doi = {10.1086/381749},
archivePrefix = {arXiv},
       eprint = {astro-ph/0307336},
 primaryClass = {astro-ph},
       adsurl = {https://ui.adsabs.harvard.edu/abs/2004ApJ...601L..29H}
}

@ARTICLE{Gruetzbauch2011,
       author = {{Gr{\"u}tzbauch}, Ruth and {Conselice}, Christopher J. and {Varela}, Jes{\'u}s and {Bundy}, Kevin and {Cooper}, Michael C. and {Skibba}, Ramin and {Willmer}, Christopher N.~A.},
        title = "{How does galaxy environment matter? The relationship between galaxy environments, colour and stellar mass at 0.4 < z < 1 in the Palomar/DEEP2 survey}",
      journal = {\mnras},
         year = 2011,
        month = feb,
       volume = {411},
       number = {2},
        pages = {929-946},
          doi = {10.1111/j.1365-2966.2010.17727.x},
archivePrefix = {arXiv},
       eprint = {1009.3189},
 primaryClass = {astro-ph.CO},
       adsurl = {https://ui.adsabs.harvard.edu/abs/2011MNRAS.411..929G}
}

@article{Welikala2025,
    author = {Welikala, N and Miller, L and Taylor, A N and Congedo, G},
    title = {Measuring the Evolution of Bulge, Disk and Colour Gradients in HST Observations of Galaxies with 3D Modelling},
    journal = {\mnras},
    pages = {stag2140},
    year = {2026},
    month = {11},
    issn = {0035-8711},
    doi = {10.1093/mnras/stag2140},
    url = {https://doi.org/10.1093/mnras/stag2140},
    eprint = {https://academic.oup.com/mnras/advance-article-pdf/doi/10.1093/mnras/stag2140/73385541/stag2140.pdf},
}

@ARTICLE{Tanaka2018,
       author = {{Tanaka}, Masayuki and {Coupon}, Jean and {Hsieh}, Bau-Ching and {Mineo}, Sogo and {Nishizawa}, Atsushi J. and {Speagle}, Joshua and {Furusawa}, Hisanori and {Miyazaki}, Satoshi and {Murayama}, Hitoshi},
        title = "{Photometric redshifts for Hyper Suprime-Cam Subaru Strategic Program Data Release 1}",
      journal = {\pasj},
         year = 2018,
        month = jan,
       volume = {70},
          eid = {S9},
        pages = {S9},
          doi = {10.1093/pasj/psx077},
archivePrefix = {arXiv},
       eprint = {1704.05988},
 primaryClass = {astro-ph.GA},
       adsurl = {https://ui.adsabs.harvard.edu/abs/2018PASJ...70S...9T}
}

@ARTICLE{Ivezic2019,
       author = {{Ivezi{\'c}}, {\v{Z}}eljko and {Kahn}, Steven M. and {Tyson}, J. Anthony and {Abel}, Bob and {Acosta}, Emily and {Allsman}, Robyn and {Alonso}, David and {AlSayyad}, Yusra and {Anderson}, Scott F. and {Andrew}, John and {Angel}, James Roger P. and {Angeli}, George Z. and {Ansari}, Reza and {Antilogus}, Pierre and {Araujo}, Constanza and {Armstrong}, Robert and {Arndt}, Kirk T. and {Astier}, Pierre and {Aubourg}, {\'E}ric and {Auza}, Nicole and {Axelrod}, Tim S. and {Bard}, Deborah J. and {Barr}, Jeff D. and {Barrau}, Aurelian and {Bartlett}, James G. and {Bauer}, Amanda E. and {Bauman}, Brian J. and {Baumont}, Sylvain and {Bechtol}, Ellen and {Bechtol}, Keith and {Becker}, Andrew C. and {Becla}, Jacek and {Beldica}, Cristina and {Bellavia}, Steve and {Bianco}, Federica B. and {Biswas}, Rahul and {Blanc}, Guillaume and {Blazek}, Jonathan and {Blandford}, Roger D. and {Bloom}, Josh S. and {Bogart}, Joanne and {Bond}, Tim W. and {Booth}, Michael T. and {Borgland}, Anders W. and {Borne}, Kirk and {Bosch}, James F. and {Boutigny}, Dominique and {Brackett}, Craig A. and {Bradshaw}, Andrew and {Brandt}, William Nielsen and {Brown}, Michael E. and {Bullock}, James S. and {Burchat}, Patricia and {Burke}, David L. and {Cagnoli}, Gianpietro and {Calabrese}, Daniel and {Callahan}, Shawn and {Callen}, Alice L. and {Carlin}, Jeffrey L. and {Carlson}, Erin L. and {Chandrasekharan}, Srinivasan and {Charles-Emerson}, Glenaver and {Chesley}, Steve and {Cheu}, Elliott C. and {Chiang}, Hsin-Fang and {Chiang}, James and {Chirino}, Carol and {Chow}, Derek and {Ciardi}, David R. and {Claver}, Charles F. and {Cohen-Tanugi}, Johann and {Cockrum}, Joseph J. and {Coles}, Rebecca and {Connolly}, Andrew J. and {Cook}, Kem H. and {Cooray}, Asantha and {Covey}, Kevin R. and {Cribbs}, Chris and {Cui}, Wei and {Cutri}, Roc and {Daly}, Philip N. and {Daniel}, Scott F. and {Daruich}, Felipe and {Daubard}, Guillaume and {Daues}, Greg and {Dawson}, William and {Delgado}, Francisco and {Dellapenna}, Alfred and {de Peyster}, Robert and {de Val-Borro}, Miguel and {Digel}, Seth W. and {Doherty}, Peter and {Dubois}, Richard and {Dubois-Felsmann}, Gregory P. and {Durech}, Josef and {Economou}, Frossie and {Eifler}, Tim and {Eracleous}, Michael and {Emmons}, Benjamin L. and {Fausti Neto}, Angelo and {Ferguson}, Henry and {Figueroa}, Enrique and {Fisher-Levine}, Merlin and {Focke}, Warren and {Foss}, Michael D. and {Frank}, James and {Freemon}, Michael D. and {Gangler}, Emmanuel and {Gawiser}, Eric and {Geary}, John C. and {Gee}, Perry and {Geha}, Marla and {Gessner}, Charles J.~B. and {Gibson}, Robert R. and {Gilmore}, D. Kirk and {Glanzman}, Thomas and {Glick}, William and {Goldina}, Tatiana and {Goldstein}, Daniel A. and {Goodenow}, Iain and {Graham}, Melissa L. and {Gressler}, William J. and {Gris}, Philippe and {Guy}, Leanne P. and {Guyonnet}, Augustin and {Haller}, Gunther and {Harris}, Ron and {Hascall}, Patrick A. and {Haupt}, Justine and {Hernandez}, Fabio and {Herrmann}, Sven and {Hileman}, Edward and {Hoblitt}, Joshua and {Hodgson}, John A. and {Hogan}, Craig and {Howard}, James D. and {Huang}, Dajun and {Huffer}, Michael E. and {Ingraham}, Patrick and {Innes}, Walter R. and {Jacoby}, Suzanne H. and {Jain}, Bhuvnesh and {Jammes}, Fabrice and {Jee}, M. James and {Jenness}, Tim and {Jernigan}, Garrett and {Jevremovi{\'c}}, Darko and {Johns}, Kenneth and {Johnson}, Anthony S. and {Johnson}, Margaret W.~G. and {Jones}, R. Lynne and {Juramy-Gilles}, Claire and {Juri{\'c}}, Mario and {Kalirai}, Jason S. and {Kallivayalil}, Nitya J. and {Kalmbach}, Bryce and {Kantor}, Jeffrey P. and {Karst}, Pierre and {Kasliwal}, Mansi M. and {Kelly}, Heather and {Kessler}, Richard and {Kinnison}, Veronica and {Kirkby}, David and {Knox}, Lloyd and {Kotov}, Ivan V. and {Krabbendam}, Victor L. and {Krughoff}, K. Simon and {Kub{\'a}nek}, Petr and {Kuczewski}, John and {Kulkarni}, Shri and {Ku}, John and {Kurita}, Nadine R. and {Lage}, Craig S. and {Lambert}, Ron and {Lange}, Travis and {Langton}, J. Brian and {Le Guillou}, Laurent and {Levine}, Deborah and {Liang}, Ming and {Lim}, Kian-Tat and {Lintott}, Chris J. and {Long}, Kevin E. and {Lopez}, Margaux and {Lotz}, Paul J. and {Lupton}, Robert H. and {Lust}, Nate B. and {MacArthur}, Lauren A. and {Mahabal}, Ashish and {Mandelbaum}, Rachel and {Markiewicz}, Thomas W. and {Marsh}, Darren S. and {Marshall}, Philip J. and {Marshall}, Stuart and {May}, Morgan and {McKercher}, Robert and {McQueen}, Michelle and {Meyers}, Joshua and {Migliore}, Myriam and {Miller}, Michelle and {Mills}, David J. and {Miraval}, Connor and {Moeyens}, Joachim and {Moolekamp}, Fred E. and {Monet}, David G. and {Moniez}, Marc and {Monkewitz}, Serge and {Montgomery}, Christopher and {Morrison}, Christopher B. and {Mueller}, Fritz and {Muller}, Gary P. and {Mu{\~n}oz Arancibia}, Freddy and {Neill}, Douglas R. and {Newbry}, Scott P. and {Nief}, Jean-Yves and {Nomerotski}, Andrei and {Nordby}, Martin and {O'Connor}, Paul and {Oliver}, John and {Olivier}, Scot S. and {Olsen}, Knut and {O'Mullane}, William and {Ortiz}, Sandra and {Osier}, Shawn and {Owen}, Russell E. and {Pain}, Reynald and {Palecek}, Paul E. and {Parejko}, John K. and {Parsons}, James B. and {Pease}, Nathan M. and {Peterson}, J. Matt and {Peterson}, John R. and {Petravick}, Donald L. and {Libby Petrick}, M.~E. and {Petry}, Cathy E. and {Pierfederici}, Francesco and {Pietrowicz}, Stephen and {Pike}, Rob and {Pinto}, Philip A. and {Plante}, Raymond and {Plate}, Stephen and {Plutchak}, Joel P. and {Price}, Paul A. and {Prouza}, Michael and {Radeka}, Veljko and {Rajagopal}, Jayadev and {Rasmussen}, Andrew P. and {Regnault}, Nicolas and {Reil}, Kevin A. and {Reiss}, David J. and {Reuter}, Michael A. and {Ridgway}, Stephen T. and {Riot}, Vincent J. and {Ritz}, Steve and {Robinson}, Sean and {Roby}, William and {Roodman}, Aaron and {Rosing}, Wayne and {Roucelle}, Cecille and {Rumore}, Matthew R. and {Russo}, Stefano and {Saha}, Abhijit and {Sassolas}, Benoit and {Schalk}, Terry L. and {Schellart}, Pim and {Schindler}, Rafe H. and {Schmidt}, Samuel and {Schneider}, Donald P. and {Schneider}, Michael D. and {Schoening}, William and {Schumacher}, German and {Schwamb}, Megan E. and {Sebag}, Jacques and {Selvy}, Brian and {Sembroski}, Glenn H. and {Seppala}, Lynn G. and {Serio}, Andrew and {Serrano}, Eduardo and {Shaw}, Richard A. and {Shipsey}, Ian and {Sick}, Jonathan and {Silvestri}, Nicole and {Slater}, Colin T. and {Smith}, J. Allyn and {Smith}, R. Chris and {Sobhani}, Shahram and {Soldahl}, Christine and {Storrie-Lombardi}, Lisa and {Stover}, Edward and {Strauss}, Michael A. and {Street}, Rachel A. and {Stubbs}, Christopher W. and {Sullivan}, Ian S. and {Sweeney}, Donald and {Swinbank}, John D. and {Szalay}, Alexander and {Takacs}, Peter and {Tether}, Stephen A. and {Thaler}, Jon J. and {Thayer}, John Gregg and {Thomas}, Sandrine and {Thornton}, Adam J. and {Thukral}, Vaikunth and {Tice}, Jeffrey and {Trilling}, David E. and {Turri}, Max and {Van Berg}, Richard and {Vanden Berk}, Daniel and {Vetter}, Kurt and {Virieux}, Francoise and {Vucina}, Tomislav and {Wahl}, William and {Walkowicz}, Lucianne and {Walsh}, Brian and {Walter}, Christopher W. and {Wang}, Daniel L. and {Wang}, Shin-Yawn and {Warner}, Michael and {Wiecha}, Oliver and {Willman}, Beth and {Winters}, Scott E. and {Wittman}, David and {Wolff}, Sidney C. and {Wood-Vasey}, W. Michael and {Wu}, Xiuqin and {Xin}, Bo and {Yoachim}, Peter and {Zhan}, Hu},
        title = "{LSST: From Science Drivers to Reference Design and Anticipated Data Products}",
      journal = {\apj},
         year = 2019,
        month = mar,
       volume = {873},
       number = {2},
          eid = {111},
        pages = {111},
          doi = {10.3847/1538-4357/ab042c},
archivePrefix = {arXiv},
       eprint = {0805.2366},
 primaryClass = {astro-ph},
       adsurl = {https://ui.adsabs.harvard.edu/abs/2019ApJ...873..111I}
}

@ARTICLE{Cypriano2010,
       author = {{Cypriano}, E.~S. and {Amara}, A. and {Voigt}, L.~M. and {Bridle}, S.~L. and {Abdalla}, F.~B. and {R{\'e}fr{\'e}gier}, A. and {Seiffert}, M. and {Rhodes}, J.},
        title = "{Cosmic shear requirements on the wavelength dependence of telescope point spread functions}",
      journal = {\mnras},
         year = 2010,
        month = jun,
       volume = {405},
       number = {1},
        pages = {494-502},
          doi = {10.1111/j.1365-2966.2010.16461.x},
archivePrefix = {arXiv},
       eprint = {1001.0759},
 primaryClass = {astro-ph.CO},
       adsurl = {https://ui.adsabs.harvard.edu/abs/2010MNRAS.405..494C}
}

@ARTICLE{Eriksen2018,
       author = {{Eriksen}, Martin and {Hoekstra}, Henk},
        title = "{Implications of a wavelength-dependent PSF for weak lensing measurements}",
      journal = {\mnras},
         year = 2018,
        month = jul,
       volume = {477},
       number = {3},
        pages = {3433-3448},
          doi = {10.1093/mnras/sty830},
archivePrefix = {arXiv},
       eprint = {1707.04334},
 primaryClass = {astro-ph.CO},
       adsurl = {https://ui.adsabs.harvard.edu/abs/2018MNRAS.477.3433E}
}

@ARTICLE{Kamath2020,
       author = {{Kamath}, Sowmya and {Meyers}, Joshua E. and {Burchat}, Patricia R.},
        title = "{Shear Measurement Bias Due to Spatially Varying Spectral Energy Distributions in Galaxies}",
      journal = {\apj},
         year = 2020,
        month = jan,
       volume = {888},
       number = {1},
          eid = {23},
        pages = {23},
          doi = {10.3847/1538-4357/ab54cb},
       adsurl = {https://ui.adsabs.harvard.edu/abs/2020ApJ...888...23K}
}

@ARTICLE{Voigt2012,
       author = {{Voigt}, L.~M. and {Bridle}, S.~L. and {Amara}, A. and {Cropper}, M. and {Kitching}, T.~D. and {Massey}, R. and {Rhodes}, J. and {Schrabback}, T.},
        title = "{The impact of galaxy colour gradients on cosmic shear measurement}",
      journal = {\mnras},
         year = 2012,
        month = apr,
       volume = {421},
       number = {2},
        pages = {1385-1398},
          doi = {10.1111/j.1365-2966.2011.20395.x},
archivePrefix = {arXiv},
       eprint = {1105.5595},
 primaryClass = {astro-ph.CO},
       adsurl = {https://ui.adsabs.harvard.edu/abs/2012MNRAS.421.1385V}
}

@ARTICLE{Liaudat2023,
       author = {{Liaudat}, Tob{\'\i}as I. and {Starck}, Jean-Luc and {Kilbinger}, Martin},
        title = "{Point spread function modelling for astronomical telescopes: a review focused on weak gravitational lensing studies}",
      journal = {Frontiers in Astronomy and Space Sciences},
         year = 2023,
        month = oct,
       volume = {10},
          eid = {1158213},
        pages = {1158213},
          doi = {10.3389/fspas.2023.1158213},
archivePrefix = {arXiv},
       eprint = {2306.07996},
 primaryClass = {astro-ph.IM},
       adsurl = {https://ui.adsabs.harvard.edu/abs/2023FrASS..1058213L}
}

@ARTICLE{Hoekstra2017,
       author = {{Hoekstra}, Henk and {Viola}, Massimo and {Herbonnet}, Ricardo},
        title = "{A study of the sensitivity of shape measurements to the input parameters of weak-lensing image simulations}",
      journal = {\mnras},
         year = 2017,
        month = jul,
       volume = {468},
       number = {3},
        pages = {3295-3311},
          doi = {10.1093/mnras/stx724},
archivePrefix = {arXiv},
       eprint = {1609.03281},
 primaryClass = {astro-ph.CO},
       adsurl = {https://ui.adsabs.harvard.edu/abs/2017MNRAS.468.3295H}
}

@ARTICLE{Kannawadi2021,
       author = {{Kannawadi}, Arun and {Rosenberg}, Erik and {Hoekstra}, Henk},
        title = "{Mitigating the effects of undersampling in weak lensing shear estimation with metacalibration}",
      journal = {\mnras},
         year = 2021,
        month = apr,
       volume = {502},
       number = {3},
        pages = {4048-4063},
          doi = {10.1093/mnras/stab211},
archivePrefix = {arXiv},
       eprint = {2010.04164},
 primaryClass = {astro-ph.IM},
       adsurl = {https://ui.adsabs.harvard.edu/abs/2021MNRAS.502.4048K}
}

@ARTICLE{Kannawadi2019,
       author = {{Kannawadi}, Arun and {Hoekstra}, Henk and {Miller}, Lance and {Viola}, Massimo and {Fenech Conti}, Ian and {Herbonnet}, Ricardo and {Erben}, Thomas and {Heymans}, Catherine and {Hildebrandt}, Hendrik and {Kuijken}, Konrad and {Vakili}, Mohammadjavad and {Wright}, Angus H.},
        title = "{Towards emulating cosmic shear data: revisiting the calibration of the shear measurements for the Kilo-Degree Survey}",
      journal = {\aap},
         year = 2019,
        month = apr,
       volume = {624},
          eid = {A92},
        pages = {A92},
          doi = {10.1051/0004-6361/201834819},
archivePrefix = {arXiv},
       eprint = {1812.03983},
 primaryClass = {astro-ph.CO},
       adsurl = {https://ui.adsabs.harvard.edu/abs/2019A&A...624A..92K}
}

@ARTICLE{DES2016,
       author = {{Dark Energy Survey Collaboration}},
        title = "{The Dark Energy Survey: more than dark energy - an overview}",
      journal = {\mnras},
         year = 2016,
        month = aug,
       volume = {460},
       number = {2},
        pages = {1270-1299},
          doi = {10.1093/mnras/stw641},
archivePrefix = {arXiv},
       eprint = {1601.00329},
 primaryClass = {astro-ph.CO},
       adsurl = {https://ui.adsabs.harvard.edu/abs/2016MNRAS.460.1270D}
}

@ARTICLE{Lanusse2021,
       author = {{Lanusse}, Fran{\c{c}}ois and {Mandelbaum}, Rachel and {Ravanbakhsh}, Siamak and {Li}, Chun-Liang and {Freeman}, Peter and {P{\'o}czos}, Barnab{\'a}s},
        title = "{Deep generative models for galaxy image simulations}",
      journal = {\mnras},
         year = 2021,
        month = jul,
       volume = {504},
       number = {4},
        pages = {5543-5555},
          doi = {10.1093/mnras/stab1214},
archivePrefix = {arXiv},
       eprint = {2008.03833},
 primaryClass = {astro-ph.IM},
       adsurl = {https://ui.adsabs.harvard.edu/abs/2021MNRAS.504.5543L}
}

@ARTICLE{Kilbinger2015,
       author = {{Kilbinger}, Martin},
        title = "{Cosmology with cosmic shear observations: a review}",
      journal = {Reports on Progress in Physics},
         year = 2015,
        month = jul,
       volume = {78},
       number = {8},
          eid = {086901},
        pages = {086901},
          doi = {10.1088/0034-4885/78/8/086901},
archivePrefix = {arXiv},
       eprint = {1411.0115},
 primaryClass = {astro-ph.CO},
       adsurl = {https://ui.adsabs.harvard.edu/abs/2015RPPh...78h6901K}
}

@ARTICLE{Bartelmann2001,
       author = {{Bartelmann}, M. and {Schneider}, P.},
        title = "{Weak gravitational lensing}",
      journal = {\physrep},
         year = 2001,
        month = jan,
       volume = {340},
       number = {4-5},
        pages = {291-472},
          doi = {10.1016/S0370-1573(00)00082-X},
archivePrefix = {arXiv},
       eprint = {astro-ph/9912508},
 primaryClass = {astro-ph},
       adsurl = {https://ui.adsabs.harvard.edu/abs/2001PhR...340..291B}
}

@INPROCEEDINGS{Bertin2020,
       author = {{Bertin}, E. and {Schefer}, M. and {Apostolakos}, N. and {{\'A}lvarez-Ayll{\'o}n}, A. and {Dubath}, P. and {K{\"u}mmel}, M.},
        title = "{The SourceXtractor++ Software}",
    booktitle = {Astronomical Data Analysis Software and Systems XXIX},
         year = 2020,
       editor = {{Pizzo}, R. and {Deul}, E.~R. and {Mol}, J.~D. and {de Plaa}, J. and {Verkouter}, H.},
       series = {ASP Conference Series},
       volume = {527},
        month = jan,
        pages = {461},
       adsurl = {https://ui.adsabs.harvard.edu/abs/2020ASPC..527..461B}
}

@INPROCEEDINGS{Bertin2011,
       author = {{Bertin}, E.},
        title = "{Automated Morphometry with SExtractor and PSFEx}",
    booktitle = {Astronomical Data Analysis Software and Systems XX},
         year = 2011,
       editor = {{Evans}, I.~N. and {Accomazzi}, A. and {Mink}, D.~J. and {Rots}, A.~H.},
       series = {ASP Conference Series},
       volume = {442},
        month = jul,
        pages = {435},
       adsurl = {https://ui.adsabs.harvard.edu/abs/2011ASPC..442..435B}
}

@ARTICLE{Kuemmel2022,
       author = {{K{\"u}mmel}, M. and {{\'A}lvarez-Ayll{\'o}n}, A. and {Bertin}, E. and {Dubath}, P. and {Gavazzi}, R. and {Hartley}, W. and {Schefer}, M.},
        title = "{Using the SourceXtractor++ package for data reduction}",
      journal = {arXiv e-prints},
         year = 2022,
        month = dec,
          eid = {arXiv:2212.02428},
        pages = {arXiv:2212.02428},
          doi = {10.48550/arXiv.2212.02428},
archivePrefix = {arXiv},
       eprint = {2212.02428},
 primaryClass = {astro-ph.IM},
       adsurl = {https://ui.adsabs.harvard.edu/abs/2022arXiv221202428K}
}

@ARTICLE{Huff2017,
       author = {{Huff}, Eric and {Mandelbaum}, Rachel},
        title = "{Metacalibration: Direct Self-Calibration of Biases in Shear Measurement}",
      journal = {arXiv:1702.02600},
         year = 2017,
        month = feb,
          eid = {},
        pages = {},
          doi = {},
archivePrefix = {},
       eprint = {},
 primaryClass = {astro-ph.CO},
       adsurl = {https://ui.adsabs.harvard.edu/abs/2017arXiv170202600H}
}

@ARTICLE{Mandelbaum2018b,
       author = {{Mandelbaum}, Rachel},
        title = "{Weak Lensing for Precision Cosmology}",
      journal = {\araa},
         year = 2018,
        month = sep,
       volume = {56},
        pages = {393-433},
          doi = {10.1146/annurev-astro-081817-051928},
archivePrefix = {arXiv},
       eprint = {1710.03235},
 primaryClass = {astro-ph.CO},
       adsurl = {https://ui.adsabs.harvard.edu/abs/2018ARA&A..56..393M}
}

@ARTICLE{Sheldon2017,
       author = {{Sheldon}, Erin S. and {Huff}, Eric M.},
        title = "{Practical Weak-lensing Shear Measurement with Metacalibration}",
      journal = {\apj},
         year = 2017,
        month = may,
       volume = {841},
       number = {1},
          eid = {24},
        pages = {24},
          doi = {10.3847/1538-4357/aa704b},
archivePrefix = {arXiv},
       eprint = {1702.02601},
 primaryClass = {astro-ph.CO},
       adsurl = {https://ui.adsabs.harvard.edu/abs/2017ApJ...841...24S}
}

@ARTICLE{Kaiser1995,
       author = {{Kaiser}, Nick and {Squires}, Gordon and {Broadhurst}, Tom},
        title = "{A Method for Weak Lensing Observations}",
      journal = {\apj},
         year = 1995,
        month = aug,
       volume = {449},
        pages = {460},
          doi = {10.1086/176071},
archivePrefix = {arXiv},
       eprint = {astro-ph/9411005},
 primaryClass = {astro-ph},
       adsurl = {https://ui.adsabs.harvard.edu/abs/1995ApJ...449..460K}
}

@ARTICLE{Luppino1997,
       author = {{Luppino}, G.~A. and {Kaiser}, Nick},
        title = "{Detection of Weak Lensing by a Cluster of Galaxies at z = 0.83}",
      journal = {\apj},
         year = 1997,
        month = jan,
       volume = {475},
       number = {1},
        pages = {20-28},
          doi = {10.1086/303508},
archivePrefix = {arXiv},
       eprint = {astro-ph/9601194},
 primaryClass = {astro-ph},
       adsurl = {https://ui.adsabs.harvard.edu/abs/1997ApJ...475...20L}
}

@ARTICLE{Hoekstra1998,
       author = {{Hoekstra}, Henk and {Franx}, Marijn and {Kuijken}, Konrad and {Squires}, Gordon},
        title = "{Weak Lensing Analysis of CL 1358+62 Using Hubble Space Telescope Observations}",
      journal = {\apj},
         year = 1998,
        month = sep,
       volume = {504},
       number = {2},
        pages = {636-660},
          doi = {10.1086/306102},
       adsurl = {https://ui.adsabs.harvard.edu/abs/1998ApJ...504..636H}
}

@ARTICLE{Zuntz2013,
       author = {{Zuntz}, Joe and {Kacprzak}, Tomasz and {Voigt}, Lisa and {Hirsch}, Michael and {Rowe}, Barnaby and {Bridle}, Sarah},
        title = "{IM3SHAPE: a maximum likelihood galaxy shear measurement code for cosmic gravitational lensing}",
      journal = {\mnras},
         year = 2013,
        month = sep,
       volume = {434},
       number = {2},
        pages = {1604-1618},
          doi = {10.1093/mnras/stt1125},
archivePrefix = {arXiv},
       eprint = {1302.0183},
 primaryClass = {astro-ph.CO},
       adsurl = {https://ui.adsabs.harvard.edu/abs/2013MNRAS.434.1604Z}
}

@ARTICLE{Miller2007,
       author = {{Miller}, L. and {Kitching}, T.~D. and {Heymans}, C. and {Heavens}, A.~F. and {van Waerbeke}, L.},
        title = "{Bayesian galaxy shape measurement for weak lensing surveys - I. Methodology and a fast-fitting algorithm}",
      journal = {\mnras},
         year = 2007,
        month = nov,
       volume = {382},
       number = {1},
        pages = {315-324},
          doi = {10.1111/j.1365-2966.2007.12363.x},
archivePrefix = {arXiv},
       eprint = {0708.2340},
 primaryClass = {astro-ph},
       adsurl = {https://ui.adsabs.harvard.edu/abs/2007MNRAS.382..315M}
}

@ARTICLE{Rowe2015,
       author = {{Rowe}, B.~T.~P. and {Jarvis}, M. and {Mandelbaum}, R. and {Bernstein}, G.~M. and {Bosch}, J. and {Simet}, M. and {Meyers}, J.~E. and {Kacprzak}, T. and {Nakajima}, R. and {Zuntz}, J. and {Miyatake}, H. and {Dietrich}, J.~P. and {Armstrong}, R. and {Melchior}, P. and {Gill}, M.~S.~S.},
        title = "{GALSIM: The modular galaxy image simulation toolkit}",
      journal = {Astronomy and Computing},
         year = 2015,
        month = apr,
       volume = {10},
        pages = {121-150},
          doi = {10.1016/j.ascom.2015.02.002},
archivePrefix = {arXiv},
       eprint = {1407.7676},
 primaryClass = {astro-ph.IM},
       adsurl = {https://ui.adsabs.harvard.edu/abs/2015A&C....10..121R}
}

@ARTICLE{Hirata2003,
       author = {{Hirata}, Christopher and {Seljak}, Uro{\v{s}}},
        title = "{Shear calibration biases in weak-lensing surveys}",
      journal = {\mnras},
         year = 2003,
        month = aug,
       volume = {343},
       number = {2},
        pages = {459-480},
          doi = {10.1046/j.1365-8711.2003.06683.x},
archivePrefix = {arXiv},
       eprint = {astro-ph/0301054},
 primaryClass = {astro-ph},
       adsurl = {https://ui.adsabs.harvard.edu/abs/2003MNRAS.343..459H}
}

@ARTICLE{Hoekstra2015,
       author = {{Hoekstra}, Henk and {Herbonnet}, Ricardo and {Muzzin}, Adam and {Babul}, Arif and {Mahdavi}, Andi and {Viola}, Massimo and {Cacciato}, Marcello},
        title = "{The Canadian Cluster Comparison Project: detailed study of systematics and updated weak lensing masses}",
      journal = {\mnras},
         year = 2015,
        month = may,
       volume = {449},
       number = {1},
        pages = {685-714},
          doi = {10.1093/mnras/stv275},
archivePrefix = {arXiv},
       eprint = {1502.01883},
 primaryClass = {astro-ph.CO},
       adsurl = {https://ui.adsabs.harvard.edu/abs/2015MNRAS.449..685H}
}

@INPROCEEDINGS{Carretero2017,
       author = {{Carretero}, J. and {Tallada}, P. and {Casals}, J. and {Caubet}, M. and {Castander}, F. and {Blot}, L. and {Alarc{\'o}n}, A. and {Serrano}, S. and {Fosalba}, P. and {Acosta-Silva}, C. and {Tonello}, N. and {Torradeflot}, F. n. and {Eriksen}, M. and {Neissner}, C. and {Delfino}, M.},
        title = "{CosmoHub and SciPIC: Massive cosmological data analysis, distribution and generation using a Big Data platform}",
    booktitle = {Proceedings of the European Physical Society Conference on High Energy Physics. 5-12 July},
         year = 2017,
        month = jul,
          eid = {488},
        pages = {488},
          doi = {10.22323/1.314.0488},
       adsurl = {https://ui.adsabs.harvard.edu/abs/2017ehep.confE.488C}
}

@ARTICLE{Tallada2020,
       author = {{Tallada}, P. and {Carretero}, J. and {Casals}, J. and {Acosta-Silva}, C. and {Serrano}, S. and {Caubet}, M. and {Castander}, F.~J. and {C{\'e}sar}, E. and {Crocce}, M. and {Delfino}, M. and {Eriksen}, M. and {Fosalba}, P. and {Gazta{\~n}aga}, E. and {Merino}, G. and {Neissner}, C. and {Tonello}, N.},
        title = "{CosmoHub: Interactive exploration and distribution of astronomical data on Hadoop}",
      journal = {Astronomy and Computing},
         year = 2020,
        month = jul,
       volume = {32},
          eid = {100391},
        pages = {100391},
          doi = {10.1016/j.ascom.2020.100391},
archivePrefix = {arXiv},
       eprint = {2003.03217},
 primaryClass = {astro-ph.IM},
       adsurl = {https://ui.adsabs.harvard.edu/abs/2020A&C....3200391T}
}

@ARTICLE{Sersic1963,
       author = {{S{\'e}rsic}, J.~L.},
        title = "{Influence of the atmospheric and instrumental dispersion on the brightness distribution in a galaxy}",
      journal = {Boletin de la Asociacion Argentina de Astronomia La Plata Argentina},
         year = 1963,
        month = feb,
       volume = {6},
        pages = {41-43},
       adsurl = {https://ui.adsabs.harvard.edu/abs/1963BAAA....6...41S}
}

@ARTICLE{Hoekstra2021,
       author = {{Hoekstra}, Henk and {Kannawadi}, Arun and {Kitching}, Thomas D.},
        title = "{Accounting for object detection bias in weak gravitational lensing studies}",
      journal = {\aap},
         year = 2021,
        month = feb,
       volume = {646},
          eid = {A124},
        pages = {A124},
          doi = {10.1051/0004-6361/202038998},
archivePrefix = {arXiv},
       eprint = {2010.04178},
 primaryClass = {astro-ph.CO},
       adsurl = {https://ui.adsabs.harvard.edu/abs/2021A&A...646A.124H}
}

@ARTICLE{Gwyn2025,
       author = {{Gwyn}, Stephen and {McConnachie}, Alan W. and {Cuillandre}, Jean-Charles and {Chambers}, Kenneth C. and {Magnier}, Eugene A. and {de Boer}, Thomas and {Hudson}, Michael J. and {Oguri}, Masamune and {Furusawa}, Hisanori and {Hildebrandt}, Hendrik and {Carlberg}, Raymond and {Ellison}, Sara L. and {Furusawa}, Junko and {Gavazzi}, Rapha{\"e}l and {Ibata}, Rodrigo and {Mellier}, Yannick and {Osato}, Ken and {Aussel}, H. and {Baumont}, Lucie and {Bayer}, Manuel and {Boulade}, Olivier and {C{\^o}t{\'e}}, Patrick and {Chemaly}, David and {Daley}, Cail and {Duc}, Pierre-Alain and {Durret}, Florence and {Ellien}, A. and {Fabbro}, S{\'e}bastien and {Ferreira}, Leonardo and {Fitriana}, Itsna K. and {Le Floc'h}, Emeric and {Fudamoto}, Yoshinobu and {Gao}, Hua and {Goh}, L.~W.~K. and {Goto}, Tomotsugu and {Guerrini}, Sacha and {Guinot}, Axel and {H{\'e}nault-Brunet}, Vincent and {Hammer}, Francois and {Harikane}, Yuichi and {Hayashi}, Kohei and {Heesters}, Nick and {Ichikawa}, Kohei and {Kilbinger}, Martin and {Kuzma}, P.~B. and {Li}, Qinxun and {Liaudat}, Tob{\'\i}as I. and {Lin}, Chien-Cheng and {M{\"u}ller}, Oliver and {Martin}, Nicolas F. and {Matsuoka}, Yoshiki and {Medina}, Gustavo E. and {Miyatake}, Hironao and {Miyazaki}, Satoshi and {Mpetha}, Charlie T. and {Nagao}, Tohru and {Navarro}, Julio F. and {Niwano}, Masafumi and {Ogami}, Itsuki and {Okabe}, Nobuhiro and {Onoue}, Masafusa and {Paek}, Gregory S.~H. and {Parker}, Laura C. and {Patton}, David R. and {Peters}, Fabian Hervas and {Prunet}, Simon and {S{\'a}nchez-Janssen}, Rub{\'e}n and {Schultheis}, M. and {Sestito}, Federico and {Smith}, Simon E.~T. and {Starck}, J.-L. and {Starkenburg}, Else and {Stone}, Connor and {Storfer}, Christopher and {Suzuki}, Yoshihisa and {Erben}, T. and {Taibi}, Salvatore and {Thomas}, G.~F. and {Toba}, Yoshiki and {Uchiyama}, Hisakazu and {Valls-Gabaud}, David and {Venn}, Kim A. and {Van Waerbeke}, Ludovic and {Wainscoat}, Richard J. and {Wilkinson}, Scott and {Wittje}, Anna and {Yoshida}, Taketo and {Zhang}, TianFang and {Zhong}, Yuxing},
        title = "{UNIONS: The Ultraviolet Near-infrared Optical Northern Survey}",
      journal = {\aj},
         year = 2025,
        month = dec,
       volume = {170},
       number = {6},
          eid = {324},
        pages = {324},
          doi = {10.3847/1538-3881/ae03ab},
archivePrefix = {arXiv},
       eprint = {2503.13783},
 primaryClass = {astro-ph.GA},
       adsurl = {https://ui.adsabs.harvard.edu/abs/2025AJ....170..324G}
}

@ARTICLE{Angles2018,
       author = {{Angles}, Tom{\'a}s and {Mallat}, St{\'e}phane},
        title = "{Generative networks as inverse problems with Scattering transforms}",
      journal = {arXiv:1805.06621},
         year = 2018,
        month = may,
          eid = {},
        pages = {},
          doi = {},
archivePrefix = {},
       eprint = {},
 primaryClass = {cs.LG},
       adsurl = {https://ui.adsabs.harvard.edu/abs/2018arXiv180506621A}
}

@ARTICLE{Mallat2012,
       author = {{Mallat}, St{\'e}phane},
        title = {Group Invariant Scattering},
      journal = {Communications on Pure and Applied Mathematics},
         year = 2012,
       volume = {65},
       number = {10},
        pages = {1331-1398},
          doi = {https://doi.org/10.1002/cpa.21413},
       eprint = {1101.2286},
 primaryClass = {math.FA},
       adsurl = {https://ui.adsabs.harvard.edu/abs/2011arXiv1101.2286M}

}

@ARTICLE{Andreux2018,
       author = {{Andreux}, Mathieu and {Angles}, Tom{\'a}s and {Exarchakis}, Georgios and {Leonarduzzi}, Roberto and {Rochette}, Gaspar and {Thiry}, Louis and {Zarka}, John and {Mallat}, St{\'e}phane and {and{\'e}n}, Joakim and {Belilovsky}, Eugene and {Bruna}, Joan and {Lostanlen}, Vincent and {Chaudhary}, Muawiz and {Hirn}, Matthew J. and {Oyallon}, Edouard and {Zhang}, Sixin and {Cella}, Carmine and {Eickenberg}, Michael},
        title = "{Kymatio: Scattering Transforms in Python}",
        journal = {Journal of Machine Learning Research},
        year    = {2020},
        month   = jan, 
        volume  = {21},
        number  = {60},
        pages   = {1--6},
          doi = {10.48550/arXiv.1812.11214},
archivePrefix = {arXiv},
       eprint = {1812.11214},
 primaryClass = {cs.LG},
       adsurl = {https://ui.adsabs.harvard.edu/abs/2018arXiv181211214A}
}

@INPROCEEDINGS{Paszke2019, 
       author = {Paszke, Adam and Gross, Sam and Massa, Francisco and Lerer, Adam and Bradbury, James and Chanan, Gregory and Killeen, Trevor and Lin, Zeming and Gimelshein, Natalia and Antiga, Luca and Desmaison, Alban and K\"{o}pf, Andreas and Yang, Edward and DeVito, Zach and Raison, Martin and Tejani, Alykhan and Chilamkurthy, Sasank and Steiner, Benoit and Fang, Lu and Bai, Junjie and Chintala, Soumith}, 
        title = {PyTorch: an imperative style, high-performance deep learning library}, 
    year = {2019}, 
    publisher = {Curran Associates Inc.}, 
      address = {Red Hook, NY, USA}, 
    booktitle = {Proceedings of the 33rd International Conference on Neural Information Processing Systems}, 
       editor = {H. Wallach and H. Larochelle and A. Beygelzimer and F. d\textquotesingle Alch\'{e}-Buc and E. Fox and R. Garnett},
    articleno = {721}, 
     numpages = {12}, 
       adsurl = {https://ui.adsabs.harvard.edu/abs/2019arXiv191201703P}
}

@ARTICLE{Scoville2007,
       author = {{Scoville}, N. and {Aussel}, H. and {Brusa}, M. and {Capak}, P. and {Carollo}, C.~M. and {Elvis}, M. and {Giavalisco}, M. and {Guzzo}, L. and {Hasinger}, G. and {Impey}, C. and {Kneib}, J. -P. and {LeFevre}, O. and {Lilly}, S.~J. and {Mobasher}, B. and {Renzini}, A. and {Rich}, R.~M. and {Sanders}, D.~B. and {Schinnerer}, E. and {Schminovich}, D. and {Shopbell}, P. and {Taniguchi}, Y. and {Tyson}, N.~D.},
        title = "{The Cosmic Evolution Survey (COSMOS): Overview}",
      journal = {\apjs},
         year = 2007,
        month = sep,
       volume = {172},
       number = {1},
        pages = {1-8},
          doi = {10.1086/516585},
archivePrefix = {arXiv},
       eprint = {astro-ph/0612305},
 primaryClass = {astro-ph},
       adsurl = {https://ui.adsabs.harvard.edu/abs/2007ApJS..172....1S}
}

@ARTICLE{Mandelbaum2014,
       author = {{Mandelbaum}, Rachel and {Rowe}, Barnaby and {Bosch}, James and {Chang}, Chihway and {Courbin}, Frederic and {Gill}, Mandeep and {Jarvis}, Mike and {Kannawadi}, Arun and {Kacprzak}, Tomasz and {Lackner}, Claire and {Leauthaud}, Alexie and {Miyatake}, Hironao and {Nakajima}, Reiko and {Rhodes}, Jason and {Simet}, Melanie and {Zuntz}, Joe and {Armstrong}, Bob and {Bridle}, Sarah and {Coupon}, Jean and {Dietrich}, J{\"o}rg P. and {Gentile}, Marc and {Heymans}, Catherine and {Jurling}, Alden S. and {Kent}, Stephen M. and {Kirkby}, David and {Margala}, Daniel and {Massey}, Richard and {Melchior}, Peter and {Peterson}, John and {Roodman}, Aaron and {Schrabback}, Tim},
        title = "{The Third Gravitational Lensing Accuracy Testing (GREAT3) Challenge Handbook}",
      journal = {\apjs},
         year = 2014,
        month = may,
       volume = {212},
       number = {1},
          eid = {5},
        pages = {5},
          doi = {10.1088/0067-0049/212/1/5},
archivePrefix = {arXiv},
       eprint = {1308.4982},
 primaryClass = {astro-ph.CO},
       adsurl = {https://ui.adsabs.harvard.edu/abs/2014ApJS..212....5M}
}

@ARTICLE{Stefanon2017,
       author = {{Stefanon}, Mauro and {Yan}, Haojing and {Mobasher}, Bahram and {Barro}, Guillermo and {Donley}, Jennifer L. and {Fontana}, Adriano and {Hemmati}, Shoubaneh and {Koekemoer}, Anton M. and {Lee}, BoMee and {Lee}, Seong-Kook and {Nayyeri}, Hooshang and {Peth}, Michael and {Pforr}, Janine and {Salvato}, Mara and {Wiklind}, Tommy and {Wuyts}, Stijn and {Ashby}, Matthew L.~N. and {Castellano}, Marco and {Conselice}, Christopher J. and {Cooper}, Michael C. and {Cooray}, Asantha R. and {Dolch}, Timothy and {Ferguson}, Henry and {Galametz}, Audrey and {Giavalisco}, Mauro and {Guo}, Yicheng and {Willner}, Steven P. and {Dickinson}, Mark E. and {Faber}, Sandra M. and {Fazio}, Giovanni G. and {Gardner}, Jonathan P. and {Gawiser}, Eric and {Grazian}, Andrea and {Grogin}, Norman A. and {Kocevski}, Dale and {Koo}, David C. and {Lee}, Kyoung-Soo and {Lucas}, Ray A. and {McGrath}, Elizabeth J. and {Nandra}, Kirpal and {Newman}, Jeffrey A. and {van der Wel}, Arjen},
        title = "{CANDELS Multi-wavelength Catalogs: Source Identification and Photometry in the CANDELS Extended Groth Strip}",
      journal = {\apjs},
         year = 2017,
        month = apr,
       volume = {229},
       number = {2},
          eid = {32},
        pages = {32},
          doi = {10.3847/1538-4365/aa66cb},
archivePrefix = {arXiv},
       eprint = {1703.05768},
 primaryClass = {astro-ph.GA},
       adsurl = {https://ui.adsabs.harvard.edu/abs/2017ApJS..229...32S}
}

@ARTICLE{Grogin2011,
       author = {{Grogin}, Norman A. and {Kocevski}, Dale D. and {Faber}, S.~M. and {Ferguson}, Henry C. and {Koekemoer}, Anton M. and {Riess}, Adam G. and {Acquaviva}, Viviana and {Alexander}, David M. and {Almaini}, Omar and {Ashby}, Matthew L.~N. and {Barden}, Marco and {Bell}, Eric F. and {Bournaud}, Fr{\'e}d{\'e}ric and {Brown}, Thomas M. and {Caputi}, Karina I. and {Casertano}, Stefano and {Cassata}, Paolo and {Castellano}, Marco and {Challis}, Peter and {Chary}, Ranga-Ram and {Cheung}, Edmond and {Cirasuolo}, Michele and {Conselice}, Christopher J. and {Roshan Cooray}, Asantha and {Croton}, Darren J. and {Daddi}, Emanuele and {Dahlen}, Tomas and {Dav{\'e}}, Romeel and {de Mello}, Du{\'\i}lia F. and {Dekel}, Avishai and {Dickinson}, Mark and {Dolch}, Timothy and {Donley}, Jennifer L. and {Dunlop}, James S. and {Dutton}, Aaron A. and {Elbaz}, David and {Fazio}, Giovanni G. and {Filippenko}, Alexei V. and {Finkelstein}, Steven L. and {Fontana}, Adriano and {Gardner}, Jonathan P. and {Garnavich}, Peter M. and {Gawiser}, Eric and {Giavalisco}, Mauro and {Grazian}, Andrea and {Guo}, Yicheng and {Hathi}, Nimish P. and {H{\"a}ussler}, Boris and {Hopkins}, Philip F. and {Huang}, Jia-Sheng and {Huang}, Kuang-Han and {Jha}, Saurabh W. and {Kartaltepe}, Jeyhan S. and {Kirshner}, Robert P. and {Koo}, David C. and {Lai}, Kamson and {Lee}, Kyoung-Soo and {Li}, Weidong and {Lotz}, Jennifer M. and {Lucas}, Ray A. and {Madau}, Piero and {McCarthy}, Patrick J. and {McGrath}, Elizabeth J. and {McIntosh}, Daniel H. and {McLure}, Ross J. and {Mobasher}, Bahram and {Moustakas}, Leonidas A. and {Mozena}, Mark and {Nandra}, Kirpal and {Newman}, Jeffrey A. and {Niemi}, Sami-Matias and {Noeske}, Kai G. and {Papovich}, Casey J. and {Pentericci}, Laura and {Pope}, Alexandra and {Primack}, Joel R. and {Rajan}, Abhijith and {Ravindranath}, Swara and {Reddy}, Naveen A. and {Renzini}, Alvio and {Rix}, Hans-Walter and {Robaina}, Aday R. and {Rodney}, Steven A. and {Rosario}, David J. and {Rosati}, Piero and {Salimbeni}, Sara and {Scarlata}, Claudia and {Siana}, Brian and {Simard}, Luc and {Smidt}, Joseph and {Somerville}, Rachel S. and {Spinrad}, Hyron and {Straughn}, Amber N. and {Strolger}, Louis-Gregory and {Telford}, Olivia and {Teplitz}, Harry I. and {Trump}, Jonathan R. and {van der Wel}, Arjen and {Villforth}, Carolin and {Wechsler}, Risa H. and {Weiner}, Benjamin J. and {Wiklind}, Tommy and {Wild}, Vivienne and {Wilson}, Grant and {Wuyts}, Stijn and {Yan}, Hao-Jing and {Yun}, Min S.},
        title = "{CANDELS: The Cosmic Assembly Near-infrared Deep Extragalactic Legacy Survey}",
      journal = {\apjs},
         year = 2011,
        month = dec,
       volume = {197},
       number = {2},
          eid = {35},
        pages = {35},
          doi = {10.1088/0067-0049/197/2/35},
archivePrefix = {arXiv},
       eprint = {1105.3753},
 primaryClass = {astro-ph.CO},
       adsurl = {https://ui.adsabs.harvard.edu/abs/2011ApJS..197...35G}
}

@ARTICLE{Massey2007b,
       author = {{Massey}, Richard and {Heymans}, Catherine and {Berg{\'e}}, Joel and {Bernstein}, Gary and {Bridle}, Sarah and {Clowe}, Douglas and {Dahle}, H{\r{a}}kon and {Ellis}, Richard and {Erben}, Thomas and {Hetterscheidt}, Marco and {High}, F. William and {Hirata}, Christopher and {Hoekstra}, Henk and {Hudelot}, Patrick and {Jarvis}, Mike and {Johnston}, David and {Kuijken}, Konrad and {Margoniner}, Vera and {Mandelbaum}, Rachel and {Mellier}, Yannick and {Nakajima}, Reiko and {Paulin-Henriksson}, Stephane and {Peeples}, Molly and {Roat}, Chris and {Refregier}, Alexandre and {Rhodes}, Jason and {Schrabback}, Tim and {Schirmer}, Mischa and {Seljak}, Uro{\v{s}} and {Semboloni}, Elisabetta and {van Waerbeke}, Ludovic},
        title = "{The Shear Testing Programme 2: Factors affecting high-precision weak-lensing analyses}",
      journal = {\mnras},
         year = 2007,
        month = mar,
       volume = {376},
       number = {1},
        pages = {13-38},
          doi = {10.1111/j.1365-2966.2006.11315.x},
archivePrefix = {arXiv},
       eprint = {astro-ph/0608643},
 primaryClass = {astro-ph},
       adsurl = {https://ui.adsabs.harvard.edu/abs/2007MNRAS.376...13M}
}

@ARTICLE{Bernstein2002,
       author = {{Bernstein}, G.~M. and {Jarvis}, M.},
        title = "{Shapes and Shears, Stars and Smears: Optimal Measurements for Weak Lensing}",
      journal = {\aj},
         year = 2002,
        month = feb,
       volume = {123},
       number = {2},
        pages = {583-618},
          doi = {10.1086/338085},
archivePrefix = {arXiv},
       eprint = {astro-ph/0107431},
 primaryClass = {astro-ph},
       adsurl = {https://ui.adsabs.harvard.edu/abs/2002AJ....123..583B}
}

@ARTICLE{Conti2017,
       author = {{Fenech Conti}, I. and {Herbonnet}, R. and {Hoekstra}, H. and {Merten}, J. and {Miller}, L. and {Viola}, M.},
        title = "{Calibration of weak-lensing shear in the Kilo-Degree Survey}",
      journal = {\mnras},
         year = 2017,
        month = may,
       volume = {467},
       number = {2},
        pages = {1627-1651},
          doi = {10.1093/mnras/stx200},
archivePrefix = {arXiv},
       eprint = {1606.05337},
 primaryClass = {astro-ph.CO},
       adsurl = {https://ui.adsabs.harvard.edu/abs/2017MNRAS.467.1627F}
}

@ARTICLE{Kingma2014,
       author = {{Kingma}, Diederik P. and {Ba}, Jimmy},
        title = "{Adam: A Method for Stochastic Optimization}",
      journal = {arXiv:1412.6980},
         year = 2014,
        month = dec,
          eid = {},
        pages = {},
          doi = {},
archivePrefix = {},
       eprint = {},
 primaryClass = {cs.LG},
       adsurl = {https://ui.adsabs.harvard.edu/abs/2014arXiv1412.6980K}
}

@ARTICLE{Kennedy2016,
       author = {{Kennedy}, Rebecca and {Bamford}, Steven P. and {H{\"a}u{\ss}ler}, Boris and {Baldry}, Ivan and {Bremer}, Malcolm and {Brough}, Sarah and {Brown}, Michael J.~I. and {Driver}, Simon and {Duncan}, Kenneth and {Graham}, Alister W. and {Holwerda}, Benne W. and {Hopkins}, Andrew M. and {Kelvin}, Lee S. and {Lange}, Rebecca and {Phillipps}, Steven and {Vika}, Marina and {Vulcani}, Benedetta},
        title = "{Galaxy And Mass Assembly (GAMA): understanding the wavelength dependence of galaxy structure with bulge-disc decompositions}",
      journal = {\mnras},
         year = 2016,
        month = aug,
       volume = {460},
       number = {4},
        pages = {3458-3471},
          doi = {10.1093/mnras/stw1176},
archivePrefix = {arXiv},
       eprint = {1605.04720},
 primaryClass = {astro-ph.GA},
       adsurl = {https://ui.adsabs.harvard.edu/abs/2016MNRAS.460.3458K}
}

@ARTICLE{LaBarbera2010,
       author = {{La Barbera}, F. and {De Carvalho}, R.~R. and {De La Rosa}, I.~G. and {Gal}, R.~R. and {Swindle}, R. and {Lopes}, P.~A.~A.},
        title = "{Spider. IV. Optical and Near-infrared Color Gradients in Early-type Galaxies: New Insight into Correlations with Galaxy Properties}",
      journal = {\aj},
         year = 2010,
        month = nov,
       volume = {140},
       number = {5},
        pages = {1528-1556},
          doi = {10.1088/0004-6256/140/5/1528},
archivePrefix = {arXiv},
       eprint = {1006.4056},
 primaryClass = {astro-ph.CO},
       adsurl = {https://ui.adsabs.harvard.edu/abs/2010AJ....140.1528L}
}

@ARTICLE{Pasha2023,
       author = {{Pasha}, Imad and {Miller}, Tim B.},
        title = "{pysersic: A Python package for determining galaxy structural properties via Bayesian inference, accelerated with jax}",
      journal = {The Journal of Open Source Software},
         year = 2023,
        month = jun,
       volume = {8}, 
       number = {89}, 
        pages = {5703},
          eid = {arXiv:2306.05454},
          doi = {10.21105/joss.05703},
archivePrefix = {arXiv},
       eprint = {2306.05454},
 primaryClass = {astro-ph.GA},
       adsurl = {https://ui.adsabs.harvard.edu/abs/2023arXiv230605454P}
}

@ARTICLE{Pujol2019,
       author = {{Pujol}, Arnau and {Kilbinger}, Martin and {Sureau}, Florent and {Bobin}, Jerome},
        title = "{A highly precise shear bias estimator independent of the measured shape noise}",
      journal = {\aap},
         year = 2019,
        month = jan,
       volume = {621},
          eid = {A2},
        pages = {A2},
          doi = {10.1051/0004-6361/201833740},
archivePrefix = {arXiv},
       eprint = {1806.10537},
 primaryClass = {astro-ph.CO},
       adsurl = {https://ui.adsabs.harvard.edu/abs/2019A&A...621A...2P}
}

@ARTICLE{Abraham1996,
       author = {{Abraham}, Roberto G. and {van den Bergh}, Sidney and {Glazebrook}, Karl and {Ellis}, Richard S. and {Santiago}, Basilio X. and {Surma}, Peter and {Griffiths}, Richard E.},
        title = "{The Morphologies of Distant Galaxies. II. Classifications from the Hubble Space Telescope Medium Deep Survey}",
      journal = {\apjs},
         year = 1996,
        month = nov,
       volume = {107},
        pages = {1},
          doi = {10.1086/192352},
       adsurl = {https://ui.adsabs.harvard.edu/abs/1996ApJS..107....1A}
}

@ARTICLE{Conselice2005,
       author = {{Conselice}, Christopher J. and {Blackburne}, Jeffrey A. and {Papovich}, Casey},
        title = "{The Luminosity, Stellar Mass, and Number Density Evolution of Field Galaxies of Known Morphology from z = 0.5 to 3}",
      journal = {\apj},
         year = 2005,
        month = feb,
       volume = {620},
       number = {2},
        pages = {564-583},
          doi = {10.1086/426102},
archivePrefix = {arXiv},
       eprint = {astro-ph/0405001},
 primaryClass = {astro-ph},
       adsurl = {https://ui.adsabs.harvard.edu/abs/2005ApJ...620..564C}
}

@MISC{Bradley2022,
       author = {{Bradley}, Larry and {Sip{\H{o}}cz}, Brigitta and {Robitaille}, Thomas and {Tollerud}, Erik and {Vin{\'\i}cius}, Z{\'e} and {Deil}, Christoph and {Barbary}, Kyle and {Wilson}, Tom J and {Busko}, Ivo and {Donath}, Axel and {G{\"u}nther}, Hans Moritz and {Cara}, Mihai and {Lim}, P.~L. and {Me{\ss}linger}, Sebastian and {Conseil}, Simon and {Bostroem}, Azalee and {Droettboom}, Michael and {Bray}, E.~M. and {Andersen Bratholm}, Lars and {Jamieson}, William and {Ginsburg}, Adam and {Barentsen}, Geert and {Craig}, Matt and {Morris}, Brett M. and {Perrin}, Marshall and {Rathi}, Shivangee and {Pascual}, Sergio and {Perren}, Gabriel and {Georgiev}, Iskren Y. and {Kerzendorf}, Wolfgang},
        title = "{astropy/photutils: 1.9.0}",
 howpublished = {Zenodo},
         year = 2023,
        month = aug,
          eid = {10.5281/zenodo.596036},
          doi = {10.5281/zenodo.596036},
      version = {1.9.0},
    publisher = {Zenodo},
       adsurl = {https://ui.adsabs.harvard.edu/abs/2022zndo....596036B}
}

@ARTICLE{Massey2010,
       author = {{Massey}, Richard and {Kitching}, Thomas and {Richard}, Johan},
        title = "{The dark matter of gravitational lensing}",
      journal = {Reports on Progress in Physics},
         year = 2010,
        month = aug,
       volume = {73},
       number = {8},
          eid = {086901},
        pages = {086901},
          doi = {10.1088/0034-4885/73/8/086901},
archivePrefix = {arXiv},
       eprint = {1001.1739},
 primaryClass = {astro-ph.CO},
       adsurl = {https://ui.adsabs.harvard.edu/abs/2010RPPh...73h6901M}
}

@ARTICLE{Massey2013,
       author = {{Massey}, Richard and {Hoekstra}, Henk and {Kitching}, Thomas and {Rhodes}, Jason and {Cropper}, Mark and {Amiaux}, J{\'e}r{\^o}me and {Harvey}, David and {Mellier}, Yannick and {Meneghetti}, Massimo and {Miller}, Lance and {Paulin-Henriksson}, St{\'e}phane and {Pires}, Sandrine and {Scaramella}, Roberto and {Schrabback}, Tim},
        title = "{Origins of weak lensing systematics, and requirements on future instrumentation (or knowledge of instrumentation)}",
      journal = {\mnras},
         year = 2013,
        month = feb,
       volume = {429},
       number = {1},
        pages = {661-678},
          doi = {10.1093/mnras/sts371},
archivePrefix = {arXiv},
       eprint = {1210.7690},
 primaryClass = {astro-ph.CO},
       adsurl = {https://ui.adsabs.harvard.edu/abs/2013MNRAS.429..661M}
}

@ARTICLE{Lawrence2007,
       author = {{Lawrence}, A. and {Warren}, S.~J. and {Almaini}, O. and {Edge}, A.~C. and {Hambly}, N.~C. and {Jameson}, R.~F. and {Lucas}, P. and {Casali}, M. and {Adamson}, A. and {Dye}, S. and {Emerson}, J.~P. and {Foucaud}, S. and {Hewett}, P. and {Hirst}, P. and {Hodgkin}, S.~T. and {Irwin}, M.~J. and {Lodieu}, N. and {McMahon}, R.~G. and {Simpson}, C. and {Smail}, I. and {Mortlock}, D. and {Folger}, M.},
        title = "{The UKIRT Infrared Deep Sky Survey (UKIDSS)}",
      journal = {\mnras},
         year = 2007,
        month = aug,
       volume = {379},
       number = {4},
        pages = {1599-1617},
          doi = {10.1111/j.1365-2966.2007.12040.x},
archivePrefix = {arXiv},
       eprint = {astro-ph/0604426},
 primaryClass = {astro-ph},
       adsurl = {https://ui.adsabs.harvard.edu/abs/2007MNRAS.379.1599L}
}

@ARTICLE{Bertin1996,
       author = {{Bertin}, E. and {Arnouts}, S.},
        title = "{SExtractor: Software for source extraction.}",
      journal = {\aaps},
         year = 1996,
        month = jun,
       volume = {117},
        pages = {393-404},
          doi = {10.1051/aas:1996164},
       adsurl = {https://ui.adsabs.harvard.edu/abs/1996A&AS..117..393B}
}

@ARTICLE{Cirasuolo2007,
       author = {{Cirasuolo}, M. and {McLure}, R.~J. and {Dunlop}, J.~S. and {Almaini}, O. and {Foucaud}, S. and {Smail}, Ian and {Sekiguchi}, K. and {Simpson}, C. and {Eales}, S. and {Dye}, S. and {Watson}, M.~G. and {Page}, M.~J. and {Hirst}, P.},
        title = "{The evolution of the near-infrared galaxy luminosity function and colour bimodality up to z \raisebox{-0.5ex}\textasciitilde= 2 from the UKIDSS Ultra Deep Survey Early Data Release}",
      journal = {\mnras},
         year = 2007,
        month = sep,
       volume = {380},
       number = {2},
        pages = {585-595},
          doi = {10.1111/j.1365-2966.2007.12038.x},
archivePrefix = {arXiv},
       eprint = {astro-ph/0609287},
 primaryClass = {astro-ph},
       adsurl = {https://ui.adsabs.harvard.edu/abs/2007MNRAS.380..585C}
}

@ARTICLE{Giavalisco2004,
       author = {{Giavalisco}, M. and {Ferguson}, H.~C. and {Koekemoer}, A.~M. and {Dickinson}, M. and {Alexander}, D.~M. and {Bauer}, F.~E. and {Bergeron}, J. and {Biagetti}, C. and {Brandt}, W.~N. and {Casertano}, S. and {Cesarsky}, C. and {Chatzichristou}, E. and {Conselice}, C. and {Cristiani}, S. and {Da Costa}, L. and {Dahlen}, T. and {de Mello}, D. and {Eisenhardt}, P. and {Erben}, T. and {Fall}, S.~M. and {Fassnacht}, C. and {Fosbury}, R. and {Fruchter}, A. and {Gardner}, J.~P. and {Grogin}, N. and {Hook}, R.~N. and {Hornschemeier}, A.~E. and {Idzi}, R. and {Jogee}, S. and {Kretchmer}, C. and {Laidler}, V. and {Lee}, K.~S. and {Livio}, M. and {Lucas}, R. and {Madau}, P. and {Mobasher}, B. and {Moustakas}, L.~A. and {Nonino}, M. and {Padovani}, P. and {Papovich}, C. and {Park}, Y. and {Ravindranath}, S. and {Renzini}, A. and {Richardson}, M. and {Riess}, A. and {Rosati}, P. and {Schirmer}, M. and {Schreier}, E. and {Somerville}, R.~S. and {Spinrad}, H. and {Stern}, D. and {Stiavelli}, M. and {Strolger}, L. and {Urry}, C.~M. and {Vandame}, B. and {Williams}, R. and {Wolf}, C.},
        title = "{The Great Observatories Origins Deep Survey: Initial Results from Optical and Near-Infrared Imaging}",
      journal = {\apjl},
         year = 2004,
        month = jan,
       volume = {600},
       number = {2},
        pages = {L93-L98},
          doi = {10.1086/379232},
archivePrefix = {arXiv},
       eprint = {astro-ph/0309105},
 primaryClass = {astro-ph},
       adsurl = {https://ui.adsabs.harvard.edu/abs/2004ApJ...600L..93G}
}

@ARTICLE{Davis2007,
       author = {{Davis}, M. and {Guhathakurta}, P. and {Konidaris}, N.~P. and {Newman}, J.~A. and {Ashby}, M.~L.~N. and {Biggs}, A.~D. and {Barmby}, P. and {Bundy}, K. and {Chapman}, S.~C. and {Coil}, A.~L. and {Conselice}, C.~J. and {Cooper}, M.~C. and {Croton}, D.~J. and {Eisenhardt}, P.~R.~M. and {Ellis}, R.~S. and {Faber}, S.~M. and {Fang}, T. and {Fazio}, G.~G. and {Georgakakis}, A. and {Gerke}, B.~F. and {Goss}, W.~M. and {Gwyn}, S. and {Harker}, J. and {Hopkins}, A.~M. and {Huang}, J. -S. and {Ivison}, R.~J. and {Kassin}, S.~A. and {Kirby}, E.~N. and {Koekemoer}, A.~M. and {Koo}, D.~C. and {Laird}, E.~S. and {Le Floc'h}, E. and {Lin}, L. and {Lotz}, J.~M. and {Marshall}, P.~J. and {Martin}, D.~C. and {Metevier}, A.~J. and {Moustakas}, L.~A. and {Nandra}, K. and {Noeske}, K.~G. and {Papovich}, C. and {Phillips}, A.~C. and {Rich}, R.~M. and {Rieke}, G.~H. and {Rigopoulou}, D. and {Salim}, S. and {Schiminovich}, D. and {Simard}, L. and {Smail}, I. and {Small}, T.~A. and {Weiner}, B.~J. and {Willmer}, C.~N.~A. and {Willner}, S.~P. and {Wilson}, G. and {Wright}, E.~L. and {Yan}, R.},
        title = "{The All-Wavelength Extended Groth Strip International Survey (AEGIS) Data Sets}",
      journal = {\apjl},
         year = 2007,
        month = may,
       volume = {660},
       number = {1},
        pages = {L1-L6},
          doi = {10.1086/517931},
archivePrefix = {arXiv},
       eprint = {astro-ph/0607355},
 primaryClass = {astro-ph},
       adsurl = {https://ui.adsabs.harvard.edu/abs/2007ApJ...660L...1D}
}

@ARTICLE{Paulin-Henriksson2008,
       author = {{Paulin-Henriksson}, S. and {Amara}, A. and {Voigt}, L. and {Refregier}, A. and {Bridle}, S.~L.},
        title = "{Point spread function calibration requirements for dark energy from cosmic shear}",
      journal = {\aap},
         year = 2008,
        month = jun,
       volume = {484},
       number = {1},
        pages = {67-77},
          doi = {10.1051/0004-6361:20079150},
archivePrefix = {arXiv},
       eprint = {0711.4886},
 primaryClass = {astro-ph},
       adsurl = {https://ui.adsabs.harvard.edu/abs/2008A&A...484...67P}
}

@ARTICLE{Koekemoer2011,
       author = {{Koekemoer}, Anton M. and {Faber}, S.~M. and {Ferguson}, Henry C. and {Grogin}, Norman A. and {Kocevski}, Dale D. and {Koo}, David C. and {Lai}, Kamson and {Lotz}, Jennifer M. and {Lucas}, Ray A. and {McGrath}, Elizabeth J. and {Ogaz}, Sara and {Rajan}, Abhijith and {Riess}, Adam G. and {Rodney}, Steve A. and {Strolger}, Louis and {Casertano}, Stefano and {Castellano}, Marco and {Dahlen}, Tomas and {Dickinson}, Mark and {Dolch}, Timothy and {Fontana}, Adriano and {Giavalisco}, Mauro and {Grazian}, Andrea and {Guo}, Yicheng and {Hathi}, Nimish P. and {Huang}, Kuang-Han and {van der Wel}, Arjen and {Yan}, Hao-Jing and {Acquaviva}, Viviana and {Alexander}, David M. and {Almaini}, Omar and {Ashby}, Matthew L.~N. and {Barden}, Marco and {Bell}, Eric F. and {Bournaud}, Fr{\'e}d{\'e}ric and {Brown}, Thomas M. and {Caputi}, Karina I. and {Cassata}, Paolo and {Challis}, Peter J. and {Chary}, Ranga-Ram and {Cheung}, Edmond and {Cirasuolo}, Michele and {Conselice}, Christopher J. and {Roshan Cooray}, Asantha and {Croton}, Darren J. and {Daddi}, Emanuele and {Dav{\'e}}, Romeel and {de Mello}, Duilia F. and {de Ravel}, Loic and {Dekel}, Avishai and {Donley}, Jennifer L. and {Dunlop}, James S. and {Dutton}, Aaron A. and {Elbaz}, David and {Fazio}, Giovanni G. and {Filippenko}, Alexei V. and {Finkelstein}, Steven L. and {Frazer}, Chris and {Gardner}, Jonathan P. and {Garnavich}, Peter M. and {Gawiser}, Eric and {Gruetzbauch}, Ruth and {Hartley}, Will G. and {H{\"a}ussler}, Boris and {Herrington}, Jessica and {Hopkins}, Philip F. and {Huang}, Jia-Sheng and {Jha}, Saurabh W. and {Johnson}, Andrew and {Kartaltepe}, Jeyhan S. and {Khostovan}, Ali A. and {Kirshner}, Robert P. and {Lani}, Caterina and {Lee}, Kyoung-Soo and {Li}, Weidong and {Madau}, Piero and {McCarthy}, Patrick J. and {McIntosh}, Daniel H. and {McLure}, Ross J. and {McPartland}, Conor and {Mobasher}, Bahram and {Moreira}, Heidi and {Mortlock}, Alice and {Moustakas}, Leonidas A. and {Mozena}, Mark and {Nandra}, Kirpal and {Newman}, Jeffrey A. and {Nielsen}, Jennifer L. and {Niemi}, Sami and {Noeske}, Kai G. and {Papovich}, Casey J. and {Pentericci}, Laura and {Pope}, Alexandra and {Primack}, Joel R. and {Ravindranath}, Swara and {Reddy}, Naveen A. and {Renzini}, Alvio and {Rix}, Hans-Walter and {Robaina}, Aday R. and {Rosario}, David J. and {Rosati}, Piero and {Salimbeni}, Sara and {Scarlata}, Claudia and {Siana}, Brian and {Simard}, Luc and {Smidt}, Joseph and {Snyder}, Diana and {Somerville}, Rachel S. and {Spinrad}, Hyron and {Straughn}, Amber N. and {Telford}, Olivia and {Teplitz}, Harry I. and {Trump}, Jonathan R. and {Vargas}, Carlos and {Villforth}, Carolin and {Wagner}, Cory R. and {Wandro}, Pat and {Wechsler}, Risa H. and {Weiner}, Benjamin J. and {Wiklind}, Tommy and {Wild}, Vivienne and {Wilson}, Grant and {Wuyts}, Stijn and {Yun}, Min S.},
        title = "{CANDELS: The Cosmic Assembly Near-infrared Deep Extragalactic Legacy Survey{\textemdash}The Hubble Space Telescope Observations, Imaging Data Products, and Mosaics}",
      journal = {\apjs},
         year = 2011,
        month = dec,
       volume = {197},
       number = {2},
          eid = {36},
        pages = {36},
          doi = {10.1088/0067-0049/197/2/36},
archivePrefix = {arXiv},
       eprint = {1105.3754},
 primaryClass = {astro-ph.CO},
       adsurl = {https://ui.adsabs.harvard.edu/abs/2011ApJS..197...36K}
}

@ARTICLE{Tewes2019,
       author = {{Tewes}, M. and {Kuntzer}, T. and {Nakajima}, R. and {Courbin}, F. and {Hildebrandt}, H. and {Schrabback}, T.},
        title = "{Weak-lensing shear measurement with machine learning. Teaching artificial neural networks about feature noise}",
      journal = {\aap},
         year = 2019,
        month = jan,
       volume = {621},
          eid = {A36},
        pages = {A36},
          doi = {10.1051/0004-6361/201833775},
archivePrefix = {arXiv},
       eprint = {1807.02120},
 primaryClass = {astro-ph.CO},
       adsurl = {https://ui.adsabs.harvard.edu/abs/2019A&A...621A..36T}
}

@ARTICLE{Bundy2005,
       author = {{Bundy}, Kevin and {Ellis}, Richard S. and {Conselice}, Christopher J.},
        title = "{The Mass Assembly Histories of Galaxies of Various Morphologies in the GOODS Fields}",
      journal = {\apj},
         year = 2005,
        month = jun,
       volume = {625},
       number = {2},
        pages = {621-632},
          doi = {10.1086/429549},
archivePrefix = {arXiv},
       eprint = {astro-ph/0502204},
 primaryClass = {astro-ph},
       adsurl = {https://ui.adsabs.harvard.edu/abs/2005ApJ...625..621B}
}

@ARTICLE{Ilbert2009,
       author = {{Ilbert}, O. and {Capak}, P. and {Salvato}, M. and {Aussel}, H. and {McCracken}, H.~J. and {Sanders}, D.~B. and {Scoville}, N. and {Kartaltepe}, J. and {Arnouts}, S. and {Le Floc'h}, E. and {Mobasher}, B. and {Taniguchi}, Y. and {Lamareille}, F. and {Leauthaud}, A. and {Sasaki}, S. and {Thompson}, D. and {Zamojski}, M. and {Zamorani}, G. and {Bardelli}, S. and {Bolzonella}, M. and {Bongiorno}, A. and {Brusa}, M. and {Caputi}, K.~I. and {Carollo}, C.~M. and {Contini}, T. and {Cook}, R. and {Coppa}, G. and {Cucciati}, O. and {de la Torre}, S. and {de Ravel}, L. and {Franzetti}, P. and {Garilli}, B. and {Hasinger}, G. and {Iovino}, A. and {Kampczyk}, P. and {Kneib}, J. -P. and {Knobel}, C. and {Kovac}, K. and {Le Borgne}, J.~F. and {Le Brun}, V. and {Le F{\`e}vre}, O. and {Lilly}, S. and {Looper}, D. and {Maier}, C. and {Mainieri}, V. and {Mellier}, Y. and {Mignoli}, M. and {Murayama}, T. and {Pell{\`o}}, R. and {Peng}, Y. and {P{\'e}rez-Montero}, E. and {Renzini}, A. and {Ricciardelli}, E. and {Schiminovich}, D. and {Scodeggio}, M. and {Shioya}, Y. and {Silverman}, J. and {Surace}, J. and {Tanaka}, M. and {Tasca}, L. and {Tresse}, L. and {Vergani}, D. and {Zucca}, E.},
        title = "{Cosmos Photometric Redshifts with 30-Bands for 2-deg$^{2}$}",
      journal = {\apj},
         year = 2009,
        month = jan,
       volume = {690},
       number = {2},
        pages = {1236-1249},
          doi = {10.1088/0004-637X/690/2/1236},
archivePrefix = {arXiv},
       eprint = {0809.2101},
 primaryClass = {astro-ph},
       adsurl = {https://ui.adsabs.harvard.edu/abs/2009ApJ...690.1236I}
}

@ARTICLE{Poletta2007,
       author = {{Polletta}, M. and {Tajer}, M. and {Maraschi}, L. and {Trinchieri}, G. and {Lonsdale}, C.~J. and {Chiappetti}, L. and {Andreon}, S. and {Pierre}, M. and {Le F{\`e}vre}, O. and {Zamorani}, G. and {Maccagni}, D. and {Garcet}, O. and {Surdej}, J. and {Franceschini}, A. and {Alloin}, D. and {Shupe}, D.~L. and {Surace}, J.~A. and {Fang}, F. and {Rowan-Robinson}, M. and {Smith}, H.~E. and {Tresse}, L.},
        title = "{Spectral Energy Distributions of Hard X-Ray Selected Active Galactic Nuclei in the XMM-Newton Medium Deep Survey}",
      journal = {\apj},
         year = 2007,
        month = jul,
       volume = {663},
       number = {1},
        pages = {81-102},
          doi = {10.1086/518113},
archivePrefix = {arXiv},
       eprint = {astro-ph/0703255},
 primaryClass = {astro-ph},
       adsurl = {https://ui.adsabs.harvard.edu/abs/2007ApJ...663...81P}
}

@ARTICLE{Bruzual2003,
       author = {{Bruzual}, G. and {Charlot}, S.},
        title = "{Stellar population synthesis at the resolution of 2003}",
      journal = {\mnras},
         year = 2003,
        month = oct,
       volume = {344},
       number = {4},
        pages = {1000-1028},
          doi = {10.1046/j.1365-8711.2003.06897.x},
archivePrefix = {arXiv},
       eprint = {astro-ph/0309134},
 primaryClass = {astro-ph},
       adsurl = {https://ui.adsabs.harvard.edu/abs/2003MNRAS.344.1000B}
}

@ARTICLE{Prevot1984,
       author = {{Prévot}, M.~L. and {Lequeux}, J. and {Maurice}, E. and {Prevot}, L. and {Rocca-Volmerange}, B.},
        title = "{The typical interstellar extinction in the Small Magellanic Cloud.}",
      journal = {\aap},
         year = 1984,
        month = mar,
       volume = {132},
        pages = {389-392},
       adsurl = {https://ui.adsabs.harvard.edu/abs/1984A&A...132..389P}
}

@ARTICLE{Czekaj2014,
       author = {{Czekaj}, M.~A. and {Robin}, A.~C. and {Figueras}, F. and {Luri}, X. and {Haywood}, M.},
        title = "{The Besan{\c{c}}on Galaxy model renewed. I. Constraints on the local star formation history from Tycho data}",
      journal = {\aap},
         year = 2014,
        month = apr,
       volume = {564},
          eid = {A102},
        pages = {A102},
          doi = {10.1051/0004-6361/201322139},
archivePrefix = {arXiv},
       eprint = {1402.3257},
 primaryClass = {astro-ph.GA},
       adsurl = {https://ui.adsabs.harvard.edu/abs/2014A&A...564A.102C}
}

@ARTICLE{Calzetti2000,
       author = {{Calzetti}, Daniela and {Armus}, Lee and {Bohlin}, Ralph C. and {Kinney}, Anne L. and {Koornneef}, Jan and {Storchi-Bergmann}, Thaisa},
        title = "{The Dust Content and Opacity of Actively Star-forming Galaxies}",
      journal = {\apj},
         year = 2000,
        month = apr,
       volume = {533},
       number = {2},
        pages = {682-695},
          doi = {10.1086/308692},
archivePrefix = {arXiv},
       eprint = {astro-ph/9911459},
 primaryClass = {astro-ph},
       adsurl = {https://ui.adsabs.harvard.edu/abs/2000ApJ...533..682C}
}

@ARTICLE{Flaugher2015,
       author = {{Flaugher}, B. and {Diehl}, H.~T. and {Honscheid}, K. and {Abbott}, T.~M.~C. and {Alvarez}, O. and {Angstadt}, R. and {Annis}, J.~T. and {Antonik}, M. and {Ballester}, O. and {Beaufore}, L. and {Bernstein}, G.~M. and {Bernstein}, R.~A. and {Bigelow}, B. and {Bonati}, M. and {Boprie}, D. and {Brooks}, D. and {Buckley-Geer}, E.~J. and {Campa}, J. and {Cardiel-Sas}, L. and {Castander}, F.~J. and {Castilla}, J. and {Cease}, H. and {Cela-Ruiz}, J.~M. and {Chappa}, S. and {Chi}, E. and {Cooper}, C. and {da Costa}, L.~N. and {Dede}, E. and {Derylo}, G. and {DePoy}, D.~L. and {de Vicente}, J. and {Doel}, P. and {Drlica-Wagner}, A. and {Eiting}, J. and {Elliott}, A.~E. and {Emes}, J. and {Estrada}, J. and {Fausti Neto}, A. and {Finley}, D.~A. and {Flores}, R. and {Frieman}, J. and {Gerdes}, D. and {Gladders}, M.~D. and {Gregory}, B. and {Gutierrez}, G.~R. and {Hao}, J. and {Holland}, S.~E. and {Holm}, S. and {Huffman}, D. and {Jackson}, C. and {James}, D.~J. and {Jonas}, M. and {Karcher}, A. and {Karliner}, I. and {Kent}, S. and {Kessler}, R. and {Kozlovsky}, M. and {Kron}, R.~G. and {Kubik}, D. and {Kuehn}, K. and {Kuhlmann}, S. and {Kuk}, K. and {Lahav}, O. and {Lathrop}, A. and {Lee}, J. and {Levi}, M.~E. and {Lewis}, P. and {Li}, T.~S. and {Mandrichenko}, I. and {Marshall}, J.~L. and {Martinez}, G. and {Merritt}, K.~W. and {Miquel}, R. and {Mu{\~n}oz}, F. and {Neilsen}, E.~H. and {Nichol}, R.~C. and {Nord}, B. and {Ogando}, R. and {Olsen}, J. and {Palaio}, N. and {Patton}, K. and {Peoples}, J. and {Plazas}, A.~A. and {Rauch}, J. and {Reil}, K. and {Rheault}, J. -P. and {Roe}, N.~A. and {Rogers}, H. and {Roodman}, A. and {Sanchez}, E. and {Scarpine}, V. and {Schindler}, R.~H. and {Schmidt}, R. and {Schmitt}, R. and {Schubnell}, M. and {Schultz}, K. and {Schurter}, P. and {Scott}, L. and {Serrano}, S. and {Shaw}, T.~M. and {Smith}, R.~C. and {Soares-Santos}, M. and {Stefanik}, A. and {Stuermer}, W. and {Suchyta}, E. and {Sypniewski}, A. and {Tarle}, G. and {Thaler}, J. and {Tighe}, R. and {Tran}, C. and {Tucker}, D. and {Walker}, A.~R. and {Wang}, G. and {Watson}, M. and {Weaverdyck}, C. and {Wester}, W. and {Woods}, R. and {Yanny}, B. and {DES Collaboration}},
        title = "{The Dark Energy Camera}",
      journal = {\aj},
         year = 2015,
        month = nov,
       volume = {150},
       number = {5},
          eid = {150},
        pages = {150},
          doi = {10.1088/0004-6256/150/5/150},
archivePrefix = {arXiv},
       eprint = {1504.02900},
 primaryClass = {astro-ph.IM},
       adsurl = {https://ui.adsabs.harvard.edu/abs/2015AJ....150..150F}
}

@ARTICLE{Sheldon2020,
       author = {{Sheldon}, Erin S. and {Becker}, Matthew R. and {MacCrann}, Niall and {Jarvis}, Michael},
        title = "{Mitigating Shear-dependent Object Detection Biases with Metacalibration}",
      journal = {\apj},
         year = 2020,
        month = oct,
       volume = {902},
       number = {2},
          eid = {138},
        pages = {138},
          doi = {10.3847/1538-4357/abb595},
archivePrefix = {arXiv},
       eprint = {1911.02505},
 primaryClass = {astro-ph.CO},
       adsurl = {https://ui.adsabs.harvard.edu/abs/2020ApJ...902..138S}
}

@ARTICLE{Cropper2013,
       author = {{Cropper}, Mark and {Hoekstra}, Henk and {Kitching}, Thomas and {Massey}, Richard and {Amiaux}, J{\'e}r{\^o}me and {Miller}, Lance and {Mellier}, Yannick and {Rhodes}, Jason and {Rowe}, Barnaby and {Pires}, Sandrine and {Saxton}, Curtis and {Scaramella}, Roberto},
        title = "{Defining a weak lensing experiment in space}",
      journal = {\mnras},
         year = 2013,
        month = jun,
       volume = {431},
       number = {4},
        pages = {3103-3126},
          doi = {10.1093/mnras/stt384},
archivePrefix = {arXiv},
       eprint = {1210.7691},
 primaryClass = {astro-ph.IM},
       adsurl = {https://ui.adsabs.harvard.edu/abs/2013MNRAS.431.3103C}
}

@ARTICLE{Semboloni2013,
       author = {{Semboloni}, E. and {Hoekstra}, H. and {Huang}, Z. and {Cardone}, V.~F. and {Cropper}, M. and {Joachimi}, B. and {Kitching}, T. and {Kuijken}, K. and {Lombardi}, M. and {Maoli}, R. and {Mellier}, Y. and {Miller}, L. and {Rhodes}, J. and {Scaramella}, R. and {Schrabback}, T. and {Velander}, M.},
        title = "{On the shear estimation bias induced by the spatial variation of colour across galaxy profiles}",
      journal = {\mnras},
         year = 2013,
        month = jul,
       volume = {432},
       number = {3},
        pages = {2385-2401},
          doi = {10.1093/mnras/stt602},
archivePrefix = {arXiv},
       eprint = {1211.5025},
 primaryClass = {astro-ph.CO},
       adsurl = {https://ui.adsabs.harvard.edu/abs/2013MNRAS.432.2385S}
}

@ARTICLE{Er2018,
       author = {{Er}, X. and {Hoekstra}, H. and {Schrabback}, T. and {Cardone}, V.~F. and {Scaramella}, R. and {Maoli}, R. and {Vicinanza}, M. and {Gillis}, B. and {Rhodes}, J.},
        title = "{Calibration of colour gradient bias in shear measurement using HST/CANDELS data}",
      journal = {\mnras},
         year = 2018,
        month = jun,
       volume = {476},
       number = {4},
        pages = {5645-5657},
          doi = {10.1093/mnras/sty685},
archivePrefix = {arXiv},
       eprint = {1708.06085},
 primaryClass = {astro-ph.CO},
       adsurl = {https://ui.adsabs.harvard.edu/abs/2018MNRAS.476.5645E}
}

@MISC{Kartaltepe2024,
       author = {{Kartaltepe}, Jeyhan and {Bagley}, Micaela and {Battisti}, Andrew J. and {Casey}, Caitlin M. and {Chartab}, Nima and {Civano}, Francesca and {Coulter}, David and {Cox}, Isabella and {Csizi}, Benjamin and {Ding}, Xuheng and {Drakos}, Nicole and {Faisst}, Andreas L. and {Flayhart}, Carter and {Fox}, Ori Dosovitz and {Franco}, Maximilien and {Gillman}, Steven Richard and {Gozaliasl}, Ghassem and {Harish}, Santosh and {Hayward}, Christopher and {Hirschmann}, Michaela and {Ilbert}, Olivier and {Jahnke}, Knud and {Khostovan}, Ali Ahmad and {Koekemoer}, Anton M. and {Larson}, Rebecca L. and {Lin}, Lihwai and {Lin}, Yu-Heng and {Maraston}, Claudia and {Martinez}, Felix and {Mobasher}, Bahram and {Pierel}, Justin and {Rest}, Armin and {Rhodes}, Jason D. and {Robertson}, Brant and {Sanders}, David B. and {Scarlata}, Claudia and {Schinnerer}, Eva and {Schrabback}, Tim and {Scognamiglio}, Diana and {Scoville}, Nicholas Z. and {Shuntov}, Marko and {Silverman}, John David and {Suzuki}, Nao and {Tanaka}, Takumi and {Toft}, Sune and {Vaccari}, Mattia and {Vanderhoof}, Brittany and {Vardoulaki}, Eleni and {Yang}, Lilan},
        title = "{CLUTCH: The COSMOS Legacy UV-Optical Treasury Campaign with Hubble}",
 howpublished = {HST Proposal. Cycle 32, ID. \#17802},
         year = 2024,
        month = jul,
        pages = {17802},
       adsurl = {https://ui.adsabs.harvard.edu/abs/2024hst..prop17802K}
}

\begin{appendix}
\onecolumn

\section{\label{apdx:genmodarch}Generative model architecture}

\begin{figure}[!ht]
    \centering
    \includegraphics[width=1.0\columnwidth]{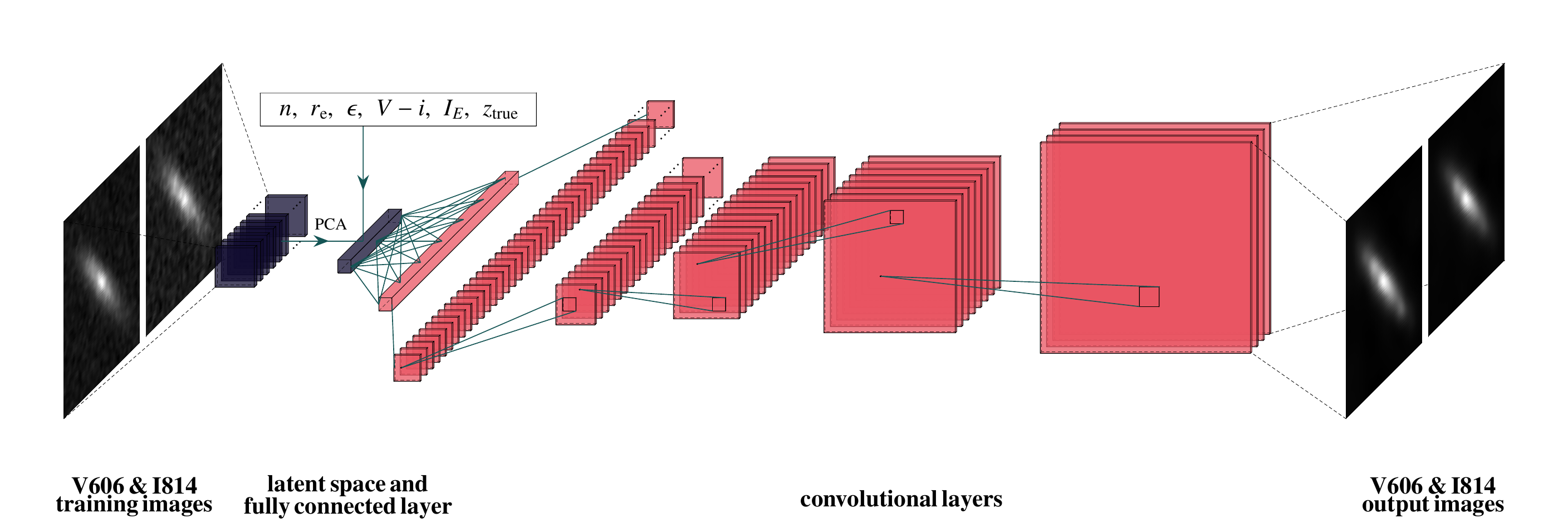}
    \caption{Architecture of the generative model used for generating complex multi-band galaxies. Input images in the V606 and I814 filters are compressed into a latent space via the wavelet scattering transform and PCA. Additional physical parameters (e.g. magnitude, ellipticity, redshift) are injected as additional latent space components. Afterwards, a fully connected layer and five convolutional layers expand the vector back to obtain two separate images in the respective filters. }
    \label{fig:network-architecture}
\end{figure}

Here we provide a more detailed description of the generative model used to sample noise-free, PSF-independent light distributions of complex galaxies in the V606 and I814 bands. The general architecture is sketched in Fig. \ref{fig:network-architecture}. First, we compress the dual-channel image pixel array data set of original HST galaxy postage stamps in the respective filters into second-order scattering fields according to Eq. \eqref{eq:scattering-fields}. We thereby choose $J=5, L=8$, and compute the wavelet scattering with the \texttt{kymatio} package and a \texttt{PyTorch} backend \citep{Andreux2018, Paszke2019}. Afterwards, we construct the latent-space vector with PCA, and add the physical property distributions as additional dimensions. The overall dimensionality is $d=64$, with $N_\mathrm{PCA} = d-N_\mathrm{prop}$ PCA components, where $N_\mathrm{prop}$ is the number of physical properties inserted into the latent model. We fit the PCA on the training data set and then apply it to the test data. As conditional physical properties, we add the $\mathrm{V606}-\mathrm{I814}$ colour, the \Euclid VIS magnitude \IE, the true redshifts $z_\mathrm{true}$, and the morphological parameters Sérsic index $n$, half-light radius $r_\mathrm{e}$, and ellipticity $\epsilon$ in both HST bands. Thus, the network directly learns the joint distribution of typical latent space components and physical parameters, leading to simple and powerful sampling, even conditional from multiple parameters at the same time. 

Next, a fully-connected layer expands and reshapes the latent vector. Subsequently, five transposed convolutional layers with a $5\times 5$ kernel expand the linear layer output back to image scale. Each convolution uses batch normalisation and ReLU activations; the final output uses a $\tanh$ activation. 

During training, we use the ADAM optimiser \citep{Kingma2014} for layer parameter optimisation, a batch size of 128, and a standard $L^2$ loss function
\begin{equation}
    L^2 = \sum_{i=1}^n \, \left[
           I_i^\mathrm{obs, batch}(\vec{\theta}) - \omega\left(\zeta_i^\mathrm{batch}\right)
    \right] ^2,
\end{equation}
where $I_i^\mathrm{obs, batch}$ is the $i$-th batch of training images, $n$ is the number of batches, $\zeta_i^\mathrm{batch}$ are the corresponding latent space embeddings of the batch, and $\omega$ is the specific model architecture through which the embeddings are propagated to create the image outputs. The optimiser adjusts the hyperparameters of $\omega$ during training to minimise this function. 

Additional information on the generative model, albeit only with single-channel inputs in the I814 filter, can be found in \cite{EP-Csizi}. A similar deep learning network based on the wavelet scattering transform was originally proposed by \cite{Angles2018}. 

\section{\label{apdx:infraredtrain} Influence of simulated optical vs. infrared morphologies on \Euclid NISP photometry}

The morphologies of galaxies in the optical and the infrared do not necessarily coincide, so simulations of the VIS and NISP bands using a joint catalogue of shape information might not account for these discrepancies. Because this could affect photometric scatter in the infrared bands between simulations and real data, additional biases could propagate to the photo-$z$ measurement and thereby influence also the SED reconstruction and the subsequent PSF fitting necessary for shape measurement. 

To check the impact of this potential issue, we train an additional network using a joint sample of CANDELS observations in the F606W, F814W, F125W, and F160W bands. The F105W band is not sufficiently covered to provide enough training data, so we omit it here. We can then use the four output images of the generative model to mimic infrared and optical morphologies for \Euclid NISP-like simulations. We create two sets of simulations with this 4-channel model over all four \Euclid bands. One set uses the VIS-band morphology, created from the combination of F606W and F814W described earlier, for both the VIS and NISP simulations, but drawn with the correct pixel scale, magnitude, and PSF of the respective simulated band. The second set uses the two output infrared HST-like images and converts them to NISP band images following the procedure described in \cite{EP-Bergamini} as
\begin{align}
    & f_\mathrm{F125W} \longrightarrow f_{\YE}\,; \\
    & 0.617\;f_\mathrm{F125W} + 0.383\;f_\mathrm{F160W} \longrightarrow
    f_{\JE}\, ; \\
    & f_\mathrm{F160W} \longrightarrow f_{\HE}\, .
\end{align}
Although this is not perfect, because the HST bands do not fully cover the NISP bands, we use this assignment due to a lack of additional high-resolution data (e.g., in the F105W band). As this is only a proof of concept, we intend to determine whether morphological differences between optical and infrared observations strongly affect the shear calibration simulations. 

\begin{figure}[h!]
    \centering
    \includegraphics[width=1.0\linewidth]{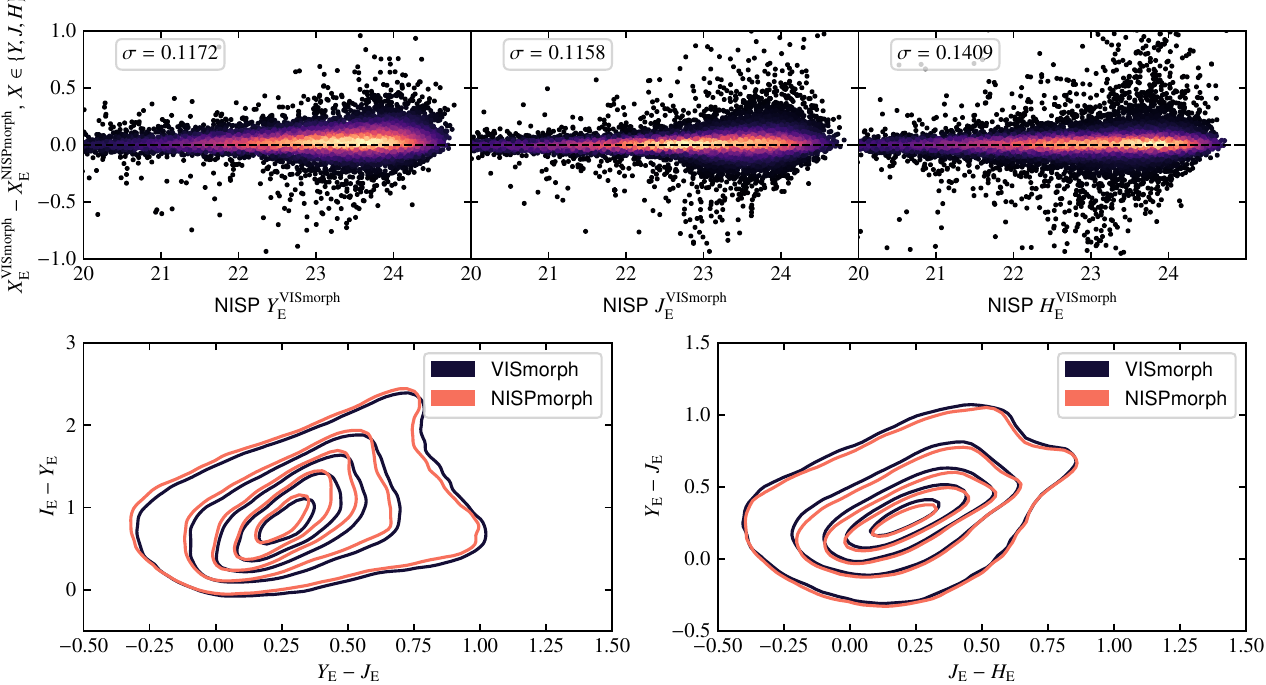}
    \caption{Magnitude differences and rest-frame colour distributions between simulations with and without infrared morphology in the three NISP bands \YE, \JE, \HE. The top row shows the difference in magnitudes measured by \texttt{SourceXtractor++} for objects detected in both measurement branches (with the distribution scatter given by the respective $\sigma$ value). In contrast, the bottom row shows the rest-frame 2D colour distributions in the different NISP bands.}
    \label{fig:optical-infrared-mags}
\end{figure}

After simulating a few deg$^2$ in both branches (with and without infrared morphology), we run \texttt{SExtractor} and \texttt{SourceXtractor++} on the images and compare the obtained magnitude and colour distributions. In Fig. \ref{fig:optical-infrared-mags}, we show the absolute differences between the magnitude distributions of both simulation branches, as well as colour-colour plots. While there is some symmetric scatter, mainly at fainter magnitudes, we observe no strong deviations in the colour distributions. Looking at the colour-colour plots, only a small shift can be observed, with mean shifts of $|\Delta_x| = -0.027$ and $|\Delta_y| = 0.032$ in the ($\YE-\JE$)--($\IE-\YE$) plot and $|\Delta_x| = 0.001$ and $|\Delta_y| = -0.027$ in the ($\JE-\HE$)--($\IE-\JE$) distribution, for the $x$ and $y$ axes, respectively. We therefore presume that such morphological differences will not alter the photo-$z$ and hence shear calibration results in any significant way for the Euclid DR1. 

\section{\label{apdx:stampcleaning}Postage stamp creation and cleaning}

\begin{figure}[!ht]
    \centering
    \includegraphics[width=1.0\columnwidth]{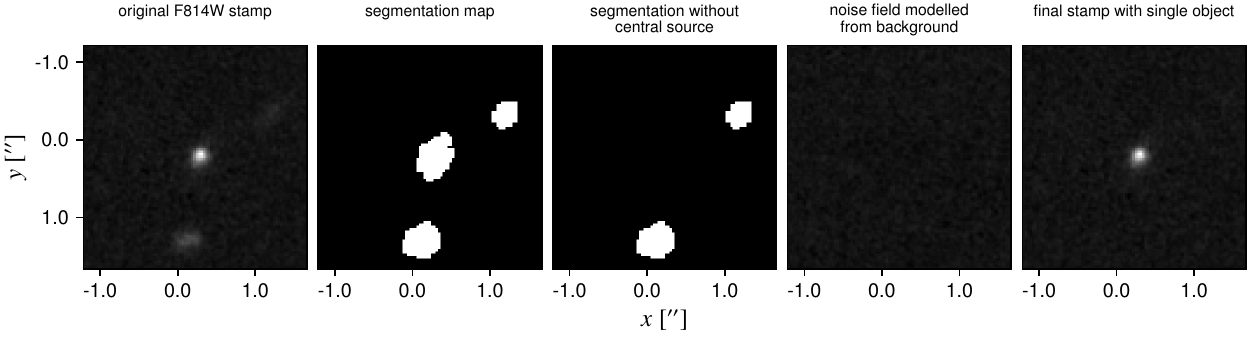}
    \caption{Illustration of the postage stamp creation and cleaning process via segmentation maps. The last subplot shows the final stamp used for training, before re-convolution with the training PSF.}
    \label{fig:stamp-cleaning}
\end{figure}

Here we show an example of the method to create postage stamps of isolated galaxies for training from real HST observations. An overview of the method is depicted in Fig. \ref{fig:stamp-cleaning}. First, we create segmentation maps using the \texttt{photutils package} \citep{Bradley2022}, detecting objects at $2\sigma$ above the background. Afterwards, we analyse all contours in the binary mask to remove the central object, leaving only a mask of additional sources in the image. To avoid blending effects, we removed objects flagged by \textsc{SExtractor} as blended according to the corresponding entry in the CANDELS catalogues. 

To replace the sources with noise, we mask the image at the sources and calculate a noise model using the \texttt{galsim.CorrelatedNoise} function. We then create a matching noise field for the mask (without the central source) and overwrite the pixel values in the HST image accordingly. This leaves us with a cleaned version of the stamp that includes only a single object at the centre, which we use to train the generative model. We repeat this process in all filters. While this method works well for the large majority of the sample, we still perform a visual inspection of the full data after this procedure and drop any objects where issues such as incomplete cleaning or image artefacts are visible. 

\section{\label{apdx:comp-dl-euclid} Comparison of \Euclid COSMOS observations with generative model outputs}

\begin{figure}[h!]
    \centering
    \includegraphics[width=0.80\columnwidth]{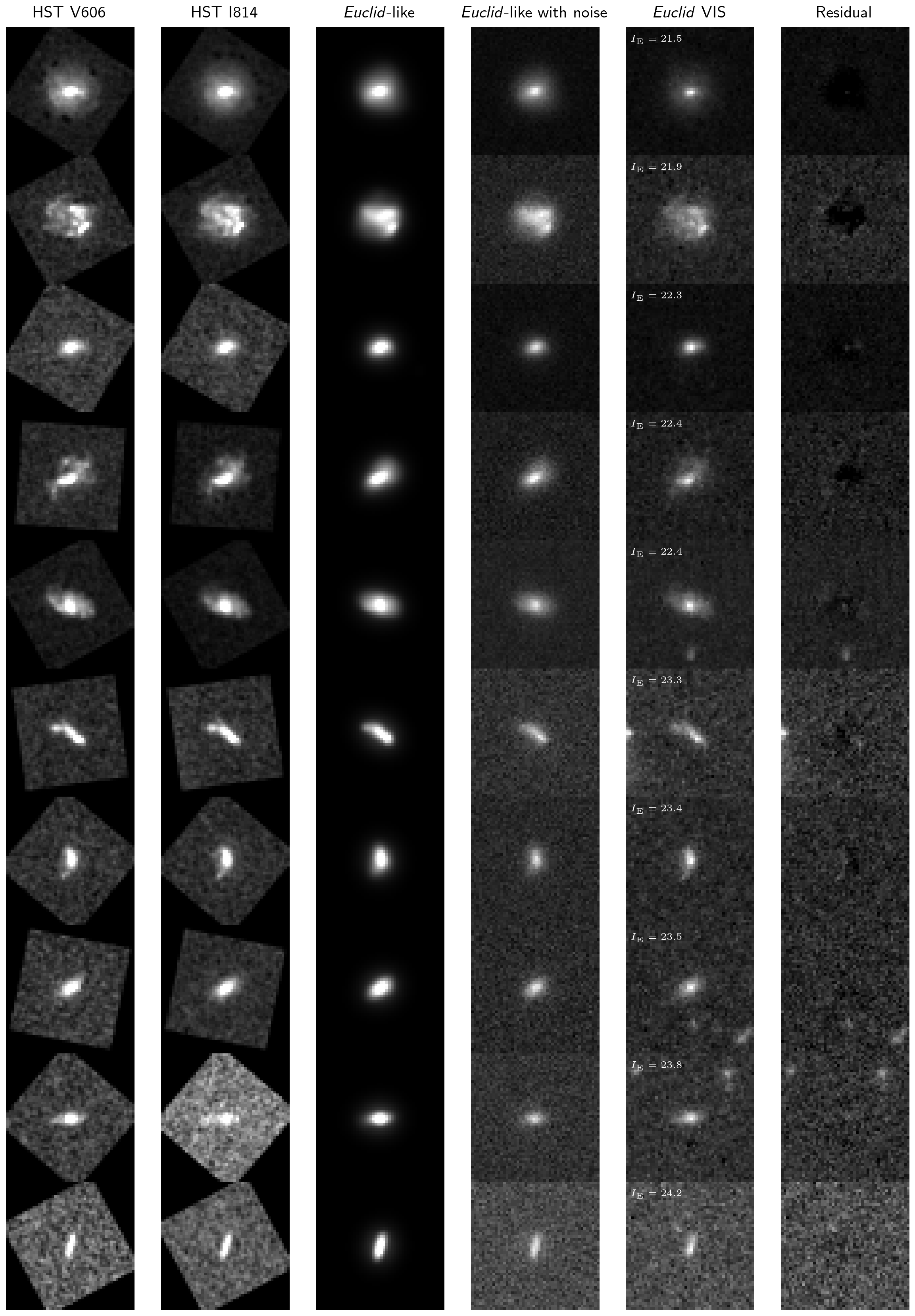}
    \caption{Comparison of reconstructed and euclidized images from the dual-channel generative model with \Euclid COSMOS observations. The columns from left to right show stamps of size $\sim 5\times 5\,$arcsec of the original HST V606 and I814 images (with the rotation before training undone for visualisation), the euclidized combined reconstructed output of the model without noise, the euclidized combined reconstructed output of the model with noise, the real \Euclid VIS image of the respective galaxy, and the residual between the latter two. The VIS $\IE$ magnitude is annotated in each respective \Euclid panel.}
    \label{fig:dl-model-euclid-comparison}
\end{figure}

\noindent Here, in Fig. \ref{fig:dl-model-euclid-comparison}, we show a few examples of the comparison between the reconstructed and euclidized images from the presented dual-channel generative model trained on CANDELS HST data, and the corresponding \Euclid COSMOS observations (Euclid Wide Survey-like processing) for DR1 \citep{DR1-TP001, DR1-TP009}. For more details on these data, see \cite{EP-Jansen}. The comparison is done by matching right ascension and declination, using a matching radius of $\ang{;;1.0}$. 

Overall, the example galaxies closely resemble the real observations, except for differences in the noise model and noise correlation. Additional sources appearing in the VIS cutouts were originally masked and stamped over with matching noise in the training data (see Appendix \ref{apdx:stampcleaning}), which is why they do not appear in the model output. Minor differences between \Euclid VIS and model output, especially towards the centre of the object in some cases, can also be attributed partly to differences between the assumed PSF models and the true one. In our image simulation, do not attempt to exactly reproudce real \Euclid fields, but rather to capture the overall complexity of galaxy morphologies, which the model clearly does. 
\clearpage

\section{\label{apdx:visprops} Properties of the \Euclid VIS instrument for the image simulations}

We show the properties of the \Euclid VIS instrument used to simulate the images with \texttt{galsim}. We note that our simulation ignores chip gaps, as we simulate only co-added images. Due to chip gaps and the dithering scheme in real \Euclid data, a fraction of objects will only be effectively covered with three 545\,s exposures, compared to the standard four exposures \citep{Scaramella-EP1}. The full \Euclid simulation pipeline, which will be used for the final DR1 shear calibration simulations, accounts for that by generating individual exposures and propagating them through the same reduction and analysis steps as the observed data \citep{EP-Serrano}.

\begin{table}[h!]
\centering
\caption{Properties of the \Euclid VIS instrument}
\label{tab:vis-properties}
\begin{tabular}{ll}
    \hline
    \hline
    &  \\[-9pt]
    Number of $x,y$ pixels per CCD & $4096\times 4132$ \\
    Pixel scale $l$ & $0.1\,$arcsec/pixel  \\
    Gain $G$ & 3.48\,e$^-$/ADU \\
    Read-noise $\sigma_\mathrm{read}$ & 4.5 e$^-$/pixel \\
    Photometric zero-point $Z_\mathrm{p}$ & 24.6\,mag \\
    Sky background $m_\mathrm{sky}$ & 22.35\,mag\,arcsec$^{-2}$ \\
    Total exposure time $t_\mathrm{exp}$ & 2260\,s \\ 
    & \\[-9pt]
    \hline
\end{tabular}
\end{table}

\section{\label{apdx:sersic-size-ratio-biases} Dependence of the CG bias on size and Sérsic index ratios}

\begin{figure}[h!]
    \centering
    \includegraphics[width=1.0\columnwidth]{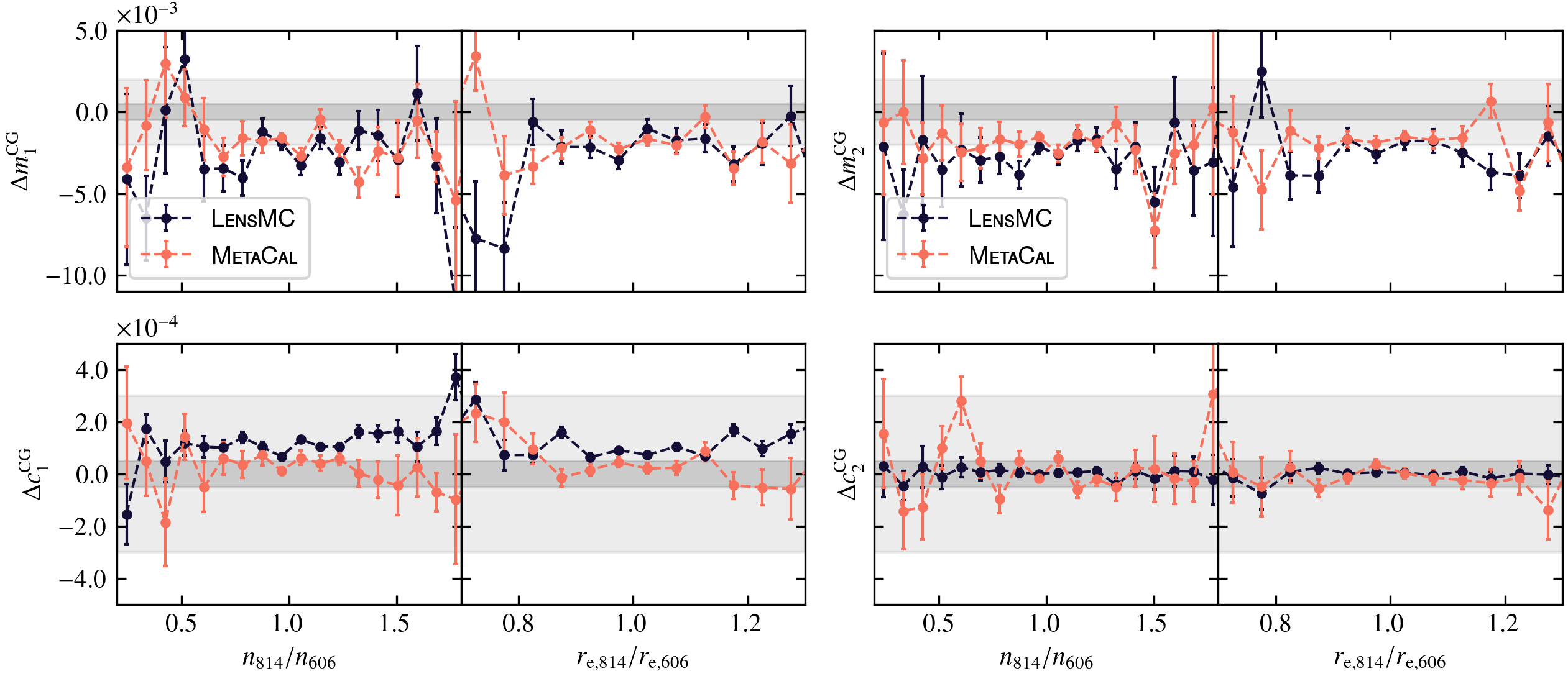}
    \caption{Dependence of the CG bias on galaxy colour and photometric redshift bin from the simulation branches with parametric morphologies. The top panels show the multiplicative biases in both ellipticity components, $\Delta m_1^\mathrm{CG}$ and $\Delta m_2^\mathrm{CG}$, as a function of both $V-i$ colour and tomo bin ID in each branch, while the lower subplots depict the corresponding $c$-bias values. The shaded areas again show the target requirements for the full Euclid Wide Survey.}
    \label{fig:n-r-dependence-realistic}
\end{figure}

We show here in Fig.~\ref{fig:n-r-dependence-realistic} the dependence of the multiplicative and additive CG bias in both ellipticity components as a function of the ratio of Sérsic index and size between the V606 and I814 images of the galaxies sampled from the generative model, $n_{814}/n_{606}$ and $r_{\mathrm{e},814}/r_{\mathrm{e},606}$. We do not observe a clear dependence in either of these properties, with mostly constant values across the entire range, aside from scatter. This is partly in contrast to the results from \citetalias{Er2018}, who observed a clear correlation between the size ratio and the multiplicative CG bias. This can again most likely be explained by the different setups, as for example the shape measurement method, the weight function, the galaxy shape model, and the PSF model.

\section{\label{apdx:z-colour-parametric} Redshift and colour dependence of the CG bias for parametric galaxy shapes}

Here we show a plot matching Fig. \ref{fig:z-color-dep-bias}, generated using measurements from simulations with matching parametric morphologies. 
\begin{figure}[h!]
    \centering
    \includegraphics[width=1.0\columnwidth]{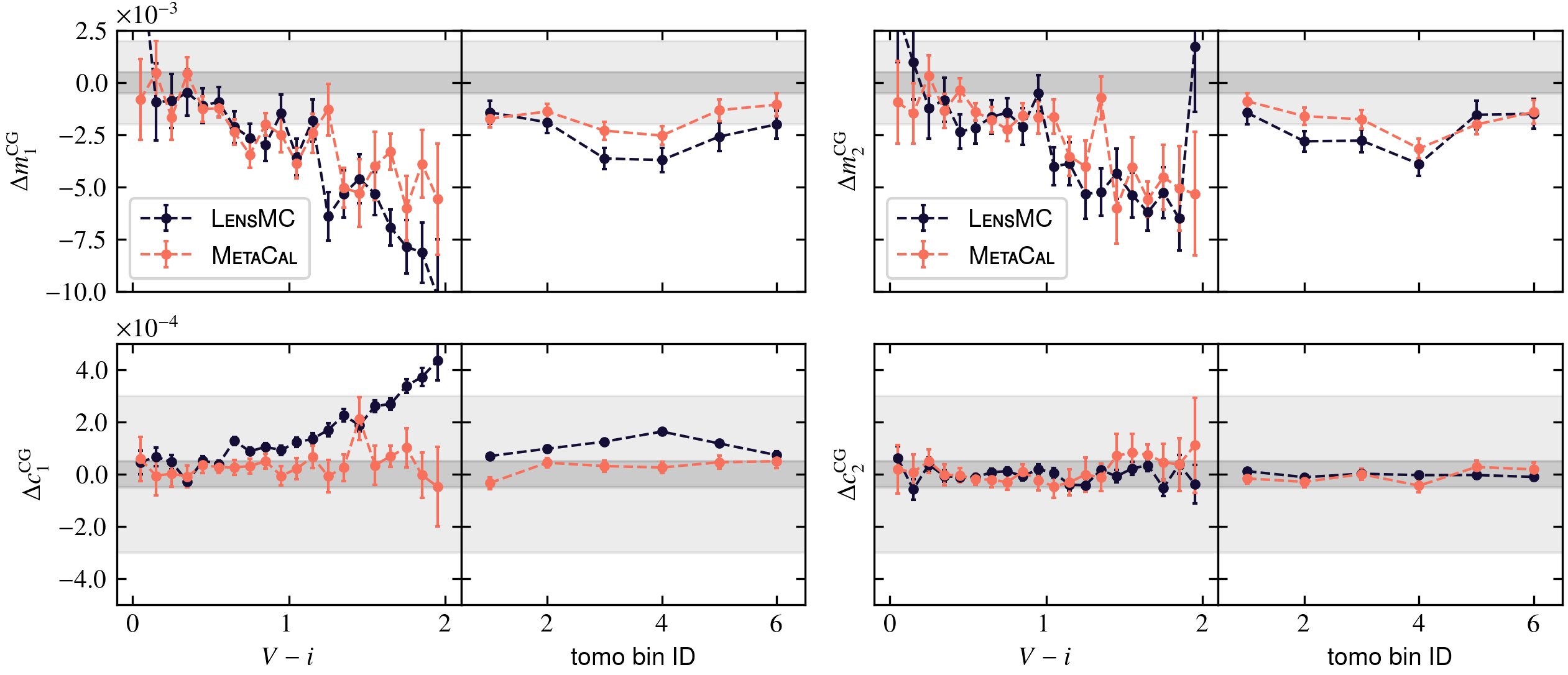}
    \caption{Dependence of the CG bias on galaxy colour and photometric redshift bin from the simulation branches with parametric morphologies. The top panels show the multiplicative biases in both ellipticity components, $\Delta m_1^\mathrm{CG}$ and $\Delta m_2^\mathrm{CG}$, as a function of both $V-i$ colour and tomo bin ID in each branch, while the lower subplots depict the corresponding $c$-bias values. The shaded areas again show the target requirements for the full Euclid Wide Survey.}
    \label{fig:z-color-dep-bias-param}
\end{figure}

\end{appendix}
\label{LastPage}
\end{document}